\pdfoutput=1
\documentclass[11pt]{article}

\usepackage[utf8]{inputenc}
\usepackage[T1]{fontenc}
\usepackage[letterpaper,margin=1in]{geometry}
\usepackage{newtxtext,newtxmath}
\usepackage{microtype}
\usepackage{setspace}
\usepackage{amsmath,amsfonts}
\usepackage{bm}
\usepackage{graphicx}
\usepackage[dvipsnames]{xcolor}
\usepackage{booktabs}
\usepackage{enumitem}
\usepackage{float}
\usepackage{placeins}
\usepackage[font=small,labelfont=bf,labelsep=period,figurename=Fig.]{caption}
\usepackage[numbers,sort&compress]{natbib}
\usepackage{authblk}
\usepackage{xurl}

\definecolor{LinkBlue}{RGB}{0,45,114}
\usepackage[colorlinks=true,linkcolor=LinkBlue,citecolor=LinkBlue,urlcolor=LinkBlue]{hyperref}

\renewcommand{\floatpagefraction}{0.7}
\extrafloats{100}

\newcommand{\boldm}{\mathbf{m}}
\newcommand{\bL}{\mathbf{L}}
\newcommand{\ba}{\mathbf{a}}
\newcommand{\bT}{\mathbf{T}}
\newcommand{\bX}{\mathbf{X}}
\newcommand{\bW}{\mathbf{W}}
\newcommand{\bbeta}{\boldsymbol{\beta}}

\title{\LARGE\bfseries Robust US climate migration projections from a multi-disciplinary model comparison}

\author[1,2,*,\dag]{Tom Bearpark}
\author[3,*]{Jordan Rosenthal-Kay}
\author[4]{Nic Choquette-Levy}
\author[5]{Tingyin Xiao}
\author[5]{Michael Oppenheimer}

\affil[1]{Imperial College London, London, SW7 2AZ, United Kingdom}
\affil[2]{Grantham Research Institute on Climate Change and the Environment, London School of Economics and Political Science, London WC2A 2AE, UK}
\affil[3]{Federal Reserve Bank of San Francisco, San Francisco, CA 94105, USA}
\affil[4]{Pennsylvania State University, University Park, PA 16802, USA}
\affil[5]{Princeton University, Princeton, NJ 08544, USA}

\date{\today}

\begin{document}

{\hypersetup{linkcolor=black,urlcolor=LinkBlue}
\maketitle
}
\begingroup
\renewcommand{\thefootnote}{\fnsymbol{footnote}}
\footnotetext[1]{T.B.\ and J.R.-K.\ contributed equally to this work.}
\footnotetext[2]{To whom correspondence should be addressed. E-mail: \href{mailto:t.bearpark@imperial.ac.uk}{t.bearpark@imperial.ac.uk}.}
\setcounter{footnote}{0}
\endgroup

% PNAS-only fields retained as comments for reference:
% Significance statement:
% Projecting the impact of climate change on migration is a key priority for researchers and policymakers. However, existing studies often find divergent results and there is little consensus on how modelling decisions affect study conclusions. We propose a framework for combining projections from leading approaches to modelling climate-migration and use it to build the first ensemble projection of US internal migration caused by climate change. We find broad agreement on the magnitude and direction of impacts. Our analysis provides a template for future intercomparison efforts, which can be extended to develop robust interdisciplinary projections in new regions, hazards, and models.
% Keywords: climate impacts | migration | sustainability modeling

\begin{abstract}
\noindent
How will climate change reshape migration patterns? Different disciplines answer this question with different modelling assumptions, and often reach divergent results. Here, we present a systematic intercomparison of four leading approaches to modelling climate migration: causal inference, agent-based, gravity, and general equilibrium. We introduce a conceptual framework that nests the four approaches as estimators of a common target, and use it to produce the first multi-approach ensemble projection of temperature-driven internal migration across U.S. states, built from over one hundred models per approach. Despite their structural differences, the approaches agree on the pattern and magnitude of warming-driven redistribution. Under roughly 2$^\circ$C of warming, climate change moves between half a million and two million people from hot states to cold ones over a 25-year horizon. However, the models disagree over which states and corridors carry them. Residual disagreement is dominated by researchers’ implementation choices: these contribute as much variance as the choice of approach and roughly twice as much as statistical uncertainty, the only source that studies conventionally report. Our framework offers a transparent, reproducible way to identify the characteristics of climate migration that are robust across modelling traditions. Like the intercomparison efforts that transformed climate and crop science, it can be extended to other regions, hazards beyond heat, and new modelling approaches.
\end{abstract}

\clearpage \newpage
%%%%%%%%%%%%%%%% MAIN TEXT %%%%%%%%%%%%%%%
Migration is a crucial mechanism through which individuals and communities can adapt to a changing climate \cite{black_effect_2011}. However, mobility barriers may foreclose this option for the most vulnerable \cite{benveniste_climate_2022}, and migration may strain receiving regions' resources and heighten the risk of conflict \cite{abel2019climate}. These complexities have drawn the attention of institutions such as the Intergovernmental Panel on Climate Change \cite{ipcc_summary_2022}, the Food and Agriculture Organization \cite{fao_migration_2018}, and the World Bank \cite{rigaud_groundswell_2018, clement_groundswell_2021}. As global temperatures continue to rise, anticipating the impact on future migration patterns is essential to develop strategies for adaptation, resilience, and international cooperation.

This policy imperative has spurred a large, interdisciplinary literature to develop quantitative models of the climate-migration relationship. Environmental economists employ \emph{causal inference} tools to isolate the effects of climate variables on migration decisions. Geographers, environmental scientists, and demographers use \emph{agent-based} models to simulate individual migration behaviour in response to climate stressors. Statisticians use \emph{gravity} models to predict migration flows based on bilateral factors. Meanwhile, spatial economists use \emph{general equilibrium} models to capture feedbacks between individual behaviours and market outcomes, and their effect on geographic distributions of populations. However, despite their common goal of understanding climate-driven migration, these approaches have largely developed in isolation, making direct comparisons across approaches challenging. 

Existing meta-analyses \cite{cattaneo_human_2019, beine_meta-analysis_2021, hoffmann_meta-analysis_2020, hoffmann_improving_2021, sedova_meta-analysis_2021, moore_climatic_2022, schewel_how_2024} document substantial heterogeneity in estimates of climate-induced migration. The studies underlying these reviews differ widely in the magnitude of estimated effects \cite{moore_climatic_2022}, and can even reach qualitatively different conclusions about the direction of climatic impacts \cite{beyer_modeling_2023}. However, interpreting these differences is difficult because they reflect variation not only in study contexts, datasets, definitions of migration and climate exposure, but also in broad disciplinary traditions, which bundle modelling approaches with specific methodological choices. Published estimates are typically accompanied only by statistical uncertainty; the sensitivity of each estimate to the implementation choices behind it is rarely quantified or reported. Therefore, despite growing interest, we know little about how alternative quantitative approaches compare when applied to the same research question under common assumptions and inputs. This fragmentation limits our ability to extract clear, cross-disciplinary insights for policy and research.

Here, we bridge this gap by developing and implementing a framework that allows us to perform the first systematic comparison across widely used quantitative climate-migration models.\footnote{While qualitative research has significantly advanced our understanding of the climate migration relationship (see, e.g., \cite{ford_case_2010, tebboth_mobility_2019, ou-salah_gendered_2025}), in this paper we restrict our analysis to quantitative models, for the purposes of structured intercomparison.} We consider four widely used \textit{approaches} to modelling climate migration: causal inference, agent-based, gravity, and general equilibrium.\footnote{We define an \textit{approach} as a broad category of models characterised by shared disciplinary conventions (e.g., causal inference, gravity, general equilibrium, and agent-based models), while a \textit{model} refers to a specific implementation within one of these approaches.} We apply our framework to a real-world case study: estimating and projecting inter-state migration caused by temperature changes in the United States. In total, across two warming scenarios, and four approaches, we estimate more than 500 distinct models to decompose projection uncertainty into that driven by approach versus modelling choices. For each approach, we select a ``preferred model'' which we further bootstrap across parameter estimates to capture statistical uncertainty. This lets us synthesize results and decompose uncertainty in the climate-migration relationship into contributions from the modelling approach, implementation choices, and statistical estimation.

\section*{A framework for climate migration model intercomparison}

\begin{figure}[!t]
    \centering
    \includegraphics[width=\linewidth]{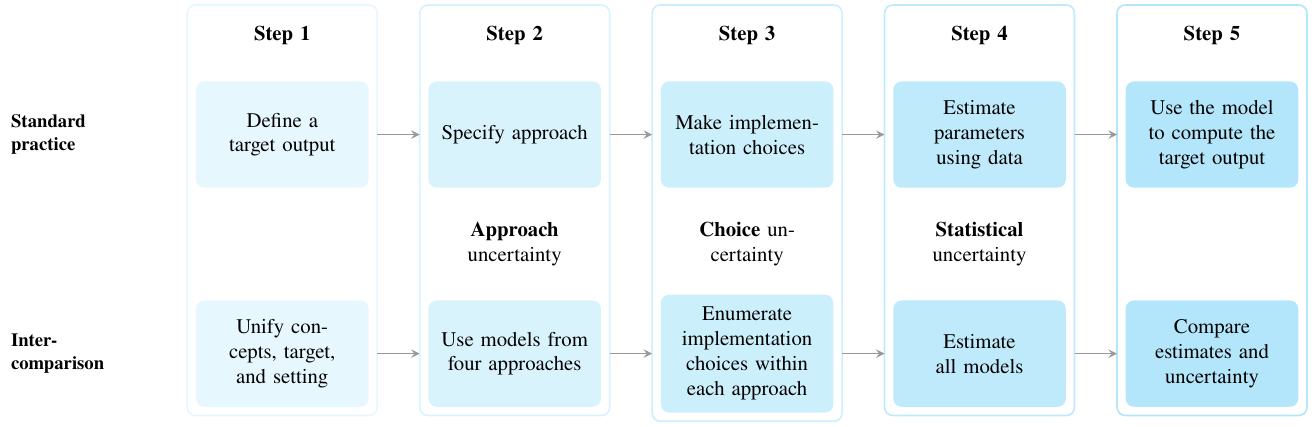}
    \caption{
    \textbf{A common framework for comparing climate-migration models.}
    \\ \small
    The top row shows standard practice, in which a researcher commits to a single approach. The bottom row shows our intercomparison. Differences introduced at successive steps correspond to approach, choice, and statistical uncertainty.
    }
    \label{schematic:modelling steps}
\end{figure}

Since our study is the first systematic intercomparison of key approaches to modelling the impacts of climate on migration, a central part of our contribution is that we develop a clear framework for future intercomparison. Figure \ref{schematic:modelling steps} displays a broad outline of our analysis, illustrating five steps involved in developing a generic quantitative model for projecting climate-induced migration. Each step in this process introduces points of divergence between existing studies.
% , which differ according to (1) the output they aim to produce, (2) the modelling approach they use, (3) the choices made in implementation, (4) the methods used for estimating model parameters, and (5) the way they present their results.

\subsection*{Step 1: A common target output}

\begin{figure}[!t]
    \centering
    \includegraphics[width=\textwidth]{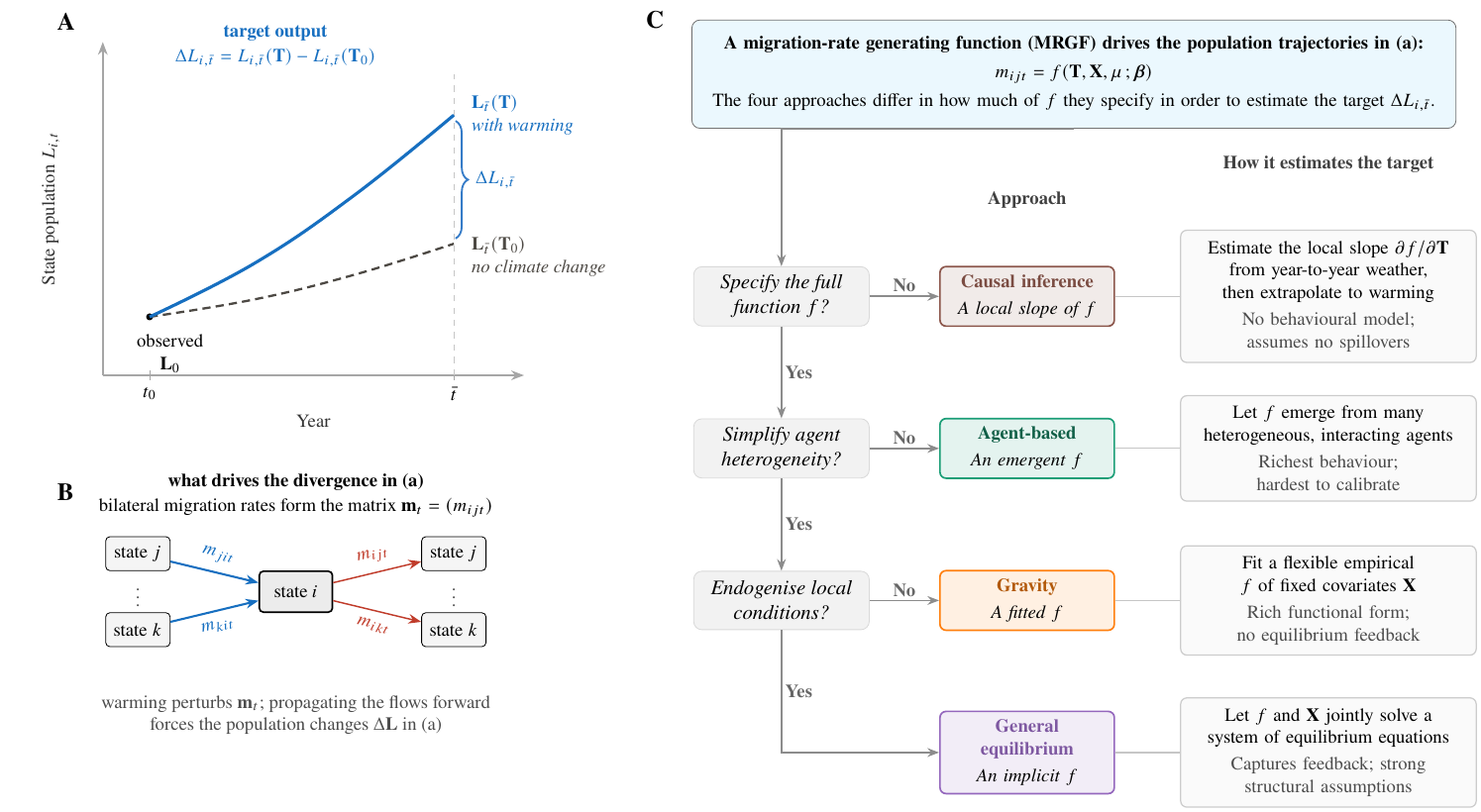}
    \caption{
    \textbf{The target output, and the four approaches as different ways of estimating it.}
    \\ \small
    \textbf{(A)} The target for a single state: two projected population trajectories share the observed baseline population $\bL_0$ and then diverge due to different climates: one holding the climate (denoted $\bT$) at its baseline ($\bL_{\bar t}(\bT_0)$, dashed), one under warming ($\bL_{\bar t}(\bT)$, solid). The target output is the gap between them at the horizon $\bar t$, $\Delta L_{i,\bar t}=L_{i,\bar t}(\bT)-L_{i,\bar t}(\bT_0)$ (Materials and Methods, Equation~\ref{eq : target}). The illustration shows a state that gains population due to climate change.
    \textbf{(B)} The object that generates these trajectories: in each year $t$, state $i$ receives migrants from every other state at rates $m_{jit}$ (blue) and sends migrants to them at rates $m_{ijt}$ (red). Collected over all pairs of states, these bilateral rates form the migration matrix $\boldm_t=(m_{ijt})$. Populations evolve by repeated application of $\boldm_t$, so warming produces the divergence in (A) by perturbing $\boldm_t$ (Materials and Methods).
    \textbf{(C)} Estimating the target requires the \emph{migration-rate generating function} (MRGF), $m_{ij}=f(\bT,\bX,\mu;\bbeta)$, which maps local conditions ($\bT$ and non-climate covariates $\bX$) to migration rates ($m_{ij}$) (Materials and Methods, Equation~\ref{eq : mrgf}); $\mu$ collects migration costs and $\bbeta$ a vector of unknown parameters. The four modelling approaches differ in how much of $f$ they specify. Full specifications are given in SI Appendix, Sections~\ref{ap:CI}--\ref{ap:GE}.
    }
    \label{schematic:approach flow chart}
\end{figure}

The four modelling traditions we consider are built to answer different questions and estimate different quantities, often at different scales and in different units. Thus, their findings may not be comparable, and any disagreement among them cannot be cleanly attributed to modelling choice. 
% A meaningful comparison must therefore begin by specifying a common output in which these diverse models can be cleanly compared (Fig. \ref{schematic:modelling steps}, Step 1).
We outline a common mathematical language that nests the four approaches (Materials and Methods), that allows us to precisely define a common target output: the change in the spatial distribution of population caused by warming, measured at a fixed future horizon (Fig.~\ref{schematic:approach flow chart}A). 

Concretely, it is the difference between a prediction of where people will live by a given year under a given warming scenario, and where they \textit{would have lived} by that same year had the climate instead been held at its baseline. Because only one of these two worlds is ever realised, the target is an inherently causal, unobserved quantity that no dataset can report directly. For this reason, a model cannot be validated by simply comparing fit on historic data: reproducing observed migration demonstrates nothing about where people \textit{would have lived} under a counterfactual climate. Estimating the target requires modelling assumptions, and it is these assumptions that differentiate the four approaches. 
% This is what gives intercomparison its purpose: were the target directly observable, model disagreement could be resolved by selecting the best performer. However, models that fit the observed history equally well can imply very different counterfactuals. 
In our analysis, agreement across models and approaches suggests that a projection is robust to alternative modelling decisions.

The choice of this particular target also has practical virtues. First, all four approaches can be adapted to estimate it (Fig.~\ref{schematic:approach flow chart}, SI Appendix, Section~\ref{ap: proof : E(M)=m}), so disagreement among them does not merely reflect differences in what is measured. Second, our target describes how climate change will reshape demands on housing, infrastructure, and public services, and is therefore essential for developing climate adaptation and resilience policy.

\subsection*{Step 2: Choice of approach}

In reality, agents (which could be individuals, households, or even whole communities) choose where to live by selecting the location that best serves their needs, subject to the constraints that they face (Materials and Methods). Thus, the migration rate between two locations depends on how agents value the features of the origins and destinations available to potential movers, and what forces impede or facilitate migration between locations. We encode this dependence in a generic mapping, from local conditions (including weather) to migration rates, which we call the \emph{migration-rate generating function}. This function aggregates the individual location choices described above, averaged over the many idiosyncratic factors that differ across agents, and summarises the propagation of migration flows across time and space.

If this function were known, projecting the effect of warming would be straightforward. We could alter the temperature inputs and directly calculate the resulting migration flows and population distribution. In practice, however, the function is unknown, and estimating features of it that can be used to estimate the target output requires a sequence of modelling decisions (Fig.~\ref{schematic:approach flow chart}B, Materials and Methods). 

The first decision is whether to model the underlying behavioural processes explicitly at all. Causal inference models do not. Instead, they exploit random year-to-year weather variation to identify the local slope of the migration-rate generating function, and then extrapolate these estimates to future climates. 
% This slope directly encodes how migration rates respond to a marginal change in temperature, and is usually assumed to be a parametric non-linear function in local weather conditions. 
The appeal is that this locally identified effect requires limited assumptions about how agents behave. The cost is that turning it into a projection requires strong assumptions elsewhere: that the estimated causal effect of temperature on migration rates is not biased by spillovers, and that the response to short-run weather is informative about the response to long-run climate change.\footnote{
Frontier implementations sometimes seek to relax these assumptions, e.g. by controlling for spatial lags of the treatment variables to admit local spillovers, or estimating long differences to bring the identifying variation closer to climate.
}

Each of the other three approaches models the behavioural process in full (Materials and Methods). The next modelling choice concerns the degree of heterogeneity to allow among agents. Agent-based models retain the greatest degree of heterogeneity, and can incorporate arbitrarily rich behavioural mechanisms. They can also account for social networks and interactions between small sets of agents. Because these mechanisms are difficult (or impossible) to represent analytically, agent-based models instead simulate large numbers of individual agents. This flexibility allows them to represent behavioural processes that other approaches cannot, but makes them difficult to calibrate tightly to observed data. Moreover, projections may be path-dependent and have multiple equilibria.

The remaining two approaches sacrifice some heterogeneity in exchange for tractability, working with aggregate migration flows rather than individual-level simulations. The distinction between them concerns the extent to which the population distribution itself changes the conditions that shape future migration decisions.

Gravity models abstract from such feedbacks. Like the causal-inference approach, they work directly with the number of people moving between each pair of states. Gravity models assume a specific behavioural model under which each bilateral flow depends only on observable characteristics of the origin and the destination. This is sometimes motivated by the empirical regularity that larger and closer places exchange more migrants; an analogy to Newtonian gravity gives its name. Because gravity models treat the state-level characteristics as exogenous, the modeller can focus on representing the migration-rate generating function in empirical detail, using rich covariate sets and flexible functional forms. The cost is that migration cannot alter the conditions that shape later migration: an influx into a cool state does not bid up its housing costs or depress its wages, and so can neither deter further arrivals nor induce a reverse flow. 

General equilibrium models place these feedbacks at the centre of the analysis. In these models, constantly re-equilibrating markets endogenously shape wages, housing costs, amenities, and other local conditions, which in turn influence migration decisions. Population distributions emerge from an equilibrium in which individual choices and local conditions are mutually consistent. This framework captures adjustment mechanisms that the other approaches omit, but requires strong structural and parameter assumptions that cannot generally be identified from data alone. %To remain tractable, general equilibrium models also typically restrict the set of factors influencing migration decisions.

\subsection*{Step 3: Implementation choices}

We define a model as a unique estimator of a given target output, so specifying an approach is not enough to pin down a model. Within each approach there is a rich literature of competing variants (Fig. \ref{schematic:modelling steps}, Step 3).

Comparing the approaches fairly imposes two competing demands on the implementation choices that we make in our analysis. On one hand, each approach must be represented by models that are genuine examples of their tradition. They should be close to the research frontier and faithful to disciplinary conventions. On the other, the models must be mutually comparable: built in our common framework, capable of estimating the common target output, computationally feasible, and estimable from a single shared dataset. Meeting both demands at once required a number of methodological innovations in how each approach is specified and estimated, which we introduce alongside the models themselves in Materials and Methods (SI Appendix, Fig.~\ref{fig:approach pipelines}).

For each approach we first specify a \emph{preferred model}: a single implementation we judge to be defensible and representative of its approach. Around it we enumerate a structured set of alternative implementation choices, each a reasonable perturbation of the preferred model (Materials and Methods, SI Appendix, Fig.~\ref{fig:approach pipelines}). Comparing across this set lets us diagnose how projections vary both across approaches and across the implementation choices within them (see limitations in Materials and Methods).

% MOVED TO METHODS: Importantly, the choice uncertainty we report here is a conservative measure of the true variability across models that could be run for a given approach. The space of models one might bring to this question is far larger, and structurally far more varied, than the grids we enumerate. There are plausible alternatives which embed altogether different mechanisms, or entirely different estimation strategies than we consider here. In this first intercomparison attempt, we vary only modest perturbations of each approach's preferred model, limiting the scope of our intercomparison.\footnote{An example of where this restriction binds is on the implementation choices used when estimating the climate-damage functions that force the agent-based and general equilibrium models. Our historical data only weakly identify the impacts of climate on productivity, and hence reasonable perturbations of the estimation strategy can lead to flipped damage function estimates in which climate change \emph{increases} productivity, and wildly different projections. In this study, we confine ourselves to forms that find results consistent with the established empirical literature (e.g., \citealp{burke_global_2015}) that increased temperatures reduce productivity for hot regions. Our choice uncertainty is therefore a conservative lower bound on the disagreement a fuller exploration of the model space would reveal.}

\subsection*{Step 4: Estimation}

Projecting the target for any model requires estimating a set of unknown parameters using data from a specific setting (Fig. \ref{schematic:modelling steps}, Step 4). In this paper, we focus on internal migration within the United States. The US provides rich data on migration flows and local economic conditions. At the same time, relatively little work has examined the effects of gradual climate change on migration in high-income countries.\footnote{Existing studies that examine climate driven migration in the US include reduced form studies \cite{feng_climate_2012, leduc2023climate, baylis2025climate} and structural studies \cite{ fanClimateChangeMigration2018, sinhaHouseholdLocationDecisions2018, bilal2023anticipating}. In addition, recent large scale studies have incorporated US internal migration data \cite{benvenisteGlobalClimateMigration2025}. 
} Much of the existing literature instead focuses on rapid-onset climate shocks in lower-income, agriculturally dependent settings \cite{cattaneo_human_2019}. Thus, our analysis here aims to contribute to our empirical understanding of the relationships in this setting, as well as the intercomparison of the approaches. 

We assemble a panel of bilateral state-to-state migration flows and state characteristics from 1991--2010 (Materials and Methods). Migration flows come from the IRS Statistics of Income data. 
% These data record changes in tax-filing locations and the associated number of tax exemptions, which provides a proxy for the number of individuals moving between states. 
We combine these data with historic and projected temperature estimates (SI Appendix, Fig.~\ref{ED: forcing}), real gross state product, bilateral distances between states, interstate trade flows, and measures of interstate social connectedness. 
% For future climate conditions, we use state-level population-weighted temperature projections from the Climate Impact Lab. 
% We consider two warming scenarios, one with moderate warming, and one with extreme warming (SI Appendix, Fig.~\ref{ED: forcing}). 
% We calibrate each model to a historical baseline using observed migration patterns and then use the estimated models to project migration responses over the subsequent 25 years. 
The full set of datasets, and which approach uses each, is given in SI Appendix, Table~\ref{tab:datasets}. Variable construction and sources are detailed in SI Appendix, Section~\ref{ap:data}, with summary statistics in SI Appendix, Table~\ref{tab:data:summary}.

As every approach requires estimating unknown parameters, each projection inherits statistical uncertainty from the data used to fit it. We quantify this uncertainty across approaches using a bootstrap, re-estimating the target output from repeated draws of each model's fitted parameters, so that every approach carries a comparable measure of statistical error (Materials and Methods).

\subsection*{Step 5: Comparing results}

The final step collects estimates of the target output across models and approaches (Fig.~\ref{schematic:modelling steps}, Step 5). Our analysis produces a large ensemble of projections. Across the four approaches we estimate 520 models in total --- 128 causal-inference, 120 agent-based, 144 gravity and 128 general-equilibrium specifications (SI Appendix, Fig.~\ref{fig:approach pipelines}b). The preferred model within each approach additionally carries a parametric bootstrap on the key estimation step of how temperature affects migration rate that allows us to quantify statistical uncertainty (Materials and Methods). Each computation projects the change in population attributable to warming for every state, under a baseline in which the climate is held fixed, and our two climate change temperature trajectories. 

\section*{The impact of temperature changes on US internal migration}\label{S:results}

\subsection*{Projected population redistribution}

\begin{figure}[!t]
    \centering
    \includegraphics[width=\linewidth]{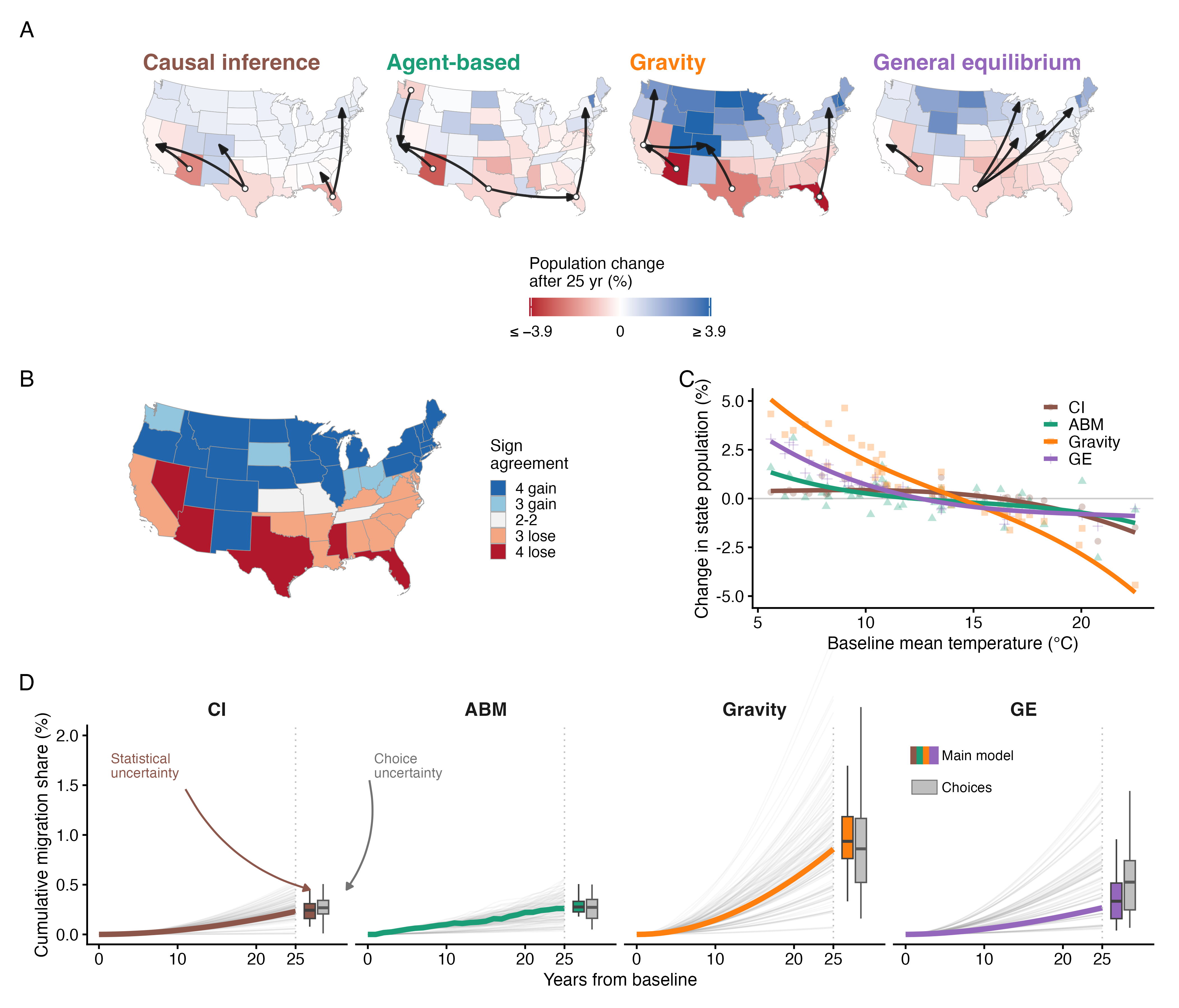}
    \caption{
    \textbf{The projected redistribution of the US population under warming.}
    \\ \small
    Each panel compares the four modelling approaches for the high-warming scenario (SI Appendix, Fig.~\ref{ED: forcing}). All changes are relative to a no-climate-change baseline.
    \textbf{(A)} State-level change in population caused by climate change (\%) under each approach's preferred model (shading); arrows show each approach's five largest warming-induced net migration corridors, the change in flow between two states net of the change in the reverse direction (SI Appendix, Fig.~\ref{ED: corridors} contrasts net corridors with gross flow increases and decreases). Per-state uncertainty is in SI Appendix, Fig.~\ref{ED: state uncertainty}.
    \textbf{(B)} For each state, how many of the four approaches' preferred models agree on the \emph{direction} of the projected change.
    \textbf{(C)} Baseline annual mean temperature against the preferred-model population change due to climate change (points) and a cubic fit per approach (lines).
    \textbf{(D)} Cumulative climate-induced net spatial reallocation as a proportion of US population (the common target, Fig.~\ref{schematic:approach flow chart}A; aggregated in Equation~\ref{eq : migration share}) over the 25-year horizon. Thin grey lines trace the implementation-choice grid for each approach (SI Appendix, Fig.~\ref{fig:approach pipelines}). At the horizon, box plots show \emph{statistical} uncertainty (coloured) and \emph{choice} uncertainty (grey). Boxes show the IQR, whiskers the 2.5--97.5\% interval, the central line the median.
    }
    \label{fig: results 1}
\end{figure}

The four approaches broadly agree on the geography of warming-driven redistribution (Fig.~\ref{fig: results 1}A). Relative to a world without climate change, each preferred model projects that cold states gain population and hot states lose it (Fig.~\ref{fig: results 1}B, C). They agree less on its precise \emph{magnitude}. For example, climate change is projected to cause North Dakota's population to grow between 0.3\% (causal inference) and 4\% (gravity) over a 25-year horizon, while a hot state, Arizona, is projected to lose between roughly 1.4\% and 6\% of its population (SI Appendix, Fig.~\ref{ED: divergence}). This redistribution is concentrated: across the choice grid, the few most-affected states account for a large portion of all population moved (SI Appendix, Fig.~\ref{ED: concentration}). 

Fig.~\ref{fig: results 1}A maps the state-to-state corridors that each approach predicts will have the highest number of climate migrants. The identity of these top corridors is governed by two forces: the pre-existing migration network, which sets which state pairs carry enough movers for warming to redirect many of them, and an approach-specific climate response. In the causal inference preferred model, projected corridor changes are close to a uniform rescaling of observed baseline flows, which explain 83\% of the variation across its growing corridors. The gravity and general equilibrium models produce similar corridor maps (rank correlation 0.87): in each, the change in flows primarily depends on the origin and destination climate response and the distance between them; neither the general equilibrium model's spatial linkages and endogeneity nor the gravity model's flexible learner reorganize the broad pattern. The agent-based corridors are only loosely correlated with those of the other approaches (all rank correlations below 0.1) and roughly twenty times more dispersed relative to baseline flows. They emerge from the simulated social network and its rewiring rather than from any observed bilateral covariate. Only the Arizona to California corridor ranks among the five largest under every approach (Fig.~\ref{fig: results 1}A). SI Appendix, Fig.~\ref{ED: corridors} contrasts these net corridors with gross flow increases and decreases, and SI Appendix, Fig.~\ref{ED: divergence} highlights the corridors with the most and least agreement. 

These central estimates carry substantial uncertainty. The uncertainty is large at the state level: for example, under the gravity approach, Florida's projected population loss ranges from 2\% to 10\% once we account for statistical error, and that range widens further across implementation choices (SI Appendix, Fig.~\ref{ED: state uncertainty}).

To assess the overall net-migration impact of climate change, we aggregate state-level estimates into a single migration share for each approach (Equation~\ref{eq : migration share}, which measures the total number of climate migrants as a share of US population), under our 1$^\circ$C and 2$^\circ$C warming scenarios (Fig.~\ref{fig: results 1}D). We find broad agreement on the rough magnitude. Across the choice grids, all four approaches project that warming generally relocates under one percent of the population over the period, representing a relocation of between 0.5 and 2.0 million people over 25 years (Fig.~\ref{fig: results 2}A), although the range widens to 0.1–3.9 million with statistical uncertainty and to 0.1–5.2 million across implementation choices. The preferred causal inference, agent-based, and general equilibrium models cluster near a quarter of a percent, while the gravity model reports a share about threefold larger. For context, the models project that roughly 1.4--1.8\% of the population moves state \emph{each year} in the baseline, so climate-induced migration amounts to under three percent of the movement projected to occur anyway over the horizon (SI Appendix, Fig.~\ref{ED: divergence}A illustrates the consequences of a more extreme climate scenario). 
% The migration share scales approximately linearly with total warming, so each approach's moderate-warming projection is close to half its extreme-warming one (SI Appendix, Fig.~\ref{ED: linearity}). 
A multi-model ensemble view is shown in SI Appendix, Fig.~\ref{ED: ensemble}.

\subsection*{Explaining variance in the results}

\begin{figure}[!t]
    \centering
    \includegraphics[width=\linewidth]{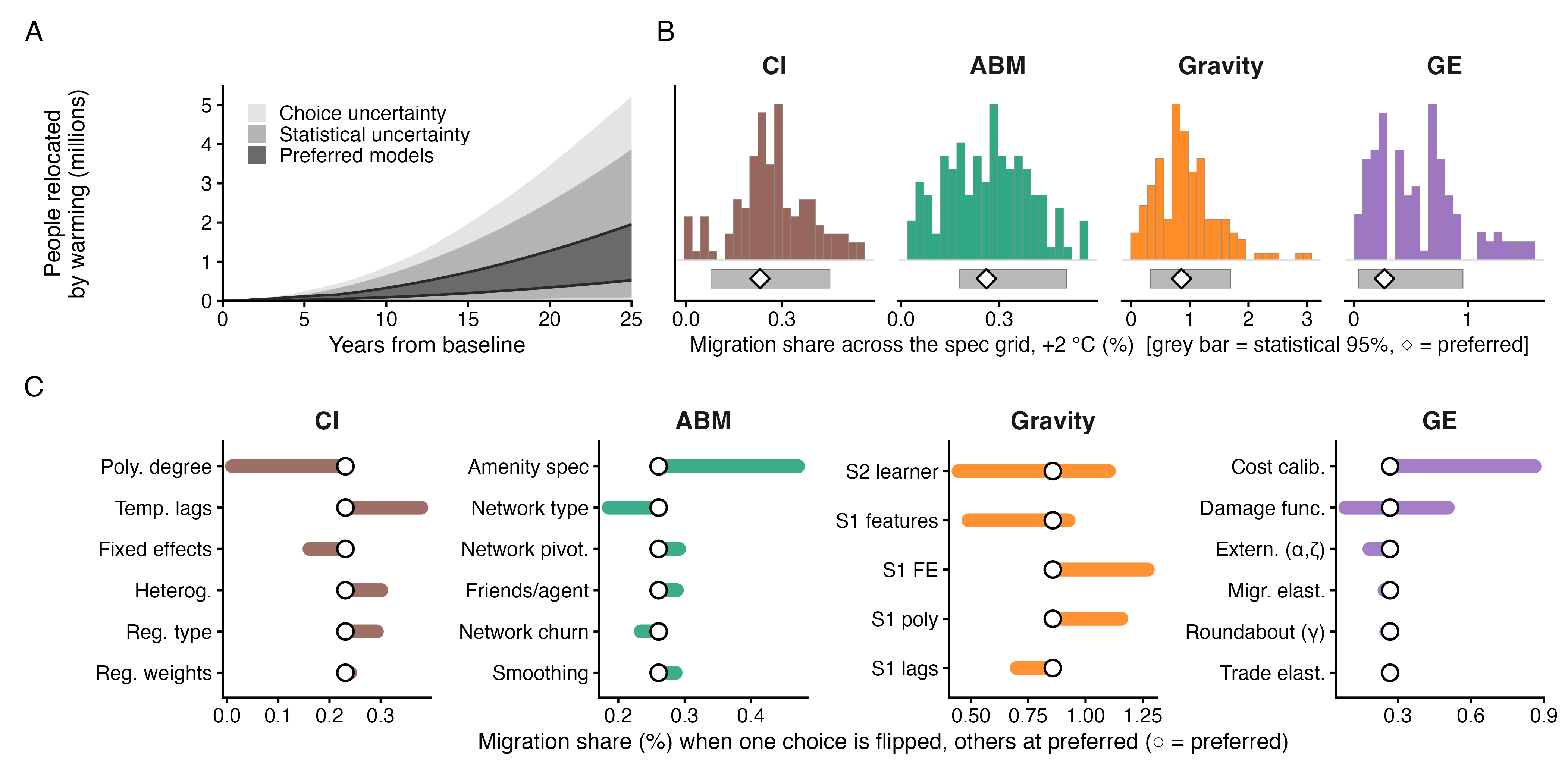}
    \caption{
    \textbf{Which implementation choices drive the disagreement.}
    \\ \small
    All panels use the extreme-warming scenario (SI Appendix, Fig.~\ref{ED: forcing}) and the headline \emph{migration share}, i.e., the percentage of the population that relocates due to warming, relative to the no-climate change baseline (Equation~\ref{eq : migration share}); outcomes for each approach are shown on independent horizontal scales.
    \textbf{(A)} Total number of people who move due to climate change. The inner dark band spans the four preferred models while the mid and light bands span 95\% intervals across approaches from the statistical draws and from the implementation-choice grid.
    \textbf{(B)} Spread of the migration share across each approach's implementation-choice grid (SI Appendix, Fig.~\ref{fig:approach pipelines}). The grey bar beneath each shows the \emph{statistical} 95\% interval of the preferred model and the diamond ($\diamond$) its point estimate. 
    \textbf{(C)} For each implementation choice, the range of the migration share as that single choice is varied with all others held at the preferred model ($\circ$ = preferred), ordered by range.
    }
    \label{fig: results 2}
\end{figure}

Our projection of the aggregate migration share caused by climate change is sensitive to implementation choices. For each approach, the spread of the migration share across its choice grid is wide. Gravity, for example, ranges from below 0.1\% to about 3\% of the population depending only on which specification is used (Fig.~\ref{fig: results 2}B; both warming scenarios are shown in SI Appendix, Fig.~\ref{ED: spread}). For every approach, the choice spread is as wide as, or wider than, the statistical 95\% confidence band around the preferred model's target output (grey bars in Fig.~\ref{fig: results 2}B) --- the band that studies conventionally report. 

Implementation choices reshape not only the headline magnitudes but also the geography of the projected redistribution. Comparing each specification's map of state-level changes to that of the preferred model (SI Appendix, Fig.~\ref{ED: map choice}), the general-equilibrium map is essentially choice-invariant and the gravity map is fairly stable, but the causal-inference and agent-based maps reorganise substantially across the grid, with some causal-inference specifications even reversing the rank order of which states gain vs lose population. The agent-based model is distinctive in where this variance falls: dynamic social networks make its spatial pattern intrinsically choice-sensitive, so no single specification's map is representative of the others (the lowest cross-specification map agreement of the four approaches; SI Appendix, Fig.~\ref{ED: map choice}), even as the aggregate migration share stays comparatively stable.

A few implementation choices tend to drive the majority of the variance in projections across choices within each approach (Fig.~\ref{fig: results 2}C; the full per-axis distributions are in SI Appendix, Fig.~\ref{ED: marginal}). For causal inference, it is the polynomial degree of the temperature response; for the agent-based model, the amenity specification together with the structure of the social network; for gravity, the machine-learning algorithm and feature set used. For general equilibrium, the wide range of the target output is driven by the trade and migration cost calibration procedure and damage-function estimator, while the structural elasticities most debated in that literature --- the trade and migration elasticities --- barely move it. The choices that dominate the spread are the ones where better empirical evidence would most sharpen projections, and our decomposition points to them approach-by-approach.

\begin{figure}[!t]
    \centering
    \includegraphics[width=\linewidth]{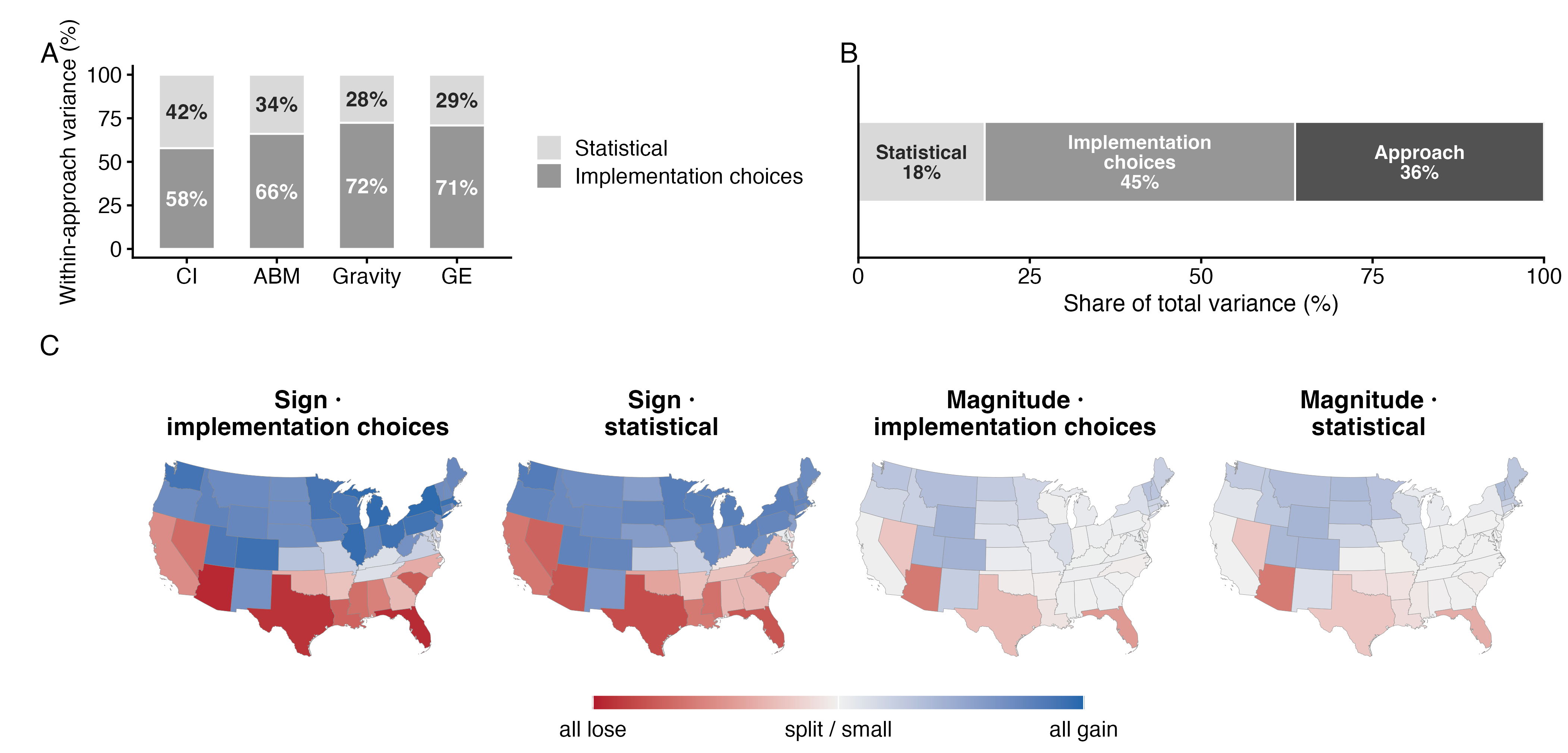}
    \caption{
    \textbf{What the approaches agree on, and where their disagreement comes from.}
    \\ \small
    All panels use the extreme-warming scenario (SI Appendix, Fig.~\ref{ED: forcing}). 
    \textbf{(A)} Within each approach, the share of the variance in the migration share attributable to statistical estimation versus implementation choice. The split is each component's variance as a share of their sum: implementation variance is taken across the choice grid at the parameter point estimates, statistical variance across the preferred model's bootstrap draws.
    \textbf{(B)} Decomposition of the total variance in the migration share across all approaches into three sources: the choice of approach, implementation choice within an approach, and statistical estimation. The approach component is the variance of the four preferred models' migration shares; the implementation and statistical components are the averages across approaches of the two variances defined in (A); each source's share of total variance is its component divided by the sum of the three.
    \textbf{(C)} Cross-approach agreement on the geography of the projected change, pooled with equal weight on the four approaches. The two left-hand maps measure agreement on the \emph{direction} of each state's change; the two right-hand maps, agreement on whether it exceeds $\pm2\%$ in \emph{magnitude}. Within each pair the first map varies the implementation choice (across the choice grid) and the second varies the preferred model's statistical draw.
    }
    \label{fig: results 3}
\end{figure}

% Decomposing the variance confirms that implementation choice is a first-order source of disagreement. 
Within approaches (Fig.~\ref{fig: results 3}A), choice uncertainty dominates statistical uncertainty (causal inference, 58\% vs 42\%; agent-based, 66\% vs 34\%; gravity, 72\% vs 28\%; and general equilibrium, 71\% vs 29\%). Aggregating across all approaches (Fig.~\ref{fig: results 3}B), implementation choice and the choice of approach contribute almost equally, while statistical estimation accounts for just 18\% of the cross-model variance in the projected migration share. In other words, the implementation choices researchers make \emph{within} an approach explain as much of the overall disagreement as the choice of approach itself, and more than twice as much as statistical uncertainty.

% Beneath this disagreement over magnitudes is a robust qualitative consensus. Pooling across approaches, implementation choices and statistical draws, the ensemble agrees on the \emph{direction} of each state's change --- cold states gain, hot states lose --- and this agreement is largely insensitive to both implementation choices and statistical error. The geography of where each source of uncertainty dominates is mapped in SI Appendix, Fig.~\ref{ED: state uncertainty}.

\subsection*{Robust conclusions}

Our case study highlights key areas of agreement and divergence among different modelling approaches regarding climate-induced migration patterns. The evaluation of qualitative statements across multiple modelling approaches is a key advantage of our approach intercomparison. To illustrate this, we qualitatively consider the extent to which our model results are consistent with selected policy-relevant statements (SI Appendix, Table~\ref{Table: comparison}). 

First, there is strong consensus that 1--2$^\circ$C of warming alone is unlikely to drive extreme population redistribution in the United States: we project that a maximum of a few percent of the population is displaced by warming over the 25-year horizon. As noted above, this is under three percent of the baseline interstate migration projected to occur anyway over the period, although in absolute terms this change represents several million people (Fig.~\ref{fig: results 2}A). This means the mid-century population map in the US will be shaped primarily by non-climatic forces, with warming acting as a relatively small but persistent and directional pull. 

Second, the approaches agree on the direction of redistribution (colder regions gain population and hotter regions lose it) and on the character of the dominant corridors, which mostly run from hot origins to cold destinations, although the specific top corridors and the number of people they carry differ across approaches (Fig.~\ref{fig: results 1}A, SI Appendix, Fig.~\ref{ED: corridors}, SI Appendix, Fig.~\ref{ED: divergence}).

We then consider the scope of uncertainty both within and across approaches. Accounting for both statistical and choice uncertainty, every approach admits substantially larger relocation than its central estimate (by a factor of roughly two to five) even though such outcomes remain unlikely. The balance of these two uncertainties is roughly consistent across approaches, despite each approach’s choice grid enumerating a distinct set of implementation choices.

\section*{Discussion}\label{S:discussion}

In this paper, we assembled four distinct approaches to modelling climate migration that have until now largely been deployed in isolation. We put them on a common footing by recasting each as a different way of estimating a migration-rate generating function. We then developed an ensemble of more than 500 model specifications, each projected under two warming scenarios, and produced internally consistent state-level projections of population changes caused by climate change. Using our ensemble, we decomposed the uncertainty across projections into three sources: the choice of approach, the implementation choices made within it, and statistical estimation.

Across four disciplines and hundreds of model runs, our results agree on the shape of climate migration in the United States. Warming over the coming decades redistributes a modest share of the US population; climate change causes states like Florida, Texas, and Arizona to shrink, while Utah, Colorado, and Wyoming grow. This agreement may reflect that the broad climate-migration signal we recover is a property of the data rather than of a single modelling assumption. However, this agreement on the overall magnitude and spatial pattern of climate migration masks how implementation and statistical uncertainty vary across the approaches. Residual uncertainty is dominated not by statistical estimation but rather by within-approach implementation choices: the often-unreported decisions about functional forms, covariates, and estimators. 

In the hottest states, population losses due to climate change reach roughly 6\% of baseline population, while the coldest states grow by up to 6\%, across the four approaches' preferred models, and the full uncertainty range admits movements two to five times the central estimate. For certain states, such as Colorado, the preferred models alone span a gain of 0.3–6\% of its population, a difference that matters for housing and infrastructure planning. Policy design should be robust across this range rather than optimised to a single estimate: the directional findings identify which states should plan for additional arrivals or departures due to climate change, while housing, infrastructure, and service commitments can be scaled as realised flows are observed. 

Several limitations of our study are worth highlighting. We isolate the effect of annual mean temperature, yet other hazards (such as drought, windspeed, and flooding) also shape mobility and would broaden the relevant uncertainties. We examine internal migration in a high-income country with exceptional data; repeating the comparison in lower-income, agriculturally dependent settings, where climate-migration links are believed strongest \cite{cai_climate_2016}, is an important direction for future research. Because the framework holds the models and the target fixed, the same design extends directly to other settings. 

Further, our estimates of choice and approach uncertainty are likely conservative (Materials and Methods). The grid of implementations we enumerate here is necessarily incomplete: we omit heterogeneity in individuals' response by occupation, age, and income \cite{benvenisteGlobalClimateMigration2025}, and refrain from modeling boundedly rational decision making like incorporating information sharing, and place attachment \cite{thober2018agent, groeneveld2017theoretical, schwarz2020formalising}.

One immediate dividend of the infrastructure we have built here is the field's first multi-model ensemble product: averaging the four preferred models yields an ensemble-mean map of projected redistribution, with the pooled spread across all 520 specifications as its accompanying uncertainty (SI Appendix, Fig.~\ref{ED: ensemble}), the analogue of a CMIP ensemble mean. Our results also identify the key drivers of implementation-choice uncertainty within each approach (Fig.~\ref{fig: results 2}C), and the states where the approaches disagree most, directing future methodological work toward the choices, and the cases, that matter most.

More broadly, our framework aims to provide the climate-migration field the infrastructure that reshaped climate and crop science: a common target and a transparent, reproducible ensemble into which any model can be placed and compared. Intercomparison projects such as CMIP for climate models \cite{eyring_overview_2016} and AgMIP for agricultural models \cite{agmip_agricultural_2023} converted fragmented, hard-to-reconcile literatures into cumulative, policy-relevant science, and the same opportunity is now open here.\footnote{\url{https://environmenthalfcentury.princeton.edu/research/2024/researchers-around-world-attend-climate-migration-workshop-princeton-0}} Seizing it will require the community to treat implementation choice as a key object of analysis, which is studied and documented rather than implicit, and to standardise targets and benchmark data so that new models are compared, and not merely accumulated.

%%%%%%%%%%%%%%%% MATERIALS AND METHODS %%%%%%%%%%%%%%%
\clearpage
\section*{Materials and Methods}\label{Methods}\label{S:methods}
Our comparison is organised around a framework that allows us to consistently describe the four modelling traditions, so that each is adapted to report one common summary output, and they differ in their stated assumptions (Fig.~\ref{schematic:modelling steps}). Here, we first set out that framework and the target quantity, then the data, then the four approaches and the implementation choices within each, and finally how we quantify and decompose uncertainty.

\subsection*{A common framework}\label{S:common framework}

Agents, indexed by $a$, live in locations $i\in\{1,\dots,N_i\}$ and in each period $t\in\{1,\dots,N_t\}$ decide whether to stay or move. The measure of agents residing in $i$ at $t$ is $L_{it}$. Agents choose the location that maximises utility, with the chosen location $j^*_{ait}$ determined by
\begin{subequations}\label{eq:fullset}
\begin{align}
    j^{*}_{ait} &= \operatorname{argmax}_j U_{aijt}(\bT_{jt}, \bX_{jt}, \mu_{ijt}, \epsilon_{ajt}) \label{eq:U_max_generic} \\
    \bX_{jt} &= \bX_{jt}(\bT, \bL) \label{eq:Xmodel} \\
    L_{jt} &= \sum_{a} 1( j^{*}_{ait} = j) \label{eq:Leq} \\
    \epsilon_{ajt} &\sim g(\cdot). \label{eq:eps_model}
\end{align}
\end{subequations}
Four kinds of variable enter the location decision~\eqref{eq:U_max_generic}. Weather~$\bT$ (here temperature) affects utility directly. A vector of non-weather variables~$\bX$ (economic and social conditions) affects it too, and may itself depend on weather and on the population distribution~\eqref{eq:Xmodel}, allowing for spatial linkages, dynamic feedback and adaptation. Migration costs~$\mu_{ijt}$ capture the tangible and intangible costs of moving $i\to j$, and an idiosyncratic shock component~$\epsilon_{ajt}\sim g(\cdot)$, which captures factors specific to the agent, such as personal preferences, life-course events, and social or cultural ties not represented elsewhere in the model. The remaining two equations make the system dynamic and self-contained: the accounting identity~\eqref{eq:Leq} sums individual choices into the location populations~$\bL$ --- the object whose warming-induced change~$\Delta\bL$ is our target --- while the shock distribution~$g$~(\eqref{eq:eps_model}) converts the deterministic $\operatorname{argmax}$~\eqref{eq:U_max_generic} into smooth migration probabilities, the bridge to the migration-rate generating function below. Because $\bX$ depends on $\bL$~\eqref{eq:Xmodel}, aggregation feeds back: today's moves reshape the conditions that drive tomorrow's. Climate forcing thus acts both directly, through~$\bT$, and indirectly, through~$\bX$.

\subsection*{The target output and the migration-rate generating function}\label{S:common framework:target}

Because $\epsilon_{ajt}$ is random, the probability that an agent moves $i\to j$ in period $t$ can be written as
\begin{align}
    m_{ijt} &= P\!\left(U_{aijt}\ge\max_k U_{aikt}\right) = f(\bT,\bX,\mu;\bbeta), \label{eq : mrgf}
\end{align}
where $f$ is the \emph{migration-rate generating function} (MRGF), $\mu:=\{\mu_{ijt}\}$ collects migration costs, and $\bbeta$ is a vector of unknown parameters.\footnote{The parameter vector $\bbeta$ is not primitive: it is induced by the structure of the decision problem in~\eqref{eq:U_max_generic}, so specifying the utility model determines both the functional form of $f$ and the content of $\bbeta$.} We write $m_{ijt}(\bT)=f(\bT,\bX,\mu;\bbeta)$ for the migration rate under climate $\bT$, leaving the other arguments implicit. The function $f$ is generic and unknown. Each approach is a different way of modelling, estimating, and projecting it (Fig.~\ref{schematic:approach flow chart}).

Collecting the rates into the (column-stochastic) matrix $\boldm_t(\bT)=[m_{ijt}(\bT)]_{ji}$ (column $i$ holds the rates out of $i$) and letting $\bL_t(\bT)$ be the population vector under climate $\bT$ with $\bL_0(\bT)=\bL_0$ observed at baseline, the population distribution evolves as $\bL_t(\bT)=\boldm_t(\bT)\,\bL_{t-1}(\bT)$. Our common \emph{target} is the warming-induced change in the population distribution at a fixed horizon $\bar t$,
\begin{equation}
\begin{aligned}
    \Delta\bL_{\bar t}(\bT)
    &= \bL_{\bar t}(\bT)-\bL_{\bar t}(\bT_0)
    = \left(\prod_{t=1}^{\bar t}\boldm_t(\bT) - \prod_{t=1}^{\bar t}\boldm_t(\bT_0)\right)\bL_0
\end{aligned}
\label{eq : target}
\end{equation}
the difference between where people are projected to live under warming and where they would have lived under a baseline climate, with the annual transition matrices applied in chronological order, the most recent on the left (see a conceptual illustration in Fig.~\ref{schematic:approach flow chart}A).

The national \emph{migration share} aggregates these state-level changes. Because the population is closed (no births, deaths, or international migration), total population is conserved, so aggregate gains equal aggregate losses, so summing absolute state-level changes counts each move twice; we report half the summed absolute change as a percentage of the baseline national population,
\begin{equation}
    \text{migration share} = \frac{100}{2}\,\frac{\sum_i \lvert \Delta L_{i,\bar t}\rvert}{\sum_i L_{i,0}},
    \label{eq : migration share}
\end{equation}
where $\Delta L_{i,\bar t}$ is the state-$i$ component of $\Delta\bL_{\bar t}$ and $L_{i,0}$ its baseline population. This migration share is the headline metric reported in Figs.~\ref{fig: results 1}D,~\ref{fig: results 2} and~\ref{fig: results 3}.

\subsection*{Data and setting}\label{SS:data}

We estimate the target for internal migration between the 48 contiguous US states. Bilateral state-to-state flows are derived from IRS Statistics of Income data, which record changes in tax-filing location and the associated exemption counts (a proxy for individuals); the IRS panel covers above 95\% of the tax-filing universe \cite{hauer_irs_2019}. We restrict to 1990--2010, before a documented change in data quality \cite{dewaard_user_2022}, and combine the flows with population-weighted annual mean temperatures from ERA5 reanalysis, real gross state product, bilateral distances, interstate trade flows, and Facebook's Social Connectedness Index. Future temperatures come from Climate Impact Lab projections under the SSP3-7.0 scenario, considered at two warming scalings (moderate, $\approx+1\,^\circ$C, and extreme, $\approx+2\,^\circ$C, at the horizon; SI Appendix, Fig.~\ref{ED: forcing} and Section~\ref{ap:common}). All four approaches project from a common launch point: an observed baseline cross-section of populations, with the warming anomaly phased in linearly over the 25 years to the horizon (SI Appendix, Section~\ref{ap:common}). Estimated parameters and exogenous non-climate inputs are held at their baseline values, while model-internal responses (equilibrium wages and prices in the general-equilibrium model, network evolution in the ABM) update endogenously; each approach applies its own annual update rule, chronologically from the baseline. 

The full set of datasets, and which approach uses each, is documented in SI Appendix, Table~\ref{tab:datasets}. Variable construction and sources are detailed in SI Appendix, Section~\ref{ap:data}, with summary statistics in SI Appendix, Table~\ref{tab:data:summary}.

We define the migration rate as $M_{ijt}=L_{ijt}/\sum_k L_{ki,t-1}$. Here $L_{ijt}$ counts the agents who move from $i$ to $j$ in year $t$, and the denominator $\sum_k L_{ki,t-1}$ is the population resident in $i$ at $t-1$; the sum over prior locations $k$ includes $k=i$, so stayers are counted. For example, taking $i$ as Arizona and $j$ as California, $M_{ijt}$ is the number of tax filers moving from Arizona to California in year $t$ as a share of Arizona's filer population in year $t-1$. This definition matches the timing of our model: $M_{ijt}$ is a random variable with $E(M_{ijt})=m_{ijt}$, providing a basis for estimating $\bbeta$ in any approach (SI Appendix, Section~\ref{ap: proof : E(M)=m}). As $M_{ijt}$ is non-negative, the model also permits working with log migration flows, under which the heavily skewed empirical rates are roughly normal.

\subsection*{The four approaches}\label{S:approaches}

Although all four approaches estimate the same target output, they differ in how they identify it. Causal inference and gravity are \emph{reduced-form}: they identify the net response of the population distribution to warming, without attributing it to underlying channels. The agent-based and general equilibrium models are \emph{structural}: they separately identify how warming alters the relative attractiveness of each location --- through amenities, and, in the general-equilibrium case, wages --- from the mobility parameters governing how readily agents respond to it. The approaches differ, finally, in whether warming in one location is permitted to affect migration elsewhere: only the general-equilibrium and agent-based models admit such cross-state spillovers, through market and network linkages. SI Appendix, Section~\ref{ap:identifies} formalises these distinctions.

SI Appendix, Fig.~\ref{fig:approach pipelines} sets out each approach as a staged pipeline and explains the modelling choices that branch off each stage. Here, we briefly describe each approach in turn, deferring the full specifications to the SI Appendix.

\subsubsection*{Causal inference}\label{S:implementation:CI}
Causal-inference (CI) models do not model behaviour explicitly; they use random year-to-year
weather variation to identify the local slope of $f$ with respect to temperature and then
extrapolate. We estimate
\begin{equation}\label{eq : CI estimation poisson}
    \log E(M_{ijt}) = h(\bT_{it};\bbeta^{CI}) + \gamma^{CI}\cdot\bW_{it}, \qquad \forall\, i\neq j,
\end{equation}
where $h$ is a polynomial in (lagged) origin temperature and $\bW_{it}$ collects fixed effects (including the always-included origin--destination pair effect), origin- and destination-specific trends, and a quadratic precipitation control, which together render the remaining temperature variation as good as randomly assigned. The OLS variant of the choice grid instead models the rate $M_{ijt}$ in levels. Identification is local, in the sense that the recovered $d\log f/d\bT$ estimates the in-sample, direct, \emph{causal} effect of a temperature shock on migration. To use this estimate to project the target output requires the assumption that conditional on the fixed effects and time controls, one origin's out-migration is unaffected by other locations' temperatures (a stable-unit-treatment-value assumption) and that the in-sample slope applies to counterfactual climate regimes. We project by anchoring on the in-sample average rate and applying a first-order temperature adjustment, 
$\widehat m_{ijt}=\bar m_{ij}\,[\,1+h(\bT_{it};\hat\bbeta^{CI})-h(\bar\bT_i;\hat\bbeta^{CI})\,]$, where $\bar m_{ij}$ is the in-sample average rate and $\bar\bT_i$ the in-sample average origin temperature, with negative off-diagonal rates floored at zero and the diagonal fixed by the column-sum constraint (the OLS variant updates additively). The full form is in SI Appendix, Section~\ref{ap:CI}, with the estimated response in Fig.~\ref{fig:CI:response}. Six choices make up the CI grid (SI Appendix, Table~\ref{tab:CI:grid}, choices 1--6 in SI Appendix, Fig.~\ref{fig:approach pipelines}b): regression type (OLS or Poisson), the fixed-effect/trend block, regression weights, the polynomial degree, the temperature lag structure, and directional heterogeneity (a separate temperature response by whether the destination is colder than, similar to, or hotter than the origin).

\subsubsection*{Agent-based}\label{S:implementation:ABM}
Our agent-based model (ABM) retains the most agent-level heterogeneity and endogenises agents' social networks. It is an amenity-only multinomial-logit model in which climate enters \emph{only} through a destination-temperature amenity. This focuses the experiment on a single behavioural channel and distinguishes the ABM from the GE model, which also damages productivity. Here `amenity' is a reduced-form measure of a location's desirability: it absorbs income, wages, cost of living and other attributes that make a place attractive, all of which are pinned down in the baseline calibration.

Each agent maximises
\begin{equation}\label{eq: abm utility fn}
    \begin{aligned}
    U_{aijt} &= \gamma^{ABM}\log G_{aj,t-1} + A_{jt}(\bbeta^{ABM},\bT_{jt}) + \alpha^{ABM}_j \\
    &\qquad - \delta^{ABM}(d_{ij}) + \sigma^{ABM}\,\epsilon_{aijt} \\
    &\qquad \epsilon_{aijt}\sim\mathrm{Gumbel}(0,1),
    \end{aligned}
\end{equation}
where $G_{aj,t-1}$ is the smoothed share of the agent's social ties resident in $j$ (the smoothing weight is a swept implementation choice), $\bbeta^{ABM}$ the amenity coefficients common across states, $A_{jt}$ a temperature amenity, $\alpha^{ABM}_j$ a location effect absorbing $j$'s time-invariant attractiveness, such as its labour market, cost of living, and non-climate amenities and $\delta^{ABM}(d_{ij})$ a distance cost (the full specification is in SI Appendix, Section~\ref{ap:ABM}). The behavioural parameters are estimated \emph{outside} the simulation by a Poisson amenity regression; the location effects $\alpha^{ABM}_j$ are then re-fit by way of a ``Berry inversion'' \cite{berry1995automobile} so the model reproduces observed 2005 populations, and the logit scale $\sigma^{ABM}$ is calibrated to the observed year-1 move rate (SI Appendix, Section~\ref{ap:ABM:calib}, Fig.~\ref{fig:ABM:calib}). Networks are dynamic: ties are re-sampled as agents move, with a rich-get-richer rule. We then simulate a population of $100{,}000$ agents forward under baseline and warming temperatures, averaging outcomes over $10$ independent simulation runs. Five choices make up the ABM grid (SI Appendix, Table~\ref{tab:ABM:grid}): the amenity specification, the network type, the number of ties per agent, a within-state smoothing parameter, and the network-rewiring
regime (SI Appendix, Fig.~\ref{fig:approach pipelines}b). The network rewiring introduces path-dependence, suggesting that without conditioning on a sequence of shocks, the model may not have a unique steady-state. 

\subsubsection*{Gravity}\label{S:implementation:Gravity}
Our gravity model treats migration flows as a function of observable origin, destination, and bilateral characteristics. While it abstracts from equilibrium feedback, it pairs a standard estimator with a machine-learning layer to allow for flexible nonparametric heterogeneity. A Type-I extreme-value assumption on $\epsilon_{ajt}$ delivers a multinomial-logit migration probability whose ratio to the stay probability gives the estimating equation
\begin{equation}\label{eq: gravity estimating eqn}
    \begin{aligned}
    \frac{E(M_{ijt})}{E(M_{iit})} &= \exp\!\Big(\gamma^{Gr,d}\bX_{jt}+h(\bT_{jt};\bbeta^{Gr,d}) \\
    &\qquad - \big(\gamma^{Gr,o}\bX_{it}+h(\bT_{it};\bbeta^{Gr,o})\big) \\
    &\qquad - D(d_{ij};\delta^{Gr})\Big),
    \end{aligned}
\end{equation}
where $D(d_{ij};\delta^{Gr})$ proxies moving costs. We fit this in two stages: first, we estimate a Poisson pseudo-maximum-likelihood (PPML) regression equation that is log-linear in time-varying origin and destination covariates, distance, and origin fixed effects (Stage 1). In Stage 2, we fit a regularised machine learner by way of cross-validation, treating the Stage-1 fit as an offset. This procedure allows the estimated temperature response to interact flexibly with the other features. The machine learning step introduces no new variables; its purpose is only to introduce data-driven flexibility in the response function.

We use machine learning in the gravity approach because prediction is that tradition's estimation objective. In causal inference, a regularised prediction layer would change the estimand\footnote{Although it is possible to use ML tools to search for heterogeneity in the response function; see \citet{benvenisteGlobalClimateMigration2025}.}, while the agent-based and general equilibrium approaches require parameters with behavioural interpretations.\footnote{It is possible to use machine learning to calibrate migration and trade costs in the general equilibrium setting; see \citet{dingel2026spatial}.} What learner we use is one of our implementation choices, so its contribution to uncertainty is measured as choice uncertainty within the gravity approach. All learners share the same training panel and a single year-blocked five-fold partition for cross-validation so implementation choice variation reflects the learners rather than the data splits.\footnote{The lasso and gradient-boosted trees are cross-validated over the fixed data partitions, while the neural network trains on the first four blocks and uses the final block for early stopping.}

Projection in the gravity approach plugs counterfactual temperatures into the fitted model, holding non-climate covariates fixed (full specification in SI Appendix, Section~\ref{ap:Gravity}, with the pipeline in Fig.~\ref{fig:Gravity:pipeline}). Five choices make up the gravity choice grid (SI Appendix, Table~\ref{tab:Gravity:grid}): the Stage-1 fixed-effect block, the Stage-1 feature set, the temperature polynomial degree, the temperature lag structure, and the Stage-2 learner (none, lasso, neural net, or gradient boosting; SI Appendix, Fig.~\ref{fig:approach pipelines}b).

\subsubsection*{General equilibrium}\label{S:implementation:GE}
Our general equilibrium (GE) model places market feedback at the centre: it is a dynamic quantitative spatial model with bilateral migration costs \cite{desmet2024climate, bryan2019aggregate}. Agents choose locations on real wages $w_j/P_j$ and amenities $A_{jt}$ with Fr\'echet-distributed idiosyncratic shocks; goods are produced from local productivity $Z_{jt}$ and population, and traded subject to iceberg shipping costs $\tau_{ij}^{GE}$; and productivities and amenities respond to temperature through damage functions, so the population distribution emerges from an equilibrium in which choices and local conditions are mutually consistent. Absent input-output linkages, the equilibrium of our model is guaranteed to be unique following the theorems of \citet{allen2020persistence}. Five structural parameters are not identified from migration data and must be assumed: the migration elasticity $\varepsilon^{GE}$, the elasticity of substitution $\sigma^{GE}$ (whose value less one is the trade elasticity), the congestion ($\alpha^{GE}$) and agglomeration ($\zeta^{GE}$) externalities, and the roundabout intermediate-input share $\gamma^{GE}$. Conditional on these, we recover migration and trade costs from either structural gravity regressions (which project costs on distance, our preferred specification) or exact identification of the costs from the migration and trade flows alone (using \citet{head2001increasing} indices, which assume no measurement error in flows), invert the model for amenities and productivities (exactly, hence without statistical uncertainty), and estimate temperature damage functions; we then re-solve the equilibrium each period under baseline and warming temperatures (full specification in SI Appendix, Section~\ref{ap:GE}, with the estimation pipeline in Fig.~\ref{fig:GE:pipeline} and the estimated damage functions in Fig.~\ref{fig:GE:damage}). Six choices make up the GE grid (SI Appendix, Table~\ref{tab:GE:grid}): $\varepsilon^{GE}$, $\sigma^{GE}$, the externality regime $(\alpha^{GE},\zeta^{GE})$ (varied jointly, off or on), the roundabout share $\gamma^{GE}$, the damage-function specification, and the choice of how costs are calibrated, a known source of implementation uncertainty \cite{dingel2026spatial}; see SI Appendix, Fig.~\ref{fig:approach pipelines}b.

\subsection*{Preferred models and the choice grid}\label{S:implementation}

Specifying an approach does not pin down a unique model: within each there remain many defensible implementation choices --- covariates, functional forms, estimators --- and these are not innocuous. For each approach we therefore define a single \emph{preferred model}, chosen to be representative of its tradition, and enumerate a structured grid of reasonable alternatives around it (a total of 520 models across the four approaches; SI Appendix, Fig.~\ref{fig:approach pipelines} and Section~\ref{ap:common}). The preferred model is designed to satisfy two competing sets of objectives. On the one hand, it must fit with \emph{intercomparison} objectives, in that it must fit in the common framework, estimate the common target, be computationally feasible, and be estimable from the shared dataset. On the other, it must satisfy \emph{model-specific} objectives that keep it faithful to its own literature's norms. Our preferred model is subjectively chosen to satisfy both of these criteria. Varying the model across the grid, while holding the target, data and scenario fixed, isolates how much projections move with implementation choice.

\subsection*{Uncertainty}\label{S:uncertainty}

For every approach we report three kinds of uncertainty, defined identically across the four so they are comparable (SI Appendix, Section~\ref{ap:common}). \textsc{None} is the preferred model's point estimate. \textsc{Statistical} uncertainty reflects sampling error in the fitted parameters: we draw repeatedly from the sampling distribution of the \emph{preferred model only}. We run $K=500$ draws for causal inference, gravity and general equilibrium; $51$ for the ABM where a single draw incorporates 10 runs using different draws of the shock and network parameters. The draws are taken using parametric bootstrap of the regression coefficients (CI), a Dirichlet bootstrap of the two-stage fit (gravity), draws from the damage-function coefficient covariance (GE), or draws of the amenity coefficients evaluated on the run-averaged population vector (ABM) --- and re-estimate the target for each draw. \textsc{Choice} uncertainty reflects implementation choice: we re-estimate the target across the full grid (SI Appendix, Fig.~\ref{fig:approach pipelines}) at the parameter point estimate. 

In each case the bootstrap targets the single step that estimates how temperature enters the model. This step varies by approach: it is the migration-rate response (causal inference, gravity), the destination-temperature amenity (agent-based), or the productivity and amenity damage functions (general equilibrium). Parameters that are calibrated or estimated outside this step, such as the trade and migration elasticities of the general equilibrium model, are held fixed across draws.

Two caveats apply to this decomposition. First, because statistical uncertainty is evaluated only at the preferred model, and sampling error varies across the grid, the reported statistical bands may understate statistical uncertainty elsewhere in the grid. Second, the boundary between statistical and choice uncertainty is itself a classification judgement: a setting such as the agent-based model's friends-per-agent count could be viewed either as an implementation choice or as an approximation to a quantity that better data would pin down. The decomposition should therefore be read as conditional on the definitions used here (see full model details in the SI Appendix).

Importantly, the choice uncertainty we report here is a conservative measure of the true variability across models that could be run for a given approach. The space of models one might bring to this question is far larger, and structurally far more varied, than the grids we enumerate. There are plausible alternatives which embed altogether different mechanisms, or entirely different estimation strategies than we consider here. In this first intercomparison attempt, we vary only modest perturbations of each approach's preferred model, limiting the scope of our intercomparison. An example of where this restriction binds is on the implementation choices used when estimating the climate-damage functions that force the agent-based and general equilibrium models. Our historical data only weakly identify the impacts of climate on productivity, and hence reasonable perturbations of the estimation strategy can lead to flipped damage function estimates in which climate change \emph{increases} productivity, and wildly different projections. In this study, we confine ourselves to forms that find results consistent with the established empirical literature (e.g., \cite{burke_global_2015}) that increased temperatures reduce productivity for hot regions. Our choice uncertainty is therefore a conservative lower bound on the disagreement a fuller exploration of the model space would reveal.

%%%%%%%%%%%%%%%% END MATTER %%%%%%%%%%%%%%%
\clearpage \newpage
\subsection*{Data, Materials, and Software Availability}
All data used in this study is compiled from publicly available data sources. A full replication package that generates all figures and results used in the paper is available at \url{https://doi.org/10.5281/zenodo.21840472}. This also contains documentation on the source of all data used.

\subsection*{Acknowledgements}
We thank Andrew Bell, Hélène Benveniste, Emile Esmaili, Filiz Garip, Peter Howard, Ishan Nath, Guglielmo Zappalà, the workshop participants at Princeton University's Center for Policy Research on Energy and the Environment (C-PREE), the Climate Migration Modeling Intercomparison Workshop, the Eastern Economics Association conference, the Managed Retreat conference, the Scenarios Forum, and the World Congress of Environmental and Resource Economists for their comments, suggestions and advice. T.B.\ gratefully acknowledges funding from C-PREE and the Dragon Capital chair at the University of Exeter.

\subsection*{Author Contributions}
M.O.\ and N.C.-L.\ initially conceived of the study, and all authors refined the study concept. T.B., J.R.-K., N.C.-L.\ and T.X.\ designed an initial version of the models and framework. T.B.\ and J.R.-K.\ refined and implemented the models and framework, and wrote the first draft. All authors contributed to revising the draft.

\subsection*{Competing Interests and Declarations}
The authors declare no conflicts of interest relevant to this study. The views in this paper do not necessarily reflect the views of the Federal Reserve Bank of San Francisco or the Federal Reserve System. The authors used Claude Opus and Fable to assist with writing code, and for help checking the draft and refining language. The authors take full responsibility for all content.

%%%%%%%%%%%%%%%% REFERENCES %%%%%%%%%%%%%%%
\clearpage
\bibliographystyle{unsrtnat}
\bibliography{references_stable}

%%%%%%%%%%%%%%%% SI APPENDIX %%%%%%%%%%%%%%%
\clearpage
\setcounter{section}{0}
\setcounter{subsection}{0}
\setcounter{figure}{0}
\setcounter{table}{0}
\setcounter{equation}{0}
\renewcommand{\thefigure}{S\arabic{figure}}
\renewcommand{\thetable}{S\arabic{table}}
\renewcommand{\theequation}{S\arabic{equation}}
\renewcommand{\theHfigure}{S.\arabic{figure}}
\renewcommand{\theHtable}{S.\arabic{table}}
\renewcommand{\theHequation}{S.\arabic{equation}}

\begin{center}
    {\LARGE\bfseries SI Appendix\par}
    \vspace{0.6em}
    {\large Robust US climate migration projections from a multi-disciplinary model comparison\par}
    \vspace{0.5em}
    {\normalsize Tom Bearpark, Jordan Rosenthal-Kay, Nic Choquette-Levy, Tingyin Xiao, and Michael Oppenheimer\par}
\end{center}
\vspace{1em}
\noindent\textbf{Contents}
\begin{itemize}[nosep,leftmargin=1.5em]
    \item Supplementary Figures (Figs.~S1--S10)
    \item Supplementary Tables (Tables~S1--S2)
    \item Supplementary Text (Sections~1--7, including Figs.~S11--S18 and Tables~S3--S8)
\end{itemize}
\clearpage

\begingroup
\floatplacement{figure}{p}
\renewcommand{\floatpagefraction}{0.01}
\begin{figure}
    \centering
    {\raggedright\sffamily\bfseries\large a\par}
    \vspace{-0.5mm}
    \includegraphics[width=.86\textwidth]{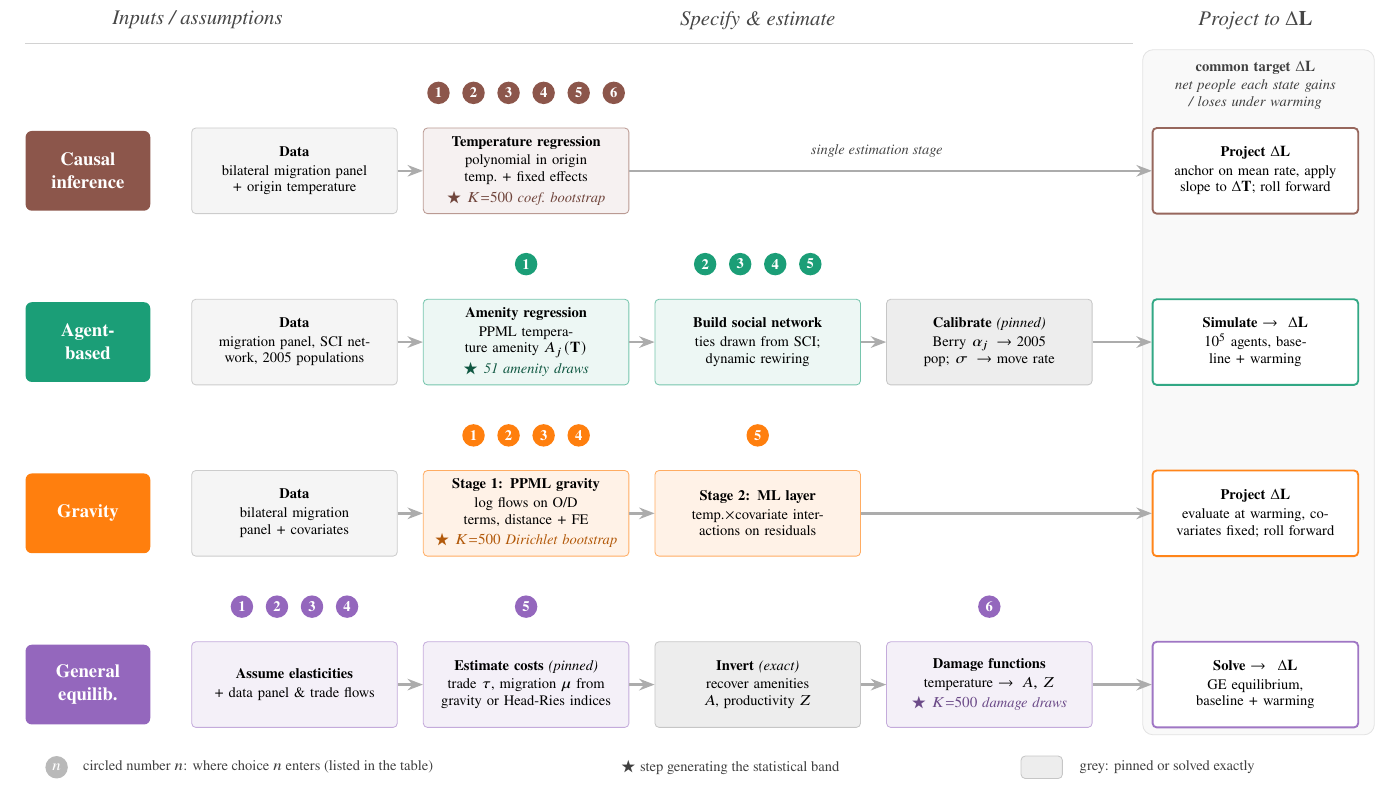}
    \par
    {\raggedright\sffamily\bfseries\large b\par}
    % \vspace{0.5mm}
    % the table self-scales each row to \textwidth and centres it (\centerline inside)
    \includegraphics[width=.90\textwidth]{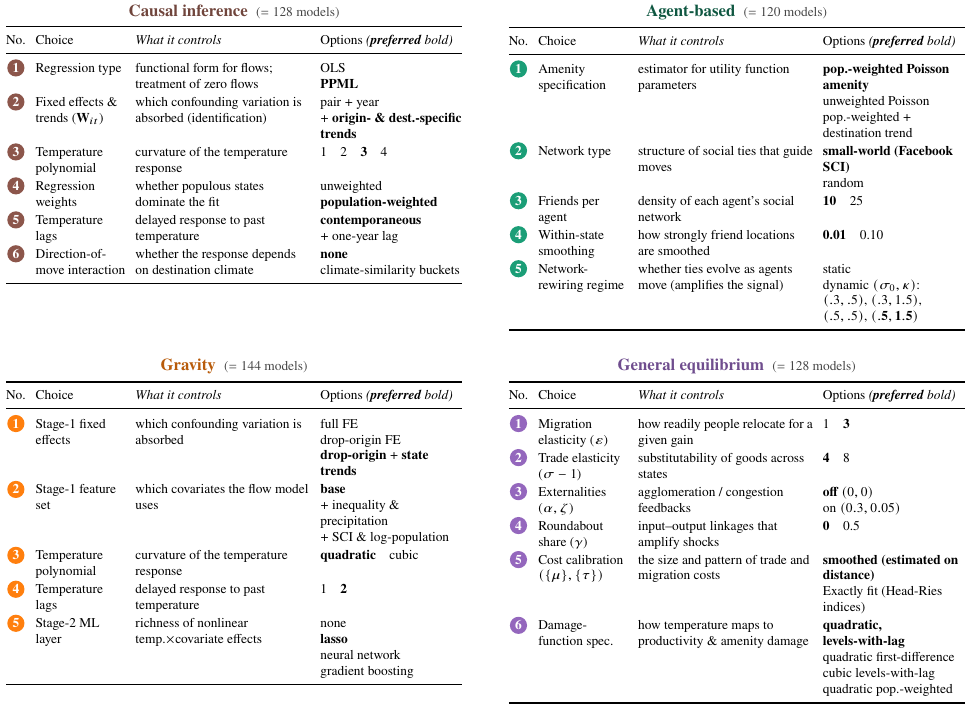}
    \caption{
        \textbf{The four modelling approaches and the implementation choices within each.}
        \\ \small
        \textbf{(a)}~Each approach runs left to right, converging on the shared target output. Circled numbers mark the step at which each implementation choice enters, $\bigstar$ marks the step whose resampling generates that approach's
        statistical-uncertainty band. 
        \textbf{(b)}~For each approach a single \emph{preferred} model (values in bold) is varied across a grid of alternatives. Each numbered choice matches the identically numbered step in (a).
    }
    \label{fig:approach pipelines}
\end{figure}

\begin{figure}
    \centering
    \includegraphics[width=\linewidth]{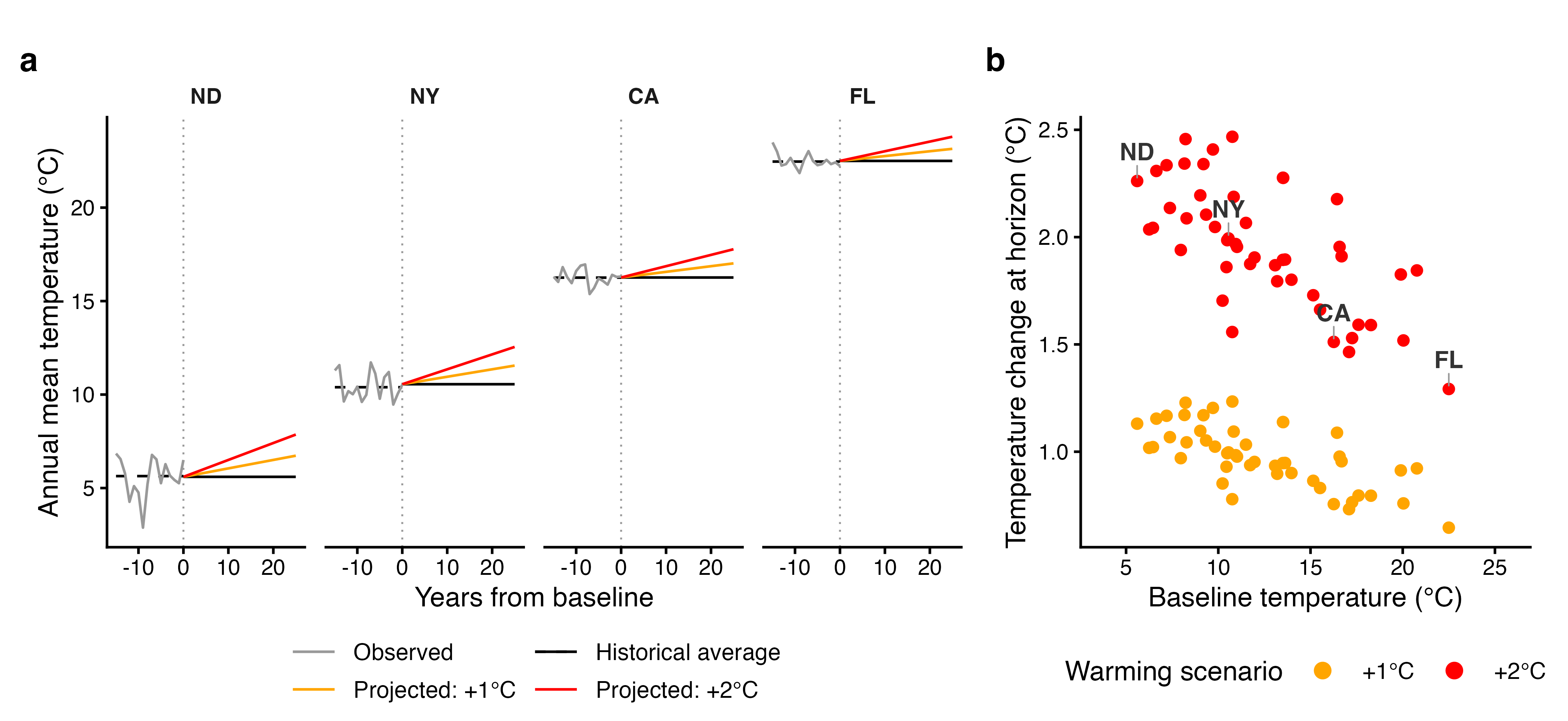}
    \caption{
    \textbf{Temperature forcing used in the projections.}
    \\ \small
    \textbf{(a)} Projected annual mean temperature at four representative states (North Dakota, New York, California, Florida) under the SSP3-7.0 scenario, at warming scalings of $\times1$ ($\approx+1\,^\circ$C) and $\times2$ ($\approx+2\,^\circ$C) by the projection horizon, shown against the observed series and the historical baseline mean.
    \textbf{(b)} Baseline state level annual mean temperature against the projected temperature change at the horizon, under both warming scenarios. 
    }
    \label{ED: forcing}
\end{figure}

\begin{figure}
    \centering
    \includegraphics[width=.66\linewidth]{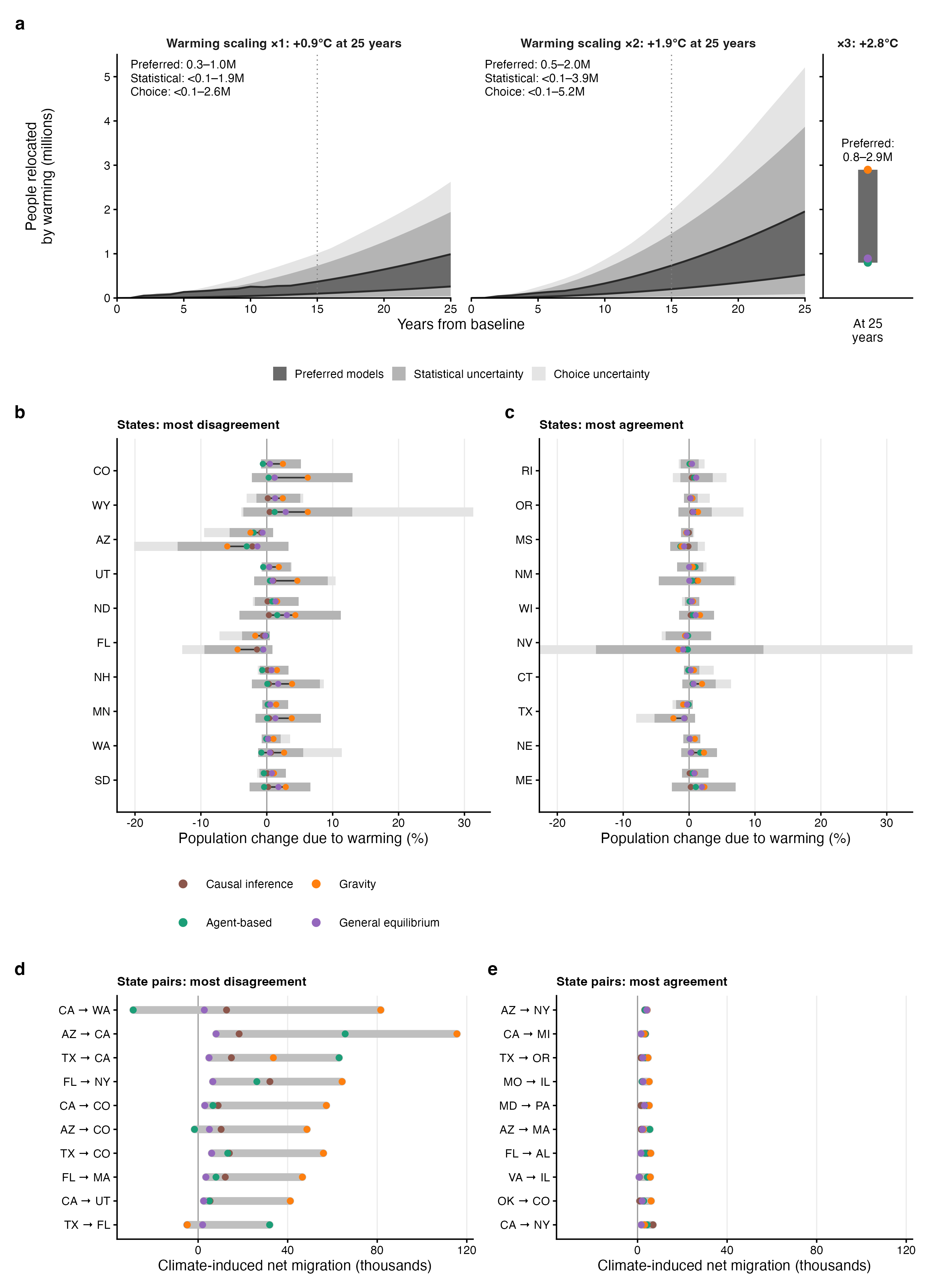}
    \caption{
    \textbf{Disagreement across approaches at the 25-year horizon.}
    \\ \small
    \textbf{(a)} People relocated by warming under warming scalings $\times1$ and $\times2$. The right panel shows the preferred-model range under $\times3$.
    \textbf{(b, c)} The ten states with the widest and narrowest range of preferred-model projections, with statistical and choice envelopes.
    \textbf{(d, e)} The ten state pairs with the widest and narrowest range of climate-induced net migration across the preferred models.
    }
    \label{ED: divergence}
\end{figure}

\begin{figure}
    \centering
    \includegraphics[width=\linewidth]{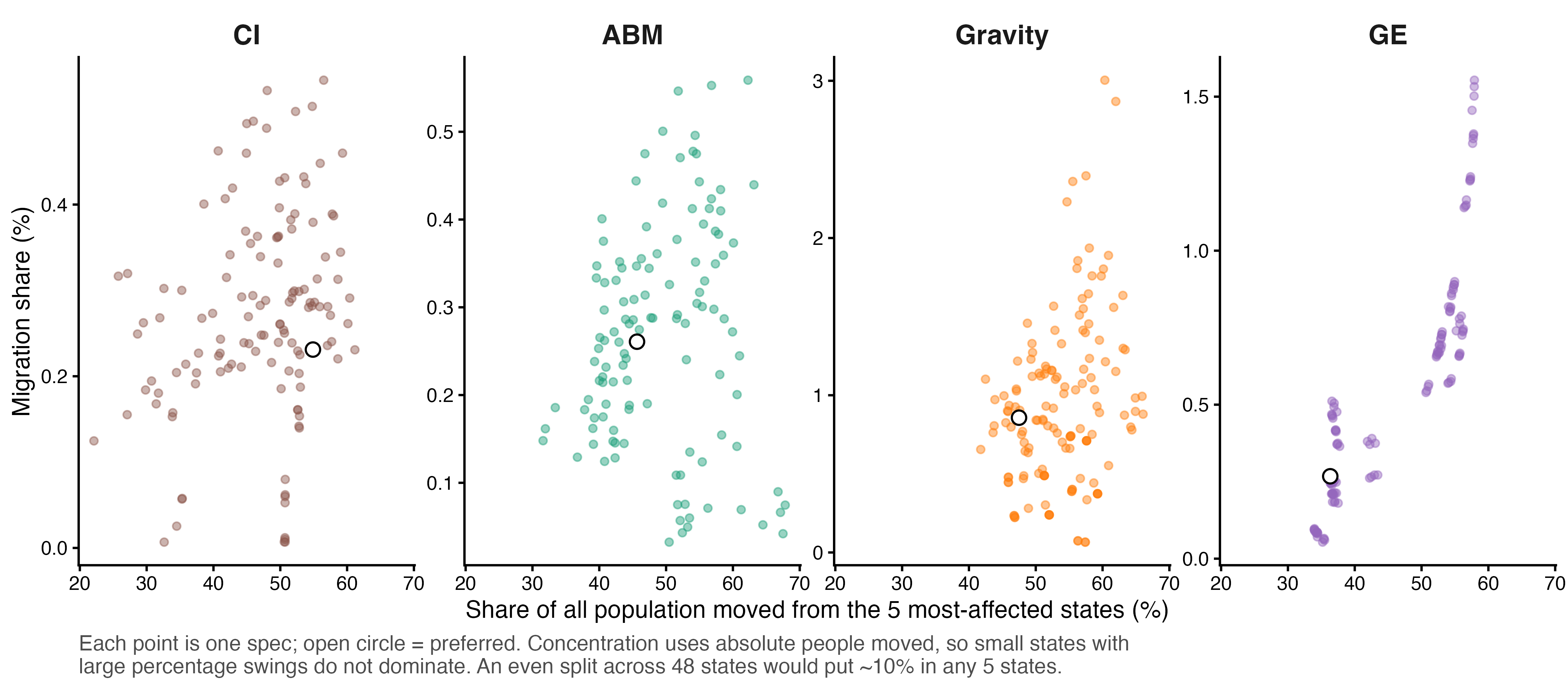}
    \caption{
    \textbf{Geographic concentration of the redistribution.}
    \\ \small
    Each point is one specification (extreme-warming scenario): the share of all population moved that is accounted for by the five most-affected states (horizontal) against the aggregate migration share (vertical); open circle = preferred. Concentration is measured in absolute people moved, so small states with large percentage swings do not dominate; an even split across 48 states would place $\approx$10\% in any five. The redistribution is robustly concentrated in a handful of states across the entire choice grid.
    }
    \label{ED: concentration}
\end{figure}

\begin{figure}
    \centering
    \includegraphics[width=\linewidth]{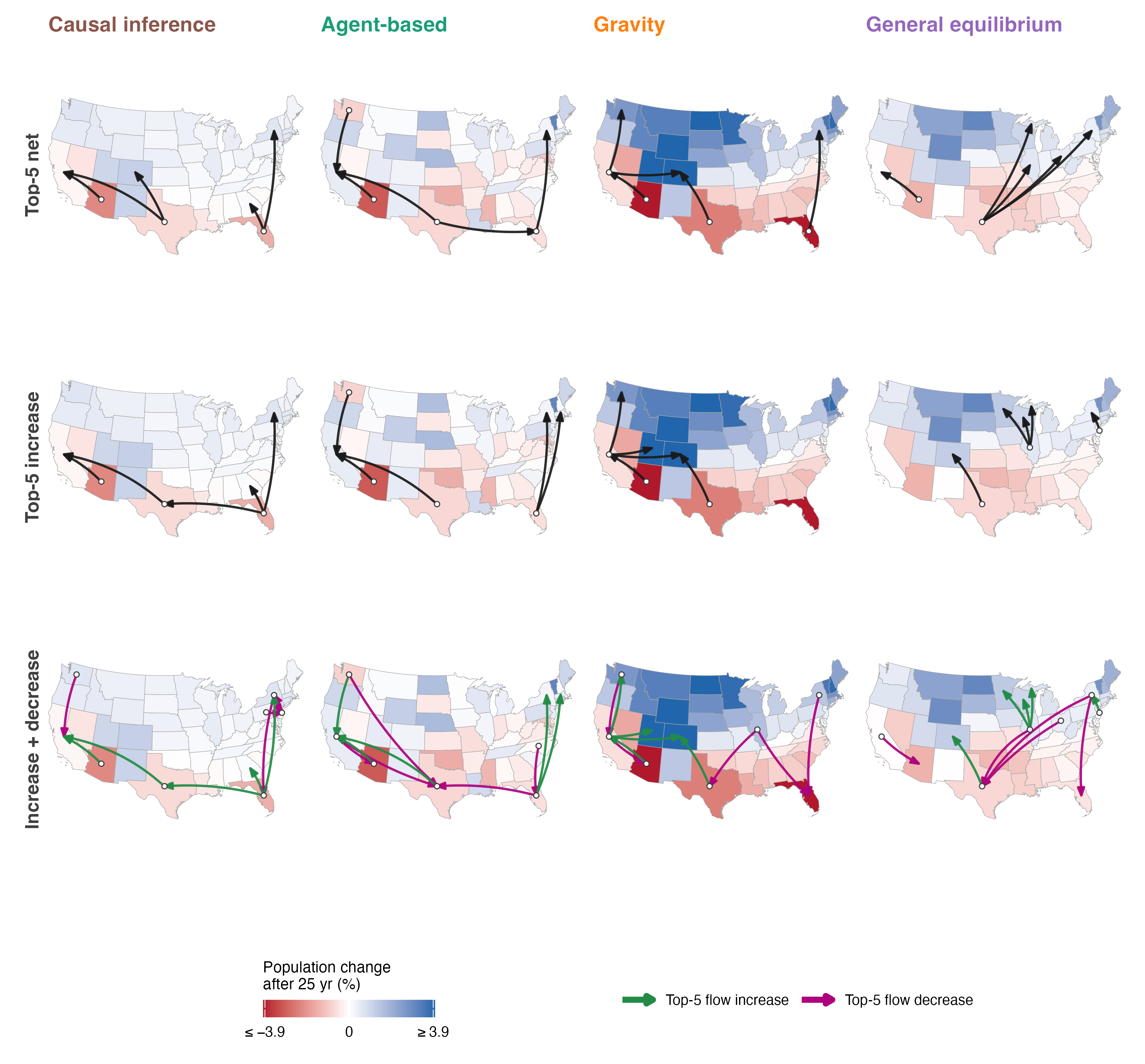}
    \caption{
    \textbf{Corridors of climate-induced migration, by approach.}
    \\ \small
    For each approach's preferred model under the extreme scenario ($\approx$2$^\circ$C at the 25-year horizon), the three rows contrast three definitions of the top migration corridors. 
    Top row: the five largest net migration corridors (the warming-induced change in cumulative migration flow from one state to another, net of the change in the reverse direction), as in Fig.~\ref{fig: results 1}A. 
    Middle row: the five largest increases in gross directional migration flows. 
    Bottom row: the five largest gross increases (green) together with the five largest gross decreases (magenta); decrease arrows are drawn along the diminishing origin-to-destination flow. Arrows summarise state-to-state flows. States are shaded by the projected population change as in Fig.~\ref{fig: results 1}. As the shading integrates over all corridors, a state can receive a top corridor yet lose population on net (e.g., California).
    }
    \label{ED: corridors}
\end{figure}

\begin{figure}
    \centering
    \includegraphics[width=.6\linewidth]{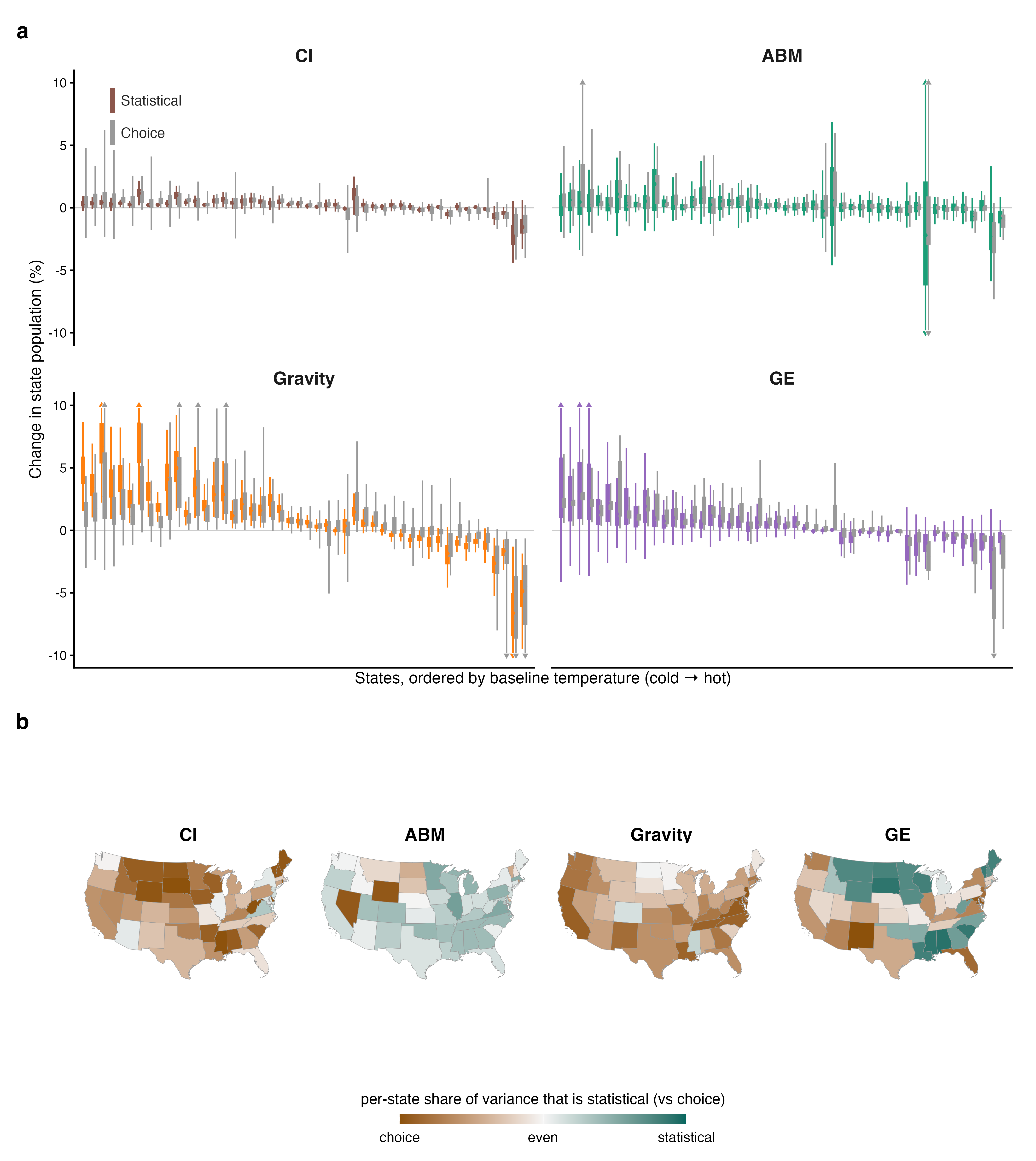}
    \caption{
    \textbf{State-level statistical versus choice uncertainty in the projected population change, by approach.}
    \\ \small
    Both panels use the extreme-warming scenario ($\approx+2\,^\circ$C at the 25-year horizon) and the four approaches (causal inference, agent-based, gravity, general equilibrium).
    \textbf{(a)} Projected change in each state's population (\%), with two adjacent error bars per state: \emph{statistical} uncertainty (approach colour, left) for the preferred model, and \emph{choice} uncertainty (grey, right) across the implementation grid. For each bar the thick segment is the interquartile range and the thin segment the 95\% interval (2.5--97.5\%); the point marks the median. States are ordered along the horizontal axis by baseline temperature (cold to hot), equally spaced and in the same order in every panel. The vertical axis is clipped to $\pm10\%$ and bars extending beyond the axis are flagged with a triangle (chiefly under the gravity model, whose state-level responses are largest).
    \textbf{(b)} The share of the per-state variance in the population change that is statistical (preferred-model bootstrap) rather than implementation choice across approaches, $\mathrm{var}_{\mathrm{stat}}/(\mathrm{var}_{\mathrm{stat}}+\mathrm{var}_{\mathrm{choice}})$. This is not directly comparable to the aggregate choice-versus-statistical split in Fig.~\ref{fig: results 3}A as it is at the state level and variance shares are not easily aggregable.
    } 
    \label{ED: state uncertainty}
\end{figure}

% \begin{figure}
%     \centering
%     \includegraphics[width=\linewidth]{figs/ED_fig4.png}
%     \caption{
%     \textbf{Linearity of the migration response in warming intensity.}
%     \\ \small
%     Each point is one specification: its migration share under moderate warming ($+1\,^\circ$C, horizontal) against extreme warming ($+2\,^\circ$C, vertical); open circle = preferred model. The solid line is 1:1 and the dashed line 2:1, so a cloud lying along the 2:1 line means doubling the warming anomaly doubles the migration share.
%     }
%     \label{ED: linearity}
% \end{figure}

\begin{figure}
    \centering
    \includegraphics[width=\linewidth]{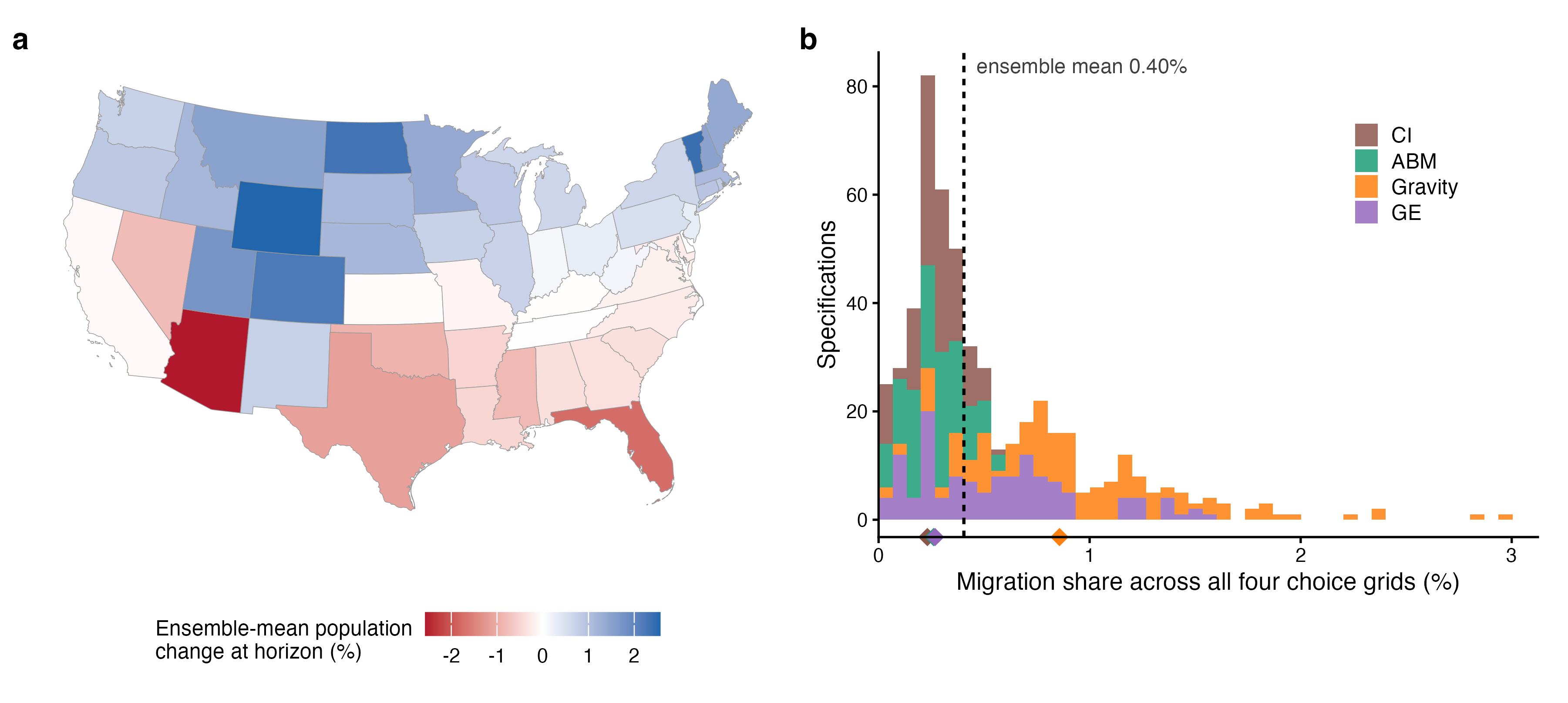}
    \caption{
    \textbf{Multi-model ensemble view of the projected redistribution.}
    \\ \small
    \textbf{(a)} The equal-weight ensemble mean of the four preferred models' projected population change at the 25-year horizon under the extreme scenario ($\approx$2$\,^\circ$C) for each state. 
    \textbf{(b)} The ensemble migration share: the distribution of the migration share pooled across all four approaches' implementation choices (520 specifications). Diamonds below the axis mark each approach's preferred model. The dashed line is the equal-weight mean of the four preferred models (0.40\%).
    }
    \label{ED: ensemble}
\end{figure}

\begin{figure}
    \centering
    \includegraphics[width=.95\linewidth]{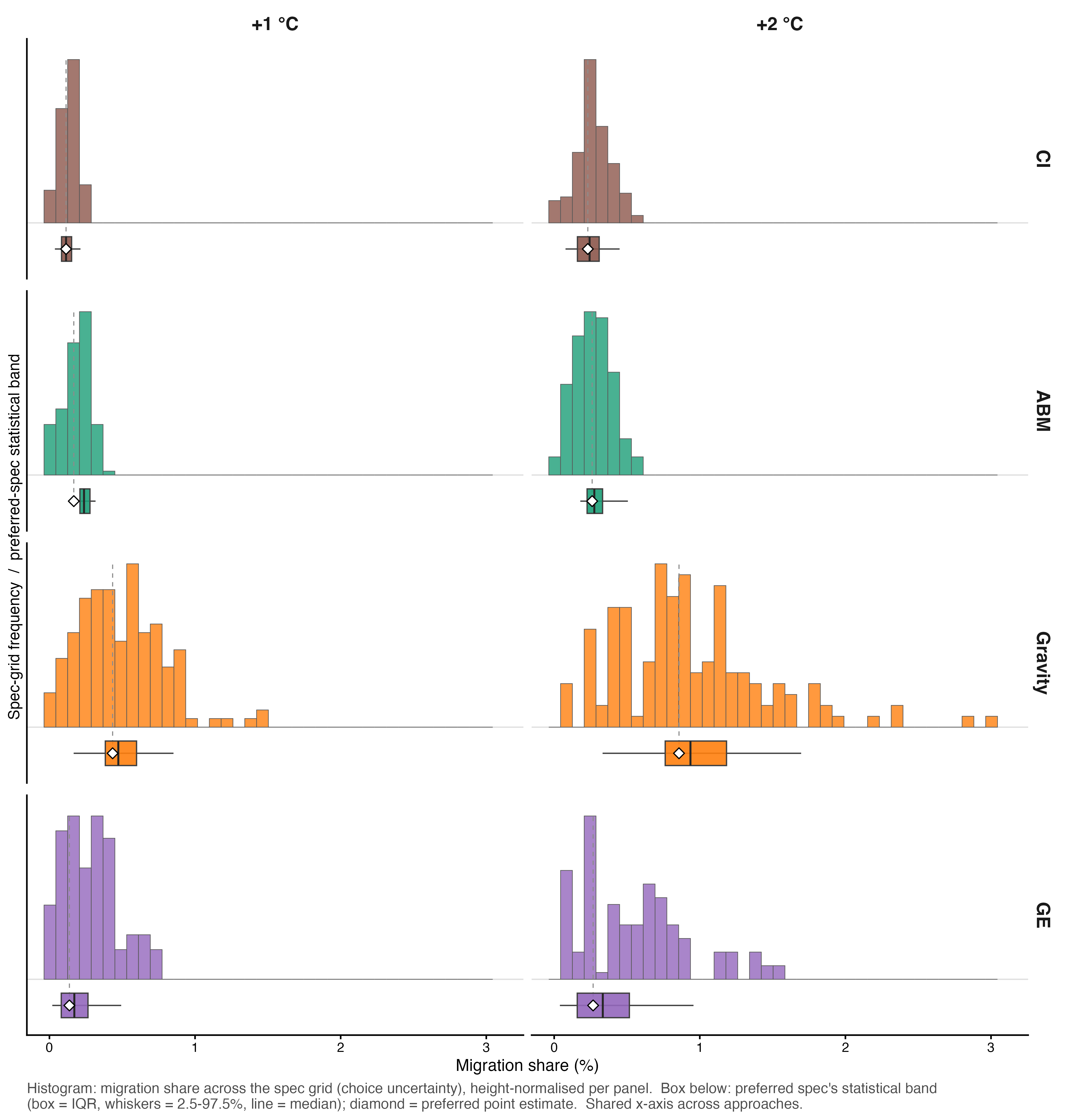}
    \caption{
    \textbf{Distribution of the migration share across the choice grid, with the
    preferred model's statistical band.}
    \\ \small
    Rows are approaches; columns are the moderate ($+1\,^\circ$C) and extreme ($+2\,^\circ$C) warming scenarios. In each panel the histogram reflects the distribution of the migration share across the full implementation choice grid (choice uncertainty), while the box plot directly below it reflects the preferred model's statistical uncertainty (box = interquartile range, whiskers = 2.5--97.5\%, line = median; diamond = preferred point estimate). Choice uncertainty is comparable to or wider than statistical uncertainty for every approach in both scenarios. This is a two-scenario version of the extreme-warming panel in Fig.~\ref{fig: results 2}B.
    }
    \label{ED: spread}
\end{figure}

\begin{figure}
    \centering
    \includegraphics[width=\linewidth]{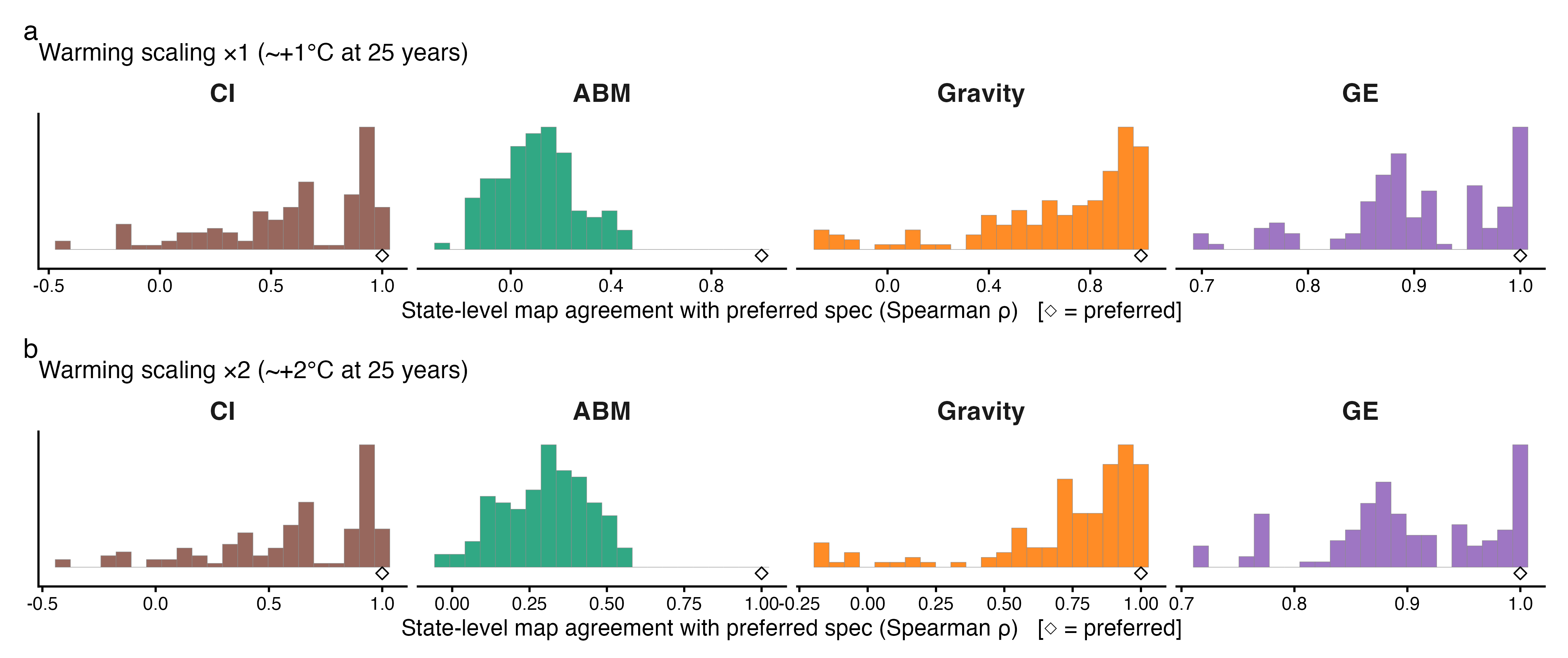}
    \caption{
    \textbf{Choice spread in the geography of the projection.}
    \\ \small
    For each approach, the rank correlation (Spearman $\rho$) of each specification's state-level population changes with those of the preferred model ($\diamond$, $\rho=1$ by construction), at warming scalings $\times1$ \textbf{(a)} and $\times2$ \textbf{(b)}.
    }
    \label{ED: map choice}
\end{figure}

\begin{figure}
    \centering
    \includegraphics[width=.8\linewidth]{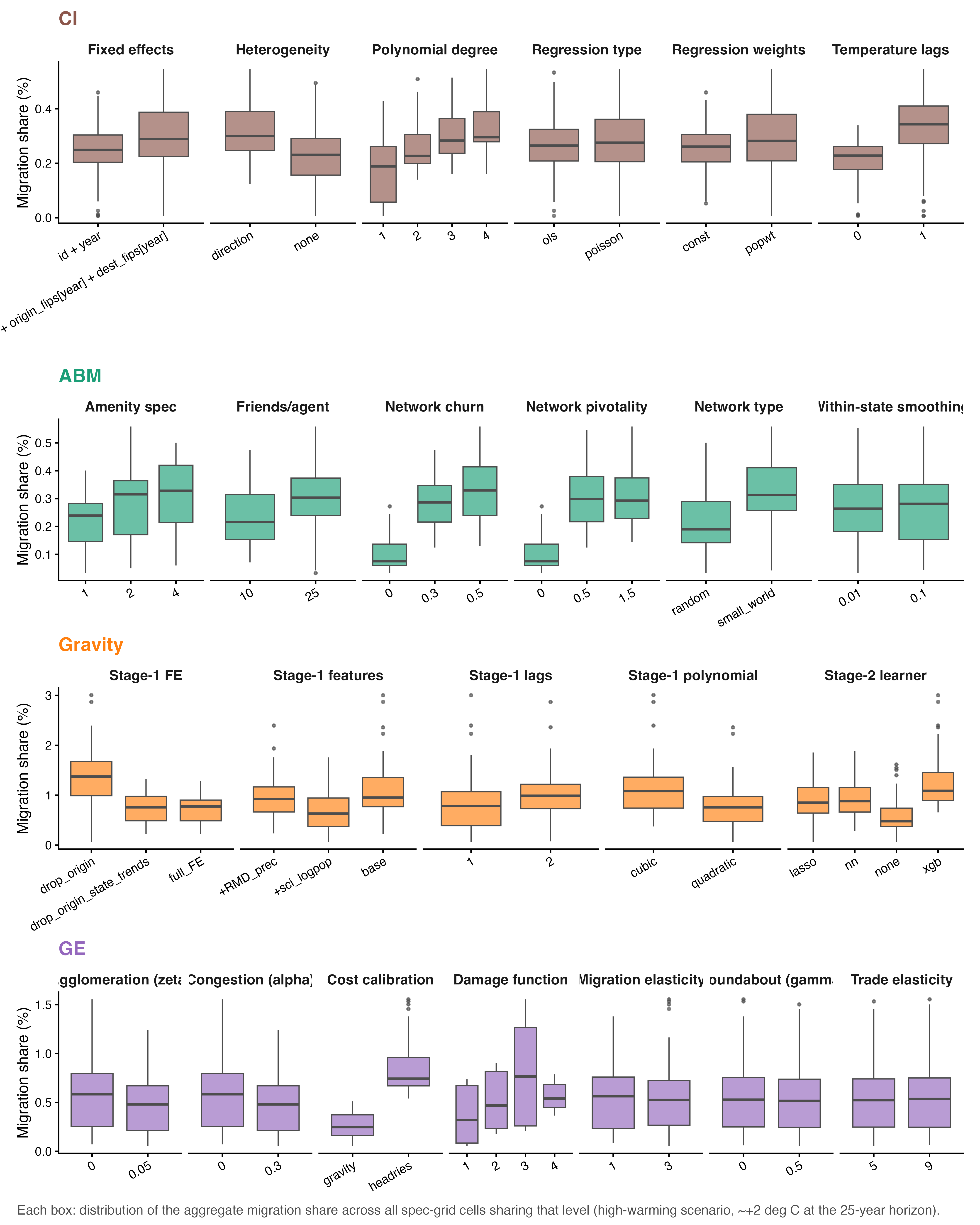}
    \caption{
    \textbf{Marginal effect of each implementation choice on the migration share.}
    \\ \small
    One row per approach (causal inference, agent-based, gravity, general equilibrium), for the extreme-warming scenario ($\approx+2\,^\circ$C at the 25-year horizon). Box plots show the distribution of the aggregate migration share (Equation \ref{eq : migration share}) across every specification in the choice grid that shares a given choice indicated by the x-axis. This is an alternative representation of the summary plot shown in main text Fig.~\ref{fig: results 2}C.
    }
    \label{ED: marginal}
\end{figure}

% \begin{figure}
%     \centering
%     \includegraphics[width=.8\linewidth]{figs/ED_fig9.png}
%     \caption{
%     \textbf{Temporal stability of the preferred models.}
%     \\ \small
%     Each approach's preferred model is re-estimated independently on the two halves of the migration panel and on the pooled panel. Inputs with no within-panel time variation (e.g., interstate trade flows and the social-connectedness network), the projection baseline, and the projection itself (25-year horizon, extreme scenario, $\approx$2$\,^\circ$C) are held fixed identical across samples.
%     \textbf{(a)} Migration-share trajectories over the horizon for each estimation sample.
%     \textbf{(b)} State-level projections at the horizon, by approach (rows) and estimation sample (columns).
%     All values are point estimates. Splitting the panel in two roughly doubles sampling uncertainty, so part of the cross-era spread in our estimates here reflects expected statistical noise rather than true instability.
% }
% \label{ED: decades}
% \end{figure}

\clearpage
\endgroup

\clearpage \newpage 
\section*{Supplementary Tables}
% ============================================================================
% Extended Data figures. Generated by code/3_compare/ED_fig*.R and copied into
% figs/ by code/run_all.sh. Do NOT hand-edit the PNGs; regenerate from the
% pipeline. \input from DRAFT.tex under \section{Extended Data Figures}.
% ============================================================================
% \begin{table}
%     \centering
%     \footnotesize
%     (figs/table_choices.tex deleted 2026-09-16: dead, and it still encoded the
%      superseded grid sizes -- GE 144, total 536, vs the correct 128 / 520)
%     \caption{
%         \textbf{Overview of specifications implemented for each approach.}
%         \\ \small
%         Left hand column in each table (No.) indicates the number of values each choice takes in our implementation. Middle column (Choice) indicates the category of choices. Right column indicates the range of values for each implementation choice we consider in our main text analyses. 
%     }
%     \label{tab:spec_choices}
% \end{table}\

\begin{table}[!htbp]
    \centering
\caption{
        \textbf{Datasets used in the analysis by approach.}
    }
    \label{tab:datasets}
    \footnotesize
    % table_datasets.tex --- census of every dataset used in the analysis and which
% approach consumes it. Verified against code/1_clean/ and 2_analysis/* (2026-06).
% A bullet means the approach's estimator / calibration actually uses that variable
% (not merely that it is present in the shared reg_data.csv panel).
% \input from sections/appendices/SI_figs.tex inside a table environment.
\resizebox{.9\textwidth}{!}{%
\begin{tabular}{@{}p{0.215\textwidth} p{0.185\textwidth} p{0.34\textwidth} cccc@{}}
\hline
 & & & \multicolumn{4}{c}{Used by} \\
\cline{4-7}
Dataset & Source & Variables & CI & ABM & Gravity & GE \\
\hline
IRS Statistics of Income migration & US IRS (via \citet{hauer_irs_2019} replication) & Bilateral state-to-state migration flows; tax-exemption counts as the population/agent base (1990--2010) & $\bullet$ & $\bullet$ & $\bullet$ & $\bullet$ \\
ERA5 / ERA5-Land reanalysis & ECMWF / Copernicus \cite{hersbach_era5_2020, munoz-sabater_era5-land_2021} & Population-weighted annual mean temperature (and precipitation) by state-year & $\bullet$ & $\bullet$ & $\bullet$ & $\bullet$ \\
Climate Impact Lab US projections & Climate Impact Lab (SSP3-7.0) & Projected state temperature under warming; the future-climate forcing & $\bullet$ & $\bullet$ & $\bullet$ & $\bullet$ \\
State economic activity & \citet{mohaddes_climate_2023} replication package & Real gross state product& & & $\bullet$ & $\bullet$ \\
Social Connectedness Index & Meta / Facebook Data for Good (Oct.\ 2021) & State-pair social connectedness; anchors the friend network / network covariate & & $\bullet$ & $\bullet$ & \\
Centers of Population 2010 & US Census Bureau & State population centroids $\rightarrow$ bilateral great-circle distance (moving-cost proxy) & & $\bullet$ & $\bullet$ & $\bullet$ \\
Commodity Flow Survey 2012 (PUMF) & US Census Bureau & Interstate trade flows $\rightarrow$ trade costs $\tau_{ij}$ & & & & $\bullet$ \\
State inequality / income shares & \citet{frank_frank-sommeiller-price_2015} & Inequality covariates (relative mean deviation) & & & $\bullet$ & \\
\hline
\end{tabular}}

\end{table}

\begin{table}[!htbp]
    \centering
\caption{
        \textbf{Synthesis: strength of evidence for policy-relevant statements, by approach and pooled.}
        \\ \small
        Each cell reports the strength of evidence (Low / Medium / High) that the statement holds, evaluated over that approach's full ensemble of implementation choices (Fig.~\ref{fig:approach pipelines}) and the preferred-model bootstrap. The Ensemble column pools across approaches. The first row is evaluated at the $\times1$ scaling ($\approx$1\,$^\circ$C); all others at $\times2$ (Fig.~\ref{ED: forcing}).
        Levels are computed directly from the model ensemble: for the first two statements, the share of specifications supporting it (Low $<\!1/3$, Medium $<\!2/3$, High otherwise); for the third, the factor by which the full uncertainty range (choice grid or preferred-model bootstrap, 97.5th percentile) exceeds the central estimate (Low $<\!1.5\times$, Medium $<\!2.5\times$, High otherwise); for the fourth, the share of within-approach variance attributable to implementation choice rather than statistical estimation.
    }
\label{Table: comparison}
    \small
    % AUTO-GENERATED by code/3_compare/table1.R -- do not edit by hand.
% Cells are strength-of-evidence levels (Low/Medium/High) computed from the
% model ensemble; rules are in table1.R and the draft caption.
\begin{tabular}{@{}p{7.6cm}cccc|c@{}}
\hline
 & CI & ABM & Gravity & GE & Ensemble \\ \hline \multicolumn{6}{@{}l}{\textit{What the models imply about climate-driven migration}}\\ Moderate warming ($+1\,^\circ$C) alone relocates more than 3\% of the population & Low & Low & Low & Low & Low \\ Warming raises the populations of cold states and lowers those of hot states & High & High & High & High & High \\ Accounting for the full uncertainty, relocation could be at least double the central estimate & Medium & Medium & High & High & Medium \\ \hline \multicolumn{6}{@{}l}{\textit{Where the disagreement comes from}}\\ Implementation choices contribute as much uncertainty as statistical estimation & Medium & Medium & High & High & High \\ \hline
\end{tabular}

\end{table}

\clearpage \newpage 
\section*{Supplementary Text}
This SI Appendix details the methods used in the four-approach climate-migration model intercomparison analysis. 

\begin{itemize}
    \item Section~\ref{ap:data} describes the datasets and the construction of the warming forcing; 
    \item Section~\ref{ap: proof : E(M)=m} shows that the observed migration rate is an unbiased estimator of the underlying migration probability that every approach targets; 
    \item Section~\ref{ap:common} details the common structure of all four approaches, and what each approach identifies; 
    \item Sections~\ref{ap:CI}, \ref{ap:ABM}, \ref{ap:Gravity}, and~\ref{ap:GE} give the full specification of the causal-inference, agent-based, gravity, and general equilibrium approaches respectively.
\end{itemize}

\clearpage
\section{Data and forcing construction}\label{ap:data}

This appendix documents the datasets that enter the intercomparison and how we construct each variable. All four approaches are estimated on a common panel of the $48$ contiguous US states (i.e., Alaska, Hawaii, and the District of Columbia are excluded).

\paragraph{Migration.} Bilateral migration flows come from the IRS county-to-county migration series, measured as the number of persons represented on a tax return. We aggregate the county-to-county flows to state-to-state flows. These flow data are the same as those used in \citet{hauer_irs_2019}. We transform this data to a complete bilateral panel and generate zeros for state-pair-years in which no migration is observed. To protect confidentiality, the IRS suppresses county-to-county flows that are below a threshold (fewer than ten movers), pooling them into a residual ``other'' destination. We drop this unattributable residual before we collapse the county data to states. The bilateral migration rate is $M_{ijt}=L_{ijt}/N_{it}$, where $N_{it}$ is the origin's filer \emph{base} (its total exemptions in the previous year) while $L_{ijt}$ are the interstate \emph{flows} between origin state $i$, destination state $j$, in year $t$. Using the state tax bases $N_{it}$, we impute and retain ``self-flows'' ($i=j$), since they supply the ``stayer'' counts used by the gravity and agent-based normalisations and are used in migration cost estimation by the general equilibrium model. The usable data span $1991$--$2010$ (1990 is excluded from estimation as our self-flow imputation requires data at year $t-1$).

\paragraph{Temperature (in sample).} The key treatment variable is each state's popu\-lation-weighted annual mean near-surface ($2\,$m) air temperature, in $^\circ$C. To calculate this, we weight gridded daily temperature reanalysis data by gridded population to a daily state series and average within the calendar year. The reanalysis product is the ERA5-Land \cite{munoz-sabater_era5-land_2021}, generated using Copernicus Climate Change Service information from the ERA5 reanalysis \cite{hersbach_era5_2020}. We use gridded population data from LandScan Global 2000 \cite{dobson_landscan_2000}. The polynomial specifications use powers $T_{it}$, $T_{it}^2$, $\dots$ of this annual mean, and one- and two-year lags are constructed for the lag choice. 

\paragraph{Precipitation.} Origin precipitation enters the causal-inference and gravity specifications as a control: each state's population-weighted annual \emph{total} precipitation (and its powers and lags), from the same ERA5-Land pipeline as temperature (in metres of water equivalent).

\paragraph{Climate projection (warming forcing).} The forcing is the SSP3-7.0 projected annual mean temperature. We take the median projected $2020$--$2040$ mean for each state and convert it to $^\circ$C. We convert its anomaly relative to the historical reference period into a per-year increment between the two periods' midpoints ($1995$ and $2030$) and apply that increment linearly from the baseline year, so the $25$-year horizon carries $\approx0.98\,^\circ$C under WS$\times1$ scaling. This increment is added to each state's in-sample baseline temperature $\bar T_i$ to form the projected path, and the warming-scaling factor (WS$\times1$/WS$\times2$) multiplies the anomaly as in Section~\ref{ap:common}. These projected temperatures are the state-level SSP3-7.0 series from the Climate Impact Lab Impact Map \cite{cil_impactmap_2023}, a probabilistic projection derived from the CMIP6 climate-model ensemble.

\paragraph{Other covariates.} Real gross state product per capita is taken from the state-level macroeconomic panel of \citet{mohaddes_climate_2023}; the bilateral social network is the Facebook Social Connectedness Index \cite{baileySocialConnectednessMeasurement2018}; bilateral distance is the great-circle distance between $2010$ population-weighted state centroids, in miles; bilateral state-to-state trade flows, used by the general equilibrium approach to calibrate trade costs, are from the $2012$ Commodity Flow Survey \cite{cfs2012}; the relative mean deviation of income (an inequality measure entering a gravity specification) is from \citet{frank2009inequality}; and state population (the IRS filer base) defines both the population weights and the baseline population vector $\bL_{0}$ used in projection.

\paragraph{Summary statistics.} Table~\ref{tab:data:summary} reports summary statistics for all the data variables used across the four approaches.

\begin{table}[t]
\centering\footnotesize
\caption{Summary statistics for the data variables used across the four approaches, over the full $48\times48$ state grid. We split summary statistics for each bilateral variable across two rows: first, statistics are shown for the self-pairs ($i=j$; e.g., stayers for migration, within-state links for the SCI, intra-state trade, and zero distance); the second row contains summary statistics for off-diagonal pairs ($i\neq j$). The panel covers years $1991$--$2010$. The self-flow migration rate can exceed $100\%$ because its denominator is the prior-year tax filer base. Origin climate and economic variables are summarised over origin state-years, and the projected warming over the $48$ states at the $25$-year horizon.}
\label{tab:data:summary}
\smallskip
% AUTO-GENERATED by code/3_compare/table_si_summary.R -- do not edit by hand.
\resizebox{\textwidth}{!}{%
\begin{tabular}{@{}l l r r r r r@{}}
\hline
Variable & Structure & Mean & SD & Min & Max & $N$ \\
\hline
Bilateral migration rate, $M_{ij}$ (\%) & $i{=}j$, $48{\times}20$ yr & 97.429 & 1.391 & 87.363 & 104.161 & 960 \\
  & $i{\neq}j$, $48{\times}47{\times}20$ yr & 0.029 & 0.075 & 0.000 & 2.456 & 45,120 \\
Bilateral migration flow (exemptions) & $i{=}j$, $48{\times}20$ yr & 4,460,810 & 4,680,796 & 374,212 & 28,681,489 & 960 \\
  & $i{\neq}j$, $48{\times}47{\times}20$ yr & 1,291 & 3,612 & 0 & 84,614 & 45,120 \\
Bilateral distance (miles) & $i{=}j$, $48$ pairs & 0 & 0 & 0 & 0 & 48 \\
  & $i{\neq}j$, $48{\times}47$ pairs & 1,033 & 600 & 37 & 2,645 & 2,256 \\
Log Social Connectedness Index & $i{=}j$, $48$ pairs & 13.40 & 0.97 & 11.01 & 15.09 & 48 \\
  & $i{\neq}j$, $48{\times}47$ pairs & 8.49 & 0.79 & 7.22 & 12.03 & 2,256 \\
Bilateral trade flow, CFS 2012 (\$m) & $i{=}j$, $48$ pairs & 770.5 & 1,598.5 & 30.8 & 10,036.2 & 48 \\
  & $i{\neq}j$, $48{\times}47$ pairs & 20.2 & 49.1 & 0.0 & 1,043.4 & 2,256 \\
\hline
Origin temperature, $T_{it}$ ($^\circ$C) & $48$ states $\times\,20$ yr & 12.4 & 4.2 & 2.9 & 23.0 & 960 \\
Origin annual total precipitation & $48$ states $\times\,20$ yr & 0.49 & 0.16 & 0.06 & 0.90 & 960 \\
Real GSP per capita (USD) & $48$ states $\times\,20$ yr & 41,282 & 8,677 & 23,269 & 71,155 & 960 \\
Origin population (IRS filers) & $48$ states $\times\,20$ yr & 4,548,116 & 4,720,806 & 393,084 & 28,832,510 & 960 \\
Income inequality (rel.\ mean dev.) & $48$ states $\times\,20$ yr & 0.814 & 0.047 & 0.721 & 0.978 & 960 \\
\hline
Projected warming, WS$\times$1 ($^\circ$C) & $48$ states & 0.98 & 0.14 & 0.65 & 1.23 & 48 \\
Projected warming, WS$\times$2 ($^\circ$C) & $48$ states & 1.96 & 0.29 & 1.29 & 2.47 & 48 \\
\hline
\end{tabular}}

\end{table}

\clearpage
\section{Linking observed migration rates to migration probability}\label{ap: proof : E(M)=m}
Since we assume the idiosyncratic utility component $\epsilon_{aijt}$ is a random variable, as in the standard random-utility model \cite{mcfadden1974conditional}, we can denote the probability that agent $a$ moves from $i$ to $j$ in period $t$ as:
\begin{align}
    m_{aijt} &=P(U_{aijt} \geq \max_{k} U_{aikt}).
\end{align}

Taking the expected value of $m_{aijt}$ over the agents in a given location gives an expression for the expected migration rate between $i$ and $j$ in period $t$. Denote the population residing in $i$ at the start of period $t$ as: $\ba^*_{it}=\{a\mid j^*_{a,i,t-1}= i\}$, and $N_{\ba^*_{it}}$ as the number of such agents. Then,
\begin{align}
    m_{ijt}:=E(m_{aijt})=\frac{1}{N_{\ba^*_{it}}}\sum_{\ba^*_{it}} m_{aijt}
    \label{eq : def : expected migration}
\end{align}

Let $L_{ijt}$ be the flow of migrants from $i \to j$ observed in the data, i.e.,
\[
L_{ijt} = \sum_{\ba^*_{it}} 1( j^*_{ait} = j)
\]
Then, the observed migration rate is,
\begin{equation}\label{eq : def : observed migration rate}
    M_{ijt}=\frac{L_{ijt}}{\sum_k L_{ki,t-1}}
\end{equation}
Note, since $i$ and $t$ here are generic, this definition is consistent with short-term, low distance migration (for example by setting $i$ equal to towns, and $t$ equal to weeks), or long distance permanent migration (let $i$ be countries, and $t$ be years or decades).

We now show that, conditional on the realised origin population $\ba^*_{it}$, the observed rate $M_{ijt}$ is an unbiased estimator of $m_{ijt}$. Conditioning on $\ba^*_{it}$ fixes both the count $N_{\ba^*_{it}}$ and the agent-level probabilities $\{m_{aijt}\}$, so that the only remaining source of stochasticity is agents' period-$t$ destination draws. Then
\begin{align*}
    E\!\left(M_{ijt}\,\middle|\,\ba^*_{it}\right)
    &= \frac{1}{N_{\ba^*_{it}}}\sum_{\ba^*_{it}} E\!\left(1( j^*_{ait}=j)\,\middle|\,\ba^*_{it}\right)
       \tag{\text{def.\ of $M_{ijt}$; $N_{\ba^*_{it}}$ fixed}}\\
    &= \frac{1}{N_{\ba^*_{it}}}\sum_{\ba^*_{it}} m_{aijt}
       \tag{\text{$E$ of an indicator $=$ move probability}}\\
    &= m_{ijt}. \tag{\text{def.\ of $m_{ijt}$}}
\end{align*} 

Averaging over realised populations gives the unconditional $E(M_{ijt})=E(m_{ijt})$. When the agents in $i$ are assumed to be ex-ante homogenous (the assumption in the gravity and general equilibrium approaches) this conditioning is immaterial, and $E(M_{ijt})=m_{ijt}$ holds unconditionally. The population-averaging matters only for models in which agents are allowed to be heterogeneous (e.g. in the agent-based model).

The above result licenses the four approaches to treat the observed bilateral migration rate $M_{ijt}$ as an unbiased estimator (conditional on the origin population) of the migration probability $m_{ijt}$ that each method targets. The approaches differ in how they specify the migration-rate generating function $f$ that generates future migration flows $m$.

\clearpage
\section{Common structure of the four implementations}\label{ap:common}

The four approaches share a common reporting structure, instantiating the framework of the Materials and Methods.

\paragraph{Shared forcing and notation.} Climate enters through the SSP3-7.0 projected temperature, reduced to a state-year scalar $T^{\mathrm{raw}}_{it}$ (each state's population-weighted annual mean). Letting $\bar T_i$ represent the baseline temperature, the temperature path applied in projection is simply,
\[
T^{\mathrm{proj}}_{it}=\bar T_i+\bigl(T^{\mathrm{raw}}_{it}-\bar T_i\bigr)\cdot\mathrm{WS},
\]
where the warming-scaling factor is $\mathrm{WS}=1$ (the native SSP3-7.0 anomaly, $\approx+1\,^\circ$C at the horizon) or $\mathrm{WS}=2$ (twice the anomaly, $\approx+2\,^\circ$C). The no-warming counterfactual holds temperature at its baseline ($\mathrm{WS}=0$). As the population distribution is not in steady state across the approaches, even absent forcing the population distribution evolves. The projection runs $25$ years forward from a baseline cross-section. We index time by years since that baseline so that $t=0$ is the baseline and $t=25$ is our horizon. The baseline is calibrated to a historical reference period --- the $2005$ cross-section in our data. 

WS$\times1$ is the SSP3-7.0 median temperature projection at the horizon (a US-average warming of $\approx+1\,^\circ$C from baseline, at the scenario's $\approx0.4\,^\circ$C/decade rate), whereas WS$\times2$ ($\approx+2\,^\circ$C) is the warming the same projection reaches around mid-century ($2040$--$2059$). We feed the same forcing to every approach. The agent-based model applies it with a one-period lag, so its terminal year reflects warming through the penultimate year.

Each approach designates a single \emph{preferred model} (main text, Materials and Methods) and embeds it in a \emph{choice grid} that enumerates the principal discretionary modelling choices (the researcher degrees of freedom). 

For each warming scenario we report three quantities, all computed on the common migration-share metric (defined in each appendix's Projection subsection, and identical across all four approaches):
\begin{description}
    \item[\textsc{None}.] the preferred-model's point estimate.
    \item[\textsc{Statistical}.] the sampling uncertainty associated with the preferred model, which is obtained by resampling its estimated parameters and propagating each draw through the projection, reported as quantiles of the resulting migration-share values.
    \item[\textsc{Choice}.] the range across modelling choices, obtained by re-projecting the model across the full choice grid (the same four quantiles).
\end{description}
Approach-specific parameters carry superscripts ($^{CI}$, $^{ABM}$, $^{Gr}$, $^{GE}$). Objects from the common framework (e.g., $L$, $M$, $m$, $T$, $t$, and the idiosyncratic shock $\epsilon$) are unsuperscripted and shared. The general equilibrium appendix (Section~\ref{ap:GE}) omits the $^{GE}$ superscript after each parameter's first definition, as flagged there, to limit the notational complexity.

\subsection{What each approach identifies}\label{ap:identifies}
Let $v_{j}^{c}(\bT)$ denote the \emph{climate-relevant value} of location $j$: i.e., the part of agents' utilities that is affected by warming, and that is common across agents (the superscript $c$ distinguishes it from the real wage $v_{jt}$ of the GE inversion, Section~\ref{ap:GE}). The ABM carries the temperature amenity only, $v_{j}^{c}=A_{j}$, while the GE model adds real income, $v_{j}^{c}=\log A_{j}+\log(w_{j}/P_{j})$. 

Because climate acts through $v^{c}$, the migration rate is a composition $m_{ij}(\bT)=f\big(v^{c}(\bT),\bX,\mu;\bbeta\big)$, where $\mu$ is the migration-cost vector (Section~\ref{ap:GE}), and, holding the other locations' values fixed, the partial derivative of a row of $f$ with respect to its own-temperature separates into two components:
\begin{equation}\label{eq : chain}
    \frac{\partial m_{ij}}{\partial T_j}
    =\underbrace{\frac{\partial f}{\partial v_j^{c}}}_{\text{mobility}}\,
     \underbrace{\frac{\partial v_j^{c}}{\partial T_j}}_{\text{marginal value}},
\end{equation}
where the mobility term $\partial f/\partial v_j^{c}$ --- how strongly flows respond to a unit of value --- is governed by the dispersion of the idiosyncratic shocks relative to the climate specific factors in the models. 

The approaches sit at different points of this factorisation. CI and gravity fit migration directly as a function of climate, and so identify only the composite $f\circ v^{c}$, reporting the product in~\eqref{eq : chain} without separating its factors. The ABM recovers $v^{c}=A(T)$ and $f$ separately, isolating the marginal amenity $\partial A/\partial T_j$. The GE model also separates $v^{c}$ (amenity and real income) from $f$, but only by \emph{assuming} a migration elasticity that migration data cannot pin down.\footnote{
Identification of the amenity component is conditional on the migration elasticity in the GE model.} 
If $f$ is increasing in value (i.e., $\partial f/\partial v_j^{c}>0$), then the \emph{location} of any peak in the damage function is robust, since $\partial m_{ij}/\partial T_j=0\Leftrightarrow\partial v_j^{c}/\partial T_j=0$. That is, the reduced form pins down the value-maximising temperature without any elasticity, whereas the \emph{size} of the slope is not: a steep response can mean either that warming hurts or that people are mobile, and separating the two requires the migration elasticity. 

This own temperature elasticity, assuming all other temperatures are fixed, is also distinct from the response to an overall warming of all units simultaneously. Equation~\eqref{eq : chain} holds the rest of the temperature vector $\bT_{-j}$ fixed and its identifying variation is purely \emph{relative} ($j$ hotter than $k$). This is a no-interference (stable-unit-treatment-value) assumption --- that one origin's migration is unaffected by other locations' temperatures --- which the reduced-form approaches require to project (Section~\ref{ap:CI}) and the structural models instead relax by explicitly modelling and re-solving. 

Warming shifts both the partial and spillover effects, with the warming-scaling factor $\mathrm{WS}$ of the shared forcing above (so $\bT=\bT(\mathrm{WS})$, $\mathrm{WS}=0$ at
baseline and $\dot T_j\equiv dT^{\mathrm{proj}}_j/d\mathrm{WS}=T^{\mathrm{raw}}_j-\bar T_j$),
the realised response is the total derivative
\begin{equation}\label{eq : totalderiv}
    \frac{d m_{ij}}{d\mathrm{WS}}
    =\underbrace{\frac{\partial m_{ij}}{\partial T_j}\,\dot T_j}_{\text{own (reported)}}
    +\underbrace{\sum_{k\neq j}\frac{\partial m_{ij}}{\partial T_k}\,\dot T_k}_{\text{rivals warm too}} .
\end{equation}
As migration probabilities are relative to each other --- $f$ is normalised over destinations, $\sum_j m_{ij}=1$ --- the part of the shift common to all locations partly cancels, so the realised cold-gain, hot-lose pattern is the \emph{differential} response across the temperature distribution (the heterogeneity of $\partial v_j^{c}/\partial T_j$). Warm $j$ alone and it simply loses, but warm everyone and a cold $j$ can gain. 

The ABM and GE models account for this natively, re-normalising the whole choice over the updated field. The reduced-form approaches report the own effect~\eqref{eq : chain} directly, and turning it into a projection composes that building block over the field under the strong assumptions of no-interference and stable-slopes.

\clearpage
\section{Causal inference}\label{ap:CI}
\label{ap:CI:full}

This appendix gives the full specification of our causal inference (CI) implementation. The preferred model is a Poisson pseudo-maximum-likelihood (PPML) bilateral migration regression with origin-by-year and destination-by-year linear trends, a cubic polynomial in origin temperature, and population weights. We accompany the preferred model with a $128$-choice grid that enumerates the principal researcher degrees of freedom, and we propagate two distinct sources of uncertainty: \emph{statistical}, from a parametric bootstrap of the regression coefficients of the preferred model, and \emph{choice}, from re-running projections across the full $128$-choice grid.

\subsection{Approach overview}

This implementation is close to \citet{baylis2025climate}, who estimate the temperature--migration relationship on US \emph{county}-level data and project it forward. Our causal-inference approach works at the state level, adds the directional-heterogeneity channel, and propagates a full choice grid rather than a single specification; but our central estimates are broadly consistent with theirs.

The CI implementation works directly with the migration-rate generating function $f$ introduced in the Materials and Methods and attempts to statistically recover its semi-elasticity with respect to origin temperature. We exploit conditionally random year-to-year fluctuations in state temperature, after partialling out a flexible set of fixed effects and trends, to identify the function $h(\bT_{it};\bbeta^{CI})$ in
\begin{equation}\label{eq:CI:eqgeneric}
    \log E\!\left( M_{ijt} \right) = h(\bT_{it};\bbeta^{CI}) + \gamma^{CI}\cdot \bW_{it}, \qquad \forall i \neq j,
\end{equation}
where $\bW_{it}$ collects fixed effects, trends, and a quadratic precipitation control, and $M_{ijt}$ is the observed bilateral migration rate (origin $i$ to destination $j$ in year $t$). The estimand of interest is the local derivative of $\log f$ with respect to origin temperature.

To see why the regression estimates that derivative, write the migration rate as $m_{ijt}=f(\bT_{it})$ (suppressing the non-temperature arguments). Taking a first-order Taylor expansion of $\log f$ in temperature about the in-sample origin mean $\bar\bT_i$, we have that,
\[
\log m_{ijt} \;\approx\; \log f(\bar\bT_i) \;+\; \left.\frac{\partial \log f}{\partial \bT}\right|_{\bar\bT_i}\!\!\bigl(\bT_{it}-\bar\bT_i\bigr) \;+\;\cdots,
\]
where the omitted higher-order terms are captured by the polynomial $h()$. The leading term $\log f(\bar\bT_i)$ is origin-specific and time-invariant, so it is therefore absorbed by the origin fixed effect. The second term is the local semi-elasticity. Provided temperature is conditionally exogenous given $\bW_{it}$ --- that is, $E[\epsilon_{ijt}\mid \bT,\bW]=0$ (where conditioning here can be interpreted as partialling out the fixed effects and time trends), the identifying assumption standard in empirical climate-impact studies (no spillovers, conditional random assignment of temperature; see e.g.\ \cite{kolstad_estimating_2020}) --- regressing $\log E(M_{ijt})$ on $h(\bT_{it})$ and $\bW_{it}$ consistently estimates $d\log f/d\bT$ at the in-sample mean.

\subsection{Preferred model}

Our preferred CI model is a Poisson PPML regression with population weighting, full bilateral fixed effects, and a cubic polynomial in contemporaneous origin temperature:
\begin{equation}\label{eq:CI:preferred}
\log E\!\left(M_{ijt}\right) = \sum_{p=1}^{3}\beta_{p}^{CI}\, T_{it}^{p}
    + \sum_{q=1}^{2}\eta_{q}^{CI}\, R_{it}^{q}
    + \alpha_{ij}^{CI} + \alpha_{t}^{CI} + \delta_{1,i}^{CI}\cdot t + \delta_{2,j}^{CI}\cdot t,\qquad \forall i\neq j,
\end{equation}
The fixed-effect block $\bW_{it} = \{\alpha_{ij}^{CI},\alpha_{t}^{CI},\delta_{1,i}^{CI}\cdot t,\delta_{2,j}^{CI}\cdot t\}$ comprises bilateral pair effects $\alpha_{ij}^{CI}$ (absorbing all time-invariant features of origin-destination pairs, including distance and historical network density), year effects $\alpha_{t}^{CI}$ (absorbing nationwide trends in migration intensity), and \emph{origin-} and \emph{destination-specific linear trends} ($\delta_{1,i}^{CI}\cdot t$ and $\delta_{2,j}^{CI}\cdot t$). The state-by-time trends absorb persistent low-frequency state-level demographic drift that would otherwise be spuriously correlated with the secular trend in temperature. The quadratic in contemporaneous origin precipitation $R_{it}$ (coefficients $\eta_q^{CI}$, shown explicitly in Equation~\ref{eq:CI:preferred}) is included in every implementation as a continuous control but is not the object of interest. The estimator is Poisson pseudo-MLE using population weights (equal to the time-average of origin-state tax filers). The Poisson specification estimates parameters with the standard semi-elasticity interpretation, and accommodates zero migration flows without ad-hoc transformations (e.g., log plus one \cite{wooldridge2010econometric,chen_logs_2024}). We drop self-flows ($i=j$) from the estimation sample, and observations with a missing migration rate (as opposed to zero) are excluded.

We select the polynomial degree $P=3$ as the preferred value because it retains the negative correlation between origin temperature and projected population change at WS$\times 2$ while allowing more curvature than a quadratic ($P=2$); our choice uncertainty includes $P\in\{1,2,3,4\}$ so sensitivity to this choice is reported explicitly.

Using the fitted model to perform projections requires some care, for which statistical theory is our guide. In the model, the high-dimensional bilateral fixed effects $\alpha_{ij}^{CI}$ are incidental parameters: in short panels (like our 20-year panel) they are not consistently estimated, so the fitted \emph{levels} $\widehat E(M_{ijt})$ inherit that inconsistency. We therefore do not project levels. Instead, we anchor our projection on the observed in-sample mean rate $\bar{\boldm}_{ij}$ and add only the temperature-driven \emph{deviation} implied by the consistently-estimated slope of $h()$ (Equation~\ref{eq:CI:proj}); the inconsistent fixed effects then cancel in this difference. Thus the object we project is the target output, that is, it represents a causal deviation from an observed baseline. %which is both why the baseline is the observed $\bar{\boldm}_{ij}$ and why the projection is insulated from the incidental-parameter problem in $\{\alpha_{ij}\}$.

\begin{figure}[t]
\centering
\includegraphics[width=0.6\linewidth]{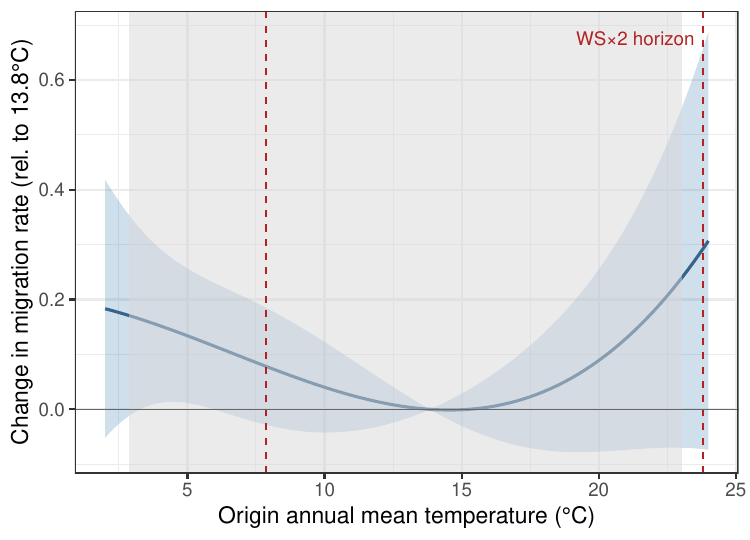}
\caption{Preferred-model temperature response function. The target parameter from the estimated response $h(T;\hat\bbeta^{CI})$ of the preferred (cubic-PPML) specification: the proportional change in the migration rate relative to the in-sample population weighted mean origin temperature ($13.8\,^\circ$C), with delta-method $95\%$ confidence bands. The grey band marks the in-sample temperature support; the dashed lines show the bounds of the WS$\times2$-projected temperatures at the $25$-year horizon across the $48$ states.}\label{fig:CI:response}
\end{figure}
% The response is U-shaped --- migration rises at both cold and hot extremes --- and the bands widen sharply where the projection extends beyond the sampled range.

\subsection{Choice grid}

We enumerate $128$ specifications (Table~\ref{tab:CI:grid}). %Four additional implementation choices (treatment variable, outcome variable, cluster level, base year of the projection) are fixed across the grid because they are dictated by the intercomparison framework and the shared dataset. The six varying axes are the ones over which the CI literature differs most heavily.

\begin{table}[t]
\centering\footnotesize
\caption{CI: The $128$-choice grid.}\label{tab:CI:grid}
\begin{tabular}{l l p{5.4cm} r}
\hline
Choice & Values & Justification & $\lvert\,\cdot\,\rvert$ \\
\hline
Estimator & \{OLS, PPML\} & PPML is the correct model when there are zero-flow cells; OLS remains a common choice in the literature & 2 \\
Fixed effects & \{full, pair $+$ year\} & full $= \alpha_{ij}^{CI}+\alpha_t^{CI}+\delta_{1i}^{CI}t+\delta_{2j}^{CI}t$; pair $+$ year retains $\alpha_{ij}^{CI}+\alpha_t^{CI}$ and drops the state-by-time trends & 2 \\
Temp.\ poly degree & \{1, 2, 3, 4\} & degree of the polynomial in $T_{it}$ & 4 \\
Weighting & \{population, equal\} & population vs.\ equal weights & 2 \\
Temperature lags & \{0, 1\} & contemporaneous vs.\ $+$ one-year lag of $T$ & 2 \\
Directional heterogeneity & \{none, by direction\} & separate response by origin--destination climate gap & 2 \\
\hline
\multicolumn{3}{l}{Cartesian product} & 128 \\
\hline
\end{tabular}
\end{table}

The implementation choices were chosen for the following reasons: first, polynomial degrees up to $P=4$ are conventional in the temperature-response literature (see, e.g., \cite{carleton_valuing_2022}). We include $P=1$ as a sensitivity row even though linear-only specifications are known to underestimate nonlinear responses. Time fixed effects range from demanding (state-specific flexible time trends) to a conventional year fixed effect, which produces a wider standard-error band but the same sign and similar point estimate (see the per-state response panels in the main text). The two weighting schemes are the two modal choices in the empirical migration literature. The OLS implementations use the level of the migration rate $M_{ijt}$ as an outcome variable rather than on its log, so zero flows enter directly as $M_{ijt}=0$ with no logarithm or ad-hoc offset (the PPML regressions accommodate zeros directly); the OLS models constitute exactly half of the $128$-choice grid. The temperature lag choices are $\{0\}$ vs $\{0,1\}$. 
% The contemporaneous and lag-1 effects are jointly significant at well below $1\%$, justifying their inclusion. %the joint significance of including leads at $l\in\{1,2\}$ is below $5\%$ while

The directional heterogeneity implementation choices split the response function polynomial in temperature into three buckets according to the relative climate of origin and destination. We assign each origin and destination state its average annual temperature, and we classify every bilateral pair by the destination-origin temperature gap: \emph{to-colder} ($C_{ij}=1$) if the destination is more than $2^{\circ}$C cooler than the origin, \emph{similar} ($C_{ij}=2$) if within $\pm 2^{\circ}$C, and \emph{to-hotter} ($C_{ij}=3$) if more than $2^{\circ}$C warmer. Our choice of cutoff, $2^{\circ}$C, is roughly half a cross-state standard deviation and splits the panel into approximately equal-mass groups. These labels are assigned from in-sample panel-average temperatures and we hold these labels fixed in our projections. That is, warming rescales the within-bucket temperature response but never reclassifies a pair across the $2^{\circ}$C boundary. This interacted specification is motivated by recent findings that climate-induced movers ``climate match'' by selecting destinations with climates similar to their origin \cite{obolensky_homeward_2024, leduc_snow_2024}:
\begin{equation}\label{eq:CI:directionhet}
\log E\!\left(M_{ijt}\right) =\sum_{c=1}^{3}\sum_{p=1}^{P}\mathbf{1}\!\left(C_{ij}=c\right)\cdot\beta^{CI}_{c,p}\,T_{it}^{p}
   + \bW_{it}.
\end{equation}

\begin{figure}[t]
\centering
\includegraphics[width=0.6\linewidth]{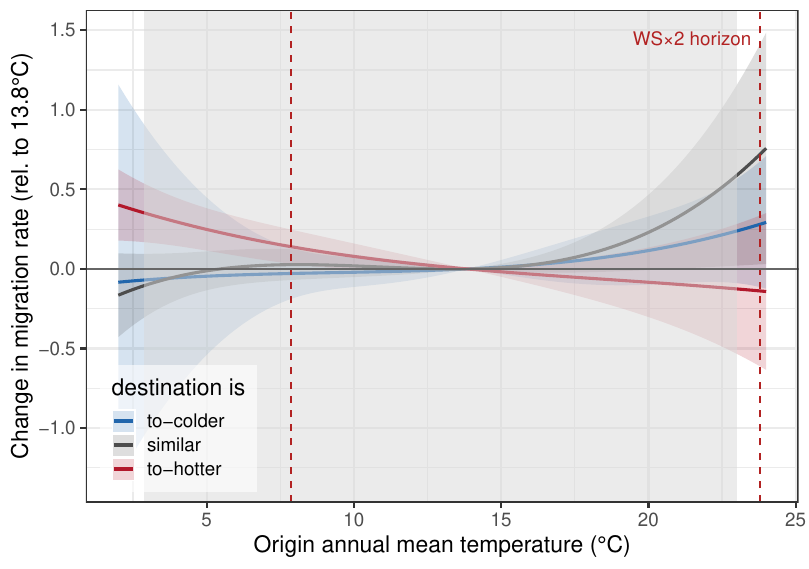}
\caption{Direction-interacted temperature response functions. Bucket-specific responses from the ``climate matching'' specification (Equation~\ref{eq:CI:directionhet}), estimated separately for pairs whose destination is colder than (\emph{to-colder}), similar to (\emph{similar}), or hotter than (\emph{to-hotter}) the origin state. Effects are plotted relative to $13.8\,^\circ$C temperature, with delta-method $95\%$ confidence bands. Shading and dashed lines are the same as in Figure~\ref{fig:CI:response}.}\label{fig:CI:response:het}
\end{figure}

\paragraph{Pinned choices.} The following choices are held fixed across all $128$ implementations. The treatment variable is population-weighted annual average origin temperature (a single state-year scalar; we do not enumerate over alternative climate indices such as growing-season temperature, which are the subject of a complementary literature). The outcome variable is the gross bilateral migration rate $M_{ijt}$; we exclude same-state non-movers from the regression but recover the diagonal post-estimation through the column-sum constraint. Standard errors are clustered at the origin level to permit arbitrary serial dependence within an origin's bilateral panel. The projection baseline is the in-sample average migration rate $\bar{\boldm}_{ij}$ (the within-pair time mean of the \emph{observed} rate over 1991--2010; the migration rate in year $t$ is built from the $t\!-\!1\!\to\!t$ flow, so the first in-sample rate is for 1991), consistent with the framework described in the Materials and Methods; this choice fixes the linear-extrapolation anchor point.

\subsection{Estimation}

Each model is fit either by Poisson pseudo-maximum-likelihood (via PPML-`HDFE') or by ordinary least squares (OLS). We cluster standard errors at the origin-state level. For the preferred model, we retain the estimated variance-covariance matrix of the temperature coefficients $\hat\bbeta^{CI}$ (denoted $\hat\Sigma$) to perform a parametric bootstrap and obtain our estimates of the approach's statistical uncertainty.

For the parametric bootstrap, we draw $K=500$ coefficient vectors $\bbeta^{(k)}\sim\mathrm{MVN}(\hat\bbeta^{CI},\hat\Sigma)$ and propagate each through the projection. To be clear, our bootstrap is a \emph{coefficient resample}, not a data refit. Our bootstrap captures sampling uncertainty in the estimated coefficients, conditional on the model specification. It is computationally cheap because no re-estimation is required per draw. Following the cross-approach convention, the headline propagates the $K=500$ draws through the preferred model alone, while every other model is evaluated at its coefficient mean to estimate the implementation choice uncertainty.

\subsection{Projection}

For each estimated model and each coefficient draw $\bbeta^{CI,(k)}$, we construct the projected migration rate from the in-sample baseline plus a first-order expansion through the model's polynomial $h$. The functional form of the update depends on the estimator. For PPML choices the update is \emph{multiplicative}:
\begin{equation}\label{eq:CI:proj}
\widehat{m^{CI,(k)}_{ijt}(\bT)} = \bar{\boldm}_{ij}\left[1 + h\!\left(\bT_{it};\hat{\bbeta}^{CI,(k)}\right) - h\!\left(\bar\bT_{i};\hat{\bbeta}^{CI,(k)}\right)\right],
\end{equation}
which respects the semi-elasticity interpretation of the PPML coefficients. For OLS choices the update is instead \emph{additive}, $\widehat{m^{CI,(k)}_{ijt}} = \bar{\boldm}_{ij} + \bigl[h(\bT_{it};\hat{\bbeta}^{CI,(k)}) - h(\bar\bT_{i};\hat{\bbeta}^{CI,(k)})\bigr]$, reflecting that the OLS coefficients are derivatives of the level of $M_{ijt}$ rather than of its log. Here $\bar{\boldm}_{ij}$ is the within-pair time-average of the observed bilateral rate, $\bar\bT_i$ is the 1991--2010 origin mean temperature, and $\bT_{it}$ is the SSP3-7.0 projected origin temperature in year $t\in\{0,\dots,25\}$ (years since the baseline) at warming scaling factor WS$\in\{1,2\}$ (the projection is anchored at the base value and scaled, $\bT^{\mathrm{proj}}_{it}=\bar\bT_i + (\bT^{\mathrm{raw}}_{it}-\bar\bT_i)\cdot\mathrm{WS}$). For the preferred model ($P=3$, no interaction, no lag), $h(\bT;\bbeta)=\sum_{p=1}^3\beta^{CI}_p T^p$; for directional-heterogeneity models, the projection applies the bucket-specific coefficients to each bilateral pair according to its $C_{ij}$ label, and for one-lag models we sum the temperature difference over the contemporaneous and one-year-lagged terms. We recover the diagonal $\widehat{m^{CI,(k)}_{iit}}$ by using the column-sum constraint $\sum_{j}m_{ijt}=1$ (Equation~\ref{eq:Leq}). For negative predicted rates, we clip the projection at $0$ before applying the constraint. The implied population reallocation is then
\[
\widehat{\Delta\bL}^{CI,(k)}_{25} = \left(\prod_{\tau=1}^{25}\widehat{\boldm}^{(k)}_{\tau} - \prod_{\tau=1}^{25}\bar{\boldm}\right)\bL_{0},
\]
where each product runs over the $25$ annual transition matrices from the baseline to the horizon and $\bL_{0}$ is the baseline origin-filer vector. This gives a horizon population vector under WS$\times 1$ and WS$\times 2$ for each $(\text{model},\text{draw})$ pair. We compute the aggregated target output (migration share at WS$\times 2$) from the resulting $L_0$ (no-warming) and $L_1$ (with-warming) trajectories via the migration-share metric used elsewhere in this paper (Equation~\ref{eq : migration share}). Here, $L_{1,i,25}$ and $L_{0,i,25}$ are the with-warming and no-warming populations of state $i$ at the $25$-year horizon, and $L_{i,0}$ is its baseline population. Total population is conserved over the horizon. %, so the denominator is immaterial; we use the baseline population for definiteness.

\subsection{Uncertainty quantification}

We separately report three types of uncertainty for each warming scenario:
\begin{description}
    \item[\textsc{None.}] The point estimate from the preferred model at the coefficient mean $\hat\bbeta^{CI}$. The other $127$ models contribute their own point estimates, which enter only the \textsc{Choice} band.
    \item[\textsc{Statistical.}] The $\{q_{2.5}, q_{25}, q_{75}, q_{97.5}\}$ quantiles of the $K=500$ projected migration-share values for the preferred model, capturing sampling uncertainty in $\hat\bbeta^{CI}$ at the chosen specification.
    \item[\textsc{Choice.}] The same four quantiles of the $128$ projected migration-share values across the full implementation choice grid, each evaluated at each model's coefficient mean. This captures choice (researcher-degree-of-freedom) uncertainty.
\end{description}

\subsection{Limitations and robustness}

Four caveats deserve emphasis. \emph{First}, the linear extrapolation in Equation~\ref{eq:CI:proj} assumes that the local derivative $d\log f/d\bT$ estimated in-sample applies at the projected WS$\times 2$ temperature for every state. Every one of the $48$ states has its horizon WS$\times 2$ temperature outside its 1991--2010 sampled range --- on average $+0.8\,^{\circ}$C beyond the hottest year observed in sample, and $+1.3\,^{\circ}$C at most (distinct from the full WS$\times 2$ anomaly relative to the average year, $\approx+2\,^{\circ}$C, reported in Table~\ref{tab:data:summary}): the projection is mechanically out-of-sample at the state level, so projection requires believing the estimated polynomial represents migration behaviour at the extrapolated temperature. We include the temperature-polynomial-degree choices to expose this sensitivity: as $P$ increases, the variance of the projected migration share grows because higher-order polynomials extrapolate more aggressively, even though they fit better within sample, a classic bias-variance trade-off. This is most acute for the choices that combine the quartic ($P=4$) temperature response polynomial with directional heterogeneity. We include such models among our 128, but these models have poor fit (substantial estimated parameter uncertainty) and projections should be read accordingly. \emph{Second}, the estimator is bilateral and partial: it recovers an origin-temperature semi-elasticity pair by pair, but migration is a choice among \emph{all} destinations, so a state's in- and out-flows depend on the relative attractiveness of every alternative --- the multilateral resistance to migration \cite{bertoli_multilateral_2013} --- which a local, pair-by-pair slope does not capture. \emph{Third}, migration is a long-run decision, whereas identification here comes from short-run, year-to-year temperature fluctuations; the recovered response is therefore a short-run elasticity that may understate the long-run adjustment to a permanent change in climate. \emph{Fourth}, the approach recovers only the slope of the migration-rate generating function at a single point; it cannot speak to nonlinear adaptation, equilibrium feedback, or social-network effects --- which motivate the gravity, GE, and ABM approaches respectively.

\clearpage
\section{Agent-based}\label{ap:ABM}
\label{ap:ABM:full}

This appendix gives the full specification of our agent-based-model (ABM) implementation. The preferred ABM is an amenity-only multinomial-logit migration model with social-network rewiring: a population-weighted amenity regression, a small-world friendship network of mean degree $10$, within-state smoothing $\nu^{ABM}=0.01$, and dynamic rewiring with churn $\sigma_0^{ABM}=0.5$ and pivotality $\kappa^{ABM}=1.5$. We accompany the preferred ABM with a $120$-choice grid over the amenity-coefficient specification, network topology, average friends per agent, the smoothing parameter, and the rewiring regime, and we propagate two distinct sources of uncertainty: \emph{statistical}, from $51$ draws of the amenity-coefficient posterior of the upstream amenity regression; and \emph{choice}, from re-running the projection across the full $120$-choice grid.

\subsection{Approach overview}

Our ABM is a discrete-time multinomial-logit migration model that simulates the location decisions of $100{,}000$ representative agents across the $48$ contiguous US states over the $25$-year projection horizon (from the baseline, $t=0$, to $t=25$). Climate enters utility through the destination-temperature amenity $A_{jt}$. The strength of this channel is calibrated externally (Section~\ref{ap:ABM:calib}); the contribution of this approach is to embed it in a model that includes agent-level social networks.

The ABM is stochastic, and it is the only one of the four approaches that produces \emph{realisation-level} migration counts rather than expected rates. We therefore run it $N_{\mathrm{sim}}=10$ times under independent shock (and network) realisations and average the per-state population trajectories across the $10$ runs \emph{before} forming the migration-share metric --- the metric is a convex sum of absolute differences, so averaging afterwards would bias it upward by Jensen's inequality. We use common random numbers across choices, so that differences between models reflect their parameters rather than simulation noise. Aggregate statistics like our target output are then computed by averaging across 10 runs per model implementation or parameter draw.

\subsection{Preferred model}

Each agent $a$ resident in state $i$ at the end of year $t-1$ chooses a destination $j$ in year $t$ by maximising a Gumbel-shocked utility,
\begin{equation}\label{eq:ABM:utility}
\begin{aligned}
U_{aijt} &= \underbrace{\gamma^{ABM}\,\log \widetilde{G}_{aj,t-1}}_{\substack{\text{social-network} \\ \text{pull}}}
  + \underbrace{A_{jt}\bigl(\bbeta^{ABM},T_{jt}\bigr)}_{\substack{\text{destination} \\ \text{temperature amenity}}}
  + \underbrace{\alpha_j^{ABM}}_{\substack{\text{location} \\ \text{fixed effect}}}
  - \underbrace{\delta^{ABM}(d_{ij})}_{\substack{\text{distance} \\ \text{cost}}}
  + \,\sigma^{ABM}\,\epsilon_{aijt}, \\
  &\qquad \epsilon_{aijt}\overset{\mathrm{iid}}{\sim}\mathrm{Gumbel}(0,1).
\end{aligned}
\end{equation}
We define each term in turn.

\paragraph{Social-network pull, $\gamma^{ABM}\log\widetilde{G}_{aj,t-1}$.} Agents are pulled toward states where their friends already live. The term acts on a within-state-smoothed \emph{friend share} rather than a raw count: with $g_{aj,t-1}$ the number of $a$'s friends resident in $j$ at the close of $t-1$ and $N_a$ the agent's total number of friends,
\begin{equation}\label{eq:ABM:gshare}
\widetilde{G}_{aj,t-1} = (1-\nu^{ABM})\,\frac{g_{aj,t-1}}{N_a} + \nu^{ABM}\,\bar S_j,
\end{equation}
where $\bar S_j$ is the (sum-normalised) average SCI weight to destination $j$ and $\nu^{ABM}$ is the smoothing parameter ($=0.01$ in the preferred model). The ``random surfer'' smoothing parameter $\nu^{ABM}\bar S_j$ keeps $\widetilde{G}_{aj,t-1}>0$ for every destination, so the logarithm of $G$ is always defined (i.e., never zero) and each state carries a small information weight even when agent $a$ has no friends there. The coefficient $\gamma^{ABM}$ is the coefficient on $\log\mathrm{SCI}$ in the gravity regression (Section~\ref{ap:ABM:calib}); it multiplies the log smoothed share, not a raw log count.

\paragraph{Why the network forces an agent-level simulation.} The friend share $\widetilde{G}_{aj,t-1}$ is specific to each individual agent $a$. Two agents residing in the same origin state generally have friends in different destinations, so their social-pull terms differ and consequently their behavior will differ. The network enters utility as a genuine agent-level variable that is not iid across agents, periods, or states. It has no ``sufficient statistic'' (i.e., appropriate aggregate variable) that can be described at the state-pair-year level. In other words there is no representative-agent reduction that preserves it. This is exactly why the ABM must be \emph{simulated agent-by-agent}. Unlike the gravity and GE approaches, flows in the agent-based model cannot be represented by a closed-form bilateral gravity equation at the state-pair level or solved as a fixed point equation in state-pair aggregates: doing so would average away the individual information sets that drive the dynamics.

\paragraph{Destination temperature amenity, $A_{jt}(\bbeta^{ABM},T_{jt})$.} Climate enters utility only through the amenity term. We specify that the  amenity is a quadratic in the destination's own temperature, $A_{jt}=\beta^{ABM}_1 T_{jt}+\beta^{ABM}_2 T_{jt}^2$, with coefficients common across states, so cross-state variation in $A_{jt}$ comes from temperature levels rather than state-specific slopes. The coefficients are estimated in the gravity regression below (Section~\ref{ap:ABM:calib}). Warming shifts each state's $A_{jt}$ heterogeneously, spurring climate migration.

\paragraph{Location fixed effect, $\alpha^{ABM}_j$.} The `intercept' of the amenity is a time-invariant index of destination attractiveness, absorbing everything about $j$, like size, wages, housing, and other unmodelled amenities not already captured by temperature, social networks, or geographic position (by way of the distance costs). The $\alpha^{ABM}_j$ are \emph{not} read off the regression: to obtain them, we perform a ``Berry inversion'' (Section~\ref{ap:ABM:calib}) so that the ABM's choice rule reproduces the observed baseline population \emph{shares} \cite{berry1995automobile}. This is critical, because the bilateral-flow PPML returns destination effects that are contaminated by its own fixed-effect block. The Berry inversion inverts the observed shares using the choice probabilities (with the estimated coefficients on temperature, network, and distance variables) to recover location fixed effects that rationalized the observed data as the outcome of the choice process. 

\paragraph{Distance cost, $\delta^{ABM}(d_{ij})$.} We fit an additional bilateral moving cost, parameterized as a function of distance terms (including home-bias) in the gravity regression (Section~\ref{ap:ABM:calib}). Because it depends only on the origin-destination pair, it carries no agent-level heterogeneity, in contrast to the network term.

\paragraph{Idiosyncratic taste shock, $\sigma^{ABM}\epsilon_{aijt}$.} Each agent draws a vector of taste shocks distributed i.i.d.\ Gumbel across destinations. Thus, the choice is a multinomial logit, similar to the GE and Gravity approaches. The Gumbel scale parameter $\sigma^{ABM}$ governs the level of idiosyncratic noise relative to deterministic utility, and hence the overall propensity to move. We calibrate $\sigma^{ABM}$ to match the observed move rate (Section~\ref{ap:ABM:calib}).

\paragraph{Network construction.} The preferred social-network specification is a \emph{small-world graph} \cite{watts_collective_1998} anchored to the Facebook Social Connectedness Index (SCI), whose connectedness falls steeply with bilateral distance (Figure~\ref{fig:ABM:diag}a). It is constructed in three stages from the SCI matrix $G$ (with a fixed random seed shared with the calibration step, so the inverted $\alpha^{ABM}_j$ is solved against the realised network). First, a \emph{ring lattice} of degree equal to the mean degree $\bar d$ is built \emph{within each state}, connecting each agent to its $\lfloor\bar d/2\rfloor$ nearest neighbours on each side of the ring (the high local clustering that gives the graph its small-world property); an optional within-state softening parameter (set to $0$ throughout, so the within-state lattice is left intact) would rewire within-state edges. Second, each state $i$ is assigned a cross-state rewiring probability $\phi^{ABM}_i = 1 - G_{ii}/\sum_j G_{ij}$, the SCI-implied share of $i$'s connectedness that points outside the state; the $\phi^{ABM}_i$ are then rescaled by a common factor so that the realised cross-state edge fraction matches the target fraction implied by the SCI-weighted feasible-pair counts $G_{ij}N_iN_j$ (capping at $1$). Third, each edge is rewired to a cross-state destination with probability $\phi^{ABM}_i$, the destination state $j\neq i$ drawn with probability $\propto G_{ij}N_j$ and a random agent in $j$ selected as the new endpoint. The realised average degree is therefore approximate (states with few agents have lower effective degree, and rewiring conserves edge count): the preferred mean degree of $10$ targets roughly $5\times10^{5}$ undirected edges across the $10^{5}$-agent simulation.

\paragraph{Dynamic rewiring.} The network is \emph{dynamic}: at the end of each year, for every agent that \emph{moved}, friendships are re-sampled. An agent with current degree $d_a$ loses each existing friend independently with probability $\sigma^{ABM}_- = \sigma^{ABM}_0/(1+d_a/\bar d)$ (so high-degree agents are stickier), and gains new friends in its destination state in number $\sim\mathrm{Poisson}\!\left(\sigma^{ABM}_+\cdot n^{\mathrm{lost}}_a\right)$ with the pivotality multiplier $\sigma^{ABM}_+ = \max\!\left(1+\kappa^{ABM}(d_a/\bar d-1),0\right)$, where $\bar d$ is the reference (mean) degree. The multiplier $\sigma^{ABM}_+$ holds network size stable in expectation when $d_a=\bar d$ (gains replace losses one-for-one) and implements a rich-get-richer mechanism when $d_a>\bar d$ (high-degree agents gain more than they lose). New friends in the destination are drawn uniformly from agents currently resident there. The preferred values are $\sigma^{ABM}_0=0.5$ (the network ``churn'' parameter) and $\kappa^{ABM}=1.5$ (the ``pivotality'' parameter). Taken as a single five-component implementation choice, this rewiring regime is the largest driver of implementation choice uncertainty across the ABM's models: the static regime ($\sigma^{ABM}_0=\kappa^{ABM}=0$) sits well below the median of the $120$-choice migration-share distribution, with a group mean about a third of the fully dynamic regime's. The one-at-a-time sensitivity in Fig.~\ref{fig: results 2}C instead attributes the largest \emph{local} spread around the preferred model to the amenity specification, because it varies the churn ($\sigma^{ABM}_0$) and pivotality ($\kappa^{ABM}$) parameters separately and so never reaches the static regime, which requires both to be zero.

\subsection{Choice grid}

Our ABM choice grid enumerates $120$ models across the five implementation choices that we view as  consequential discretionary modelling choices for our ABM approach (Table~\ref{tab:ABM:grid}).

\begin{table}[t]
\centering\footnotesize
\caption{ABM: The $120$-choice grid.}\label{tab:ABM:grid}
\begin{tabular}{@{}l p{3.5cm} p{5.6cm} r@{}}
\hline
Choice & Values & Justification & $\lvert\,\cdot\,\rvert$ \\
\hline
Amenity regression & \{pop.-weighted, unweighted, dest.-trend\} & upstream temperature-amenity specification (cubic excluded) & 3 \\
Network topology & \{small-world, random\} & SCI-anchored vs.\ degree-matched random graph & 2 \\
Mean degree & \{10, 25\} & friends per agent & 2 \\
Within-state smoothing & \{0.01, 0.10\} & smoothing parameter $\nu^{ABM}$ & 2 \\
Rewiring regime & 5 levels & static $+$ $2\times2$ (churn $\times$ pivotality) & 5 \\
\hline
\multicolumn{3}{l}{Cartesian product} & 120 \\
\hline
\end{tabular}
\end{table}

The three amenity-regression specifications span the modal Poisson-PPML choices in the gravity literature: population-weighted, unweighted, and with destination-time trends. These differ in the moment of the data they target and in their out-of-sample extrapolation behaviour. 

The five rewiring regimes are: \emph{static} ($\sigma^{ABM}_0=0$, $\kappa^{ABM}=0$); \emph{low-churn / low-pivotality} ($\sigma^{ABM}_0=0.3, \kappa^{ABM}=0.5$); \emph{high-churn / low-pivotality} ($\sigma^{ABM}_0=0.5, \kappa^{ABM}=0.5$); \emph{low-churn / high-pivotality} ($\sigma^{ABM}_0=0.3, \kappa^{ABM}=1.5$); \emph{high-churn / high-pivotality} ($\sigma^{ABM}_0=0.5, \kappa^{ABM}=1.5$, the preferred model). The $2\times 2$ design over churn and pivotality is motivated by the distinct roles these parameters play: $\sigma^{ABM}_0$ scales the magnitude of per-mover friendship turnover, $\kappa^{ABM}$ governs how aggressively high-degree agents accumulate ties relative to low-degree agents. Holding the two implementation choices separate prevents confounding the magnitude and the heterogeneity of network rewiring. When $\sigma^{ABM}_0=0$ the rewiring machinery is disabled and $\kappa^{ABM}$ is set to $0$, so the static regime is a single choice rather than two.

The two mean-degree values ($10$ and $25$) reflect two assumptions on neighbourhood size. The two smoothing values ($\nu^{ABM}=0.01$ vs $\nu^{ABM}=0.10$) govern how much we let the agent-level dynamics matter in Equation~\ref{eq:ABM:gshare} (when $\nu^{ABM}=1$, the model can be represented in aggregates); smoothing also keeps the log-share term defined for agents with no friends in a destination. The network topology implementation choices contrast the SCI-anchored small-world topology with the behaviour induced by a degree-matched random graph (sampled directly from the SCI-weighted block-pair probabilities $G_{ij}N_iN_j$, without the ring-lattice clustering step designed to fit the small-world graph); the choice of a random graph serves as a null in which the local clustering structure of friendships is removed.

\paragraph{Pinned choices.} Population is $100{,}000$ agents in all implementations (a balance between simulation noise and tractability; for implementations with $N_{\mathrm{agents}}=10^6$ in pilot runs the central tendency was unchanged). The simulation runs over the $25$-year horizon, indexed $t\in\{0,\dots,25\}$ (years since the baseline). The number of independent shock realisations per implementation is $N_{\mathrm{sim}}=10$. We calibrate the Gumbel scale parameter $\sigma^{ABM}$ to match the empirical year-1 move rate of $1.5\%$, separately for each (amenity regression, network topology, mean degree, smoothing) combination. The destination-fixed effects $\alpha^{ABM}_j$ are estimated using the Berry inversion to match the baseline population vector, again per choice combination. We do not enumerate choices over $\sigma^{ABM}$ or $\alpha^{ABM}_j$ as both are pinned by external moment conditions.

\subsection{Estimation and calibration}\label{ap:ABM:calib}

\begin{figure}[t]
\centering
\footnotesize
\includegraphics[width=\textwidth]{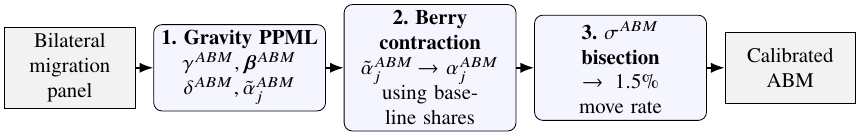}
\caption{The ABM calibration pipeline. We use a Poisson gravity regression to recover the behavioural elasticities and damage function parameters; then, we use a Berry contraction to invert the destination amenities to match observed baseline population shares given those parameters; finally, we use a one-dimensional bisection to find the logit scale parameter that matches the historical average mobility rate. No step requires searching the joint parameter space or simulating the full ABM.}\label{fig:ABM:calib}
\end{figure}

The ABM is calibrated in three steps, all of which are performed prior to simulation and run \emph{sequentially}; i.e., the two moment conditions are matched one at a time, not jointly. Figure~\ref{fig:ABM:calib} summarises the pipeline.

\begin{figure}[t]
\centering
\includegraphics[width=\linewidth]{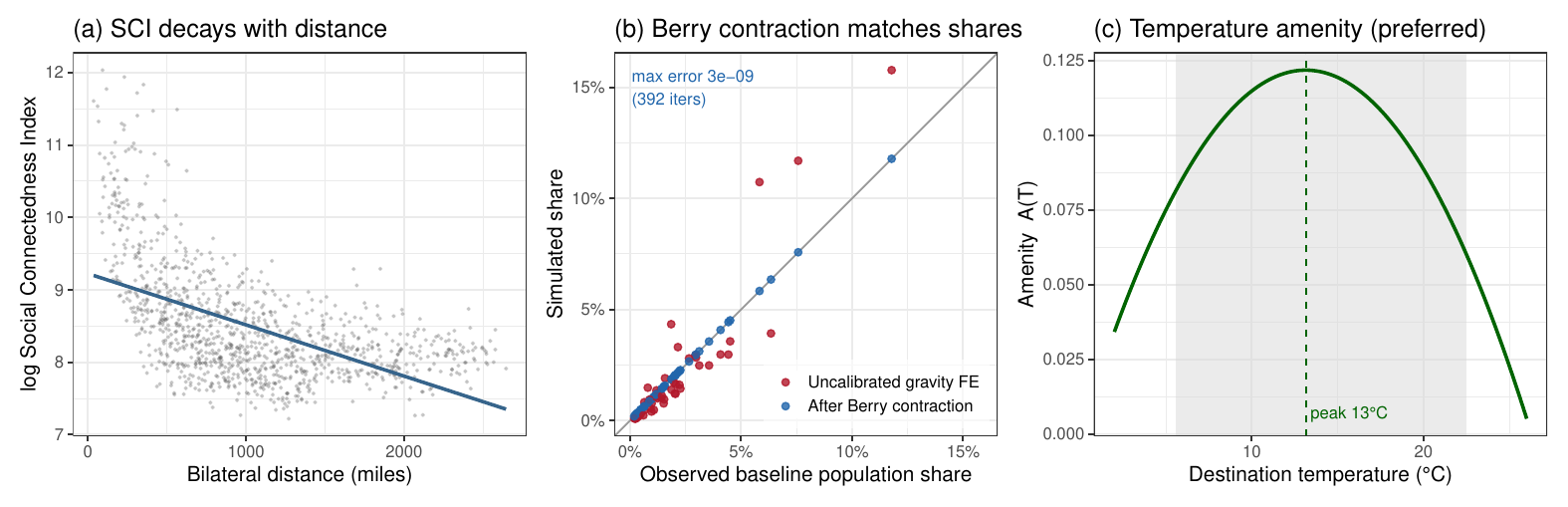}
\caption{ABM diagnostics. \textbf{(a)} Facebook Social Connectedness falls steeply with bilateral distance --- the locality that motivates anchoring the friendship network in a small-world graph. \textbf{(b)} The Berry contraction drives the simulated baseline population shares onto the observed shares (the $45^\circ$ line; maximum error $3\times10^{-9}$), whereas the raw, uncalibrated gravity destination fixed effects do not reproduce them. \textbf{(c)} The preferred-model destination temperature amenity $A(T)=\beta^{ABM}_1 T+\beta^{ABM}_2 T^2$ is concave, peaking near $13\,^\circ$C; the grey band is the in-sample range of state baseline temperatures.}\label{fig:ABM:diag}
\end{figure}

\paragraph{From the utility model to a gravity regression.} The structural parameters are recovered \emph{before} any simulation, by exploiting the fact that the agent-level logit aggregates to a gravity equation. Under the choice rule (Equation~\ref{eq:ABM:utility}) the probability that an agent in $i$ selects $j$ is proportional to $\exp(V_{aij}/\sigma^{ABM})$, where the deterministic utility is $V_{aij}$. Replacing the agent-specific friend share with its origin-level average --- using the aggregate SCI matrix $\mathrm{SCI}_{ij}$ in place of the realised $\widetilde G_{aj}$, which holds in expectation at the calibration baseline --- makes $V$ separable into origin, destination, and bilateral pieces, so the expected bilateral flow takes the log-linear gravity form
\begin{equation}\label{eq:ABM:gravity}
\begin{aligned}
\log E\!\left(m_{ijt}\right)
&= \gamma^{ABM}\log \mathrm{SCI}_{ij}
   + \delta^{ABM}_1\log d_{ij}
   + \delta^{ABM}_2(\log d_{ij})^2 \\
&\quad
   + \beta^{ABM}_1(T_{jt}-T_{it})
   + \beta^{ABM}_2(T_{jt}^2-T_{it}^2)
   + \xi^{ABM}_{it}
   + \tilde \alpha^{ABM}_j,
   \qquad i\neq j.
\end{aligned}
\end{equation}
with origin-by-year effects $\xi^{ABM}_{it}$ and destination effects $\tilde \alpha^{ABM}_j$ (an origin-specific self-flow term carries the diagonal). It is estimated by population-weighted Poisson pseudo-maximum-likelihood, clustered on origin. Because $\xi^{ABM}_{it}$ absorbs the origin component of the temperature gap, the amenity coefficients $(\beta_1^{ABM},\beta_2^{ABM})$ are identified from \emph{destination} temperatures, which is what licenses reading off the destination amenity $A_{jt}=\beta^{ABM}_1 T_{jt}+\beta^{ABM}_2 T_{jt}^2$ (concave, peaking near $13\,^\circ$C; Figure~\ref{fig:ABM:diag}c); the distance terms give the cost $\delta^{ABM}(d_{ij})$ and the log-SCI coefficient gives $\gamma^{ABM}$. The simulation then \emph{reintroduces} the agent-level network heterogeneity that this aggregation averaged away.

\emph{Step 1 (gravity calibration).} The coefficients $(\bbeta^{ABM},\gamma^{ABM},\delta^{ABM},\tilde \alpha^{ABM}_j)$ are estimated by the population weighted PPML fit of Equation~\ref{eq:ABM:gravity} on the bilateral migration panel, clustered on origin state; this is the same regression family used in the gravity approach (Appendix~\ref{ap:Gravity}). The specifications differ in their fixed-effect block and weighting. The bilateral-flow contribution is mapped to a structural distance cost $\delta^{ABM}(d_{ij})$, so $\delta^{ABM}$ is positive off-diagonal (a cost of moving) and negative on the diagonal (a home-bias bonus).

\emph{Step 2 (Berry inversion).} The gravity regression above gives us $\tilde \alpha^{ABM}_j$, which are not the structural coefficients we need. To recover $\alpha^{ABM}_j$, we invert observed migration probabilities under the ABM's choice rule (Equation~\ref{eq:ABM:utility}), holding gravity coefficients fixed at their estimated value, to recover $\alpha^{ABM}_j$ such that the simulated baseline population vector reproduces observed shares. We do so with a contraction mapping,
\[
\alpha_j^{(\ell+1)} = \alpha_j^{(\ell)} + \left[\log s_j^{\mathrm{obs}} - \log S_j(\alpha^{(\ell)})\right],
\]
with $\alpha^{(\ell+1)}$ mean-centred after each iteration $\ell$ to fix the level (as only differences in $\alpha^{ABM}_j$ are identified; the ABM tag is suppressed in the iteration superscripts). The target $s_j^{\mathrm{obs}}$ is the baseline observed population-share vector; $S_j(\alpha^{(\ell)})$ is the mean over agents of the per-agent multinomial choice probability at the realised network. The iteration is run to a tolerance of $10^{-6}$ on $\max_j|\Delta\alpha_j|$.

\emph{Step 3 ($\sigma^{ABM}$-calibration).} The Gumbel scale is calibrated \emph{separately}, after Step~2, to match the empirical year-1 cross-state move rate of $1.5\%$ (tolerance $1e$-$3$). We take advantage of the fact that the move rate is monotone increasing in $\sigma^{ABM}$. We calibrate by first estimating migration probabilities over a grid, $\sigma^{ABM}\in\{0.1,0.3,0.5,0.7,1.0\}$, followed by bisection within the bracketing interval; each candidate $\sigma^{ABM}$ is evaluated by a short three-year ($t=0$ to $t=2$) ABM run with the Berry-inverted $\alpha^{ABM}_j$, assuming that the year-1 move rate is the no-warming baseline. Calibrated scales are $\sigma^{ABM,*}\approx 0.55$--$0.87$ across implementations (0.74 at the preferred model). Both the inverted $\alpha^{ABM}_j$ and the calibrated $\sigma^{ABM}$ are computed once per amenity regression $\times$ network topology $\times$ mean degree $\times$ smoothing choice combination and shared across the five rewiring values, since the rewiring choices affect neither the baseline population nor the year-1 move rate (calibration is performed on a static, year-1 network). 

In other words, we calibrate the model to exactly reproduce the baseline choice probabilities and migration rate for almost every parameter configuration. We hold the Gumbel draws fixed across choices, so that differences between choice combinations reflect parameter differences rather than pure simulation noise induced by the taste shocks.

\paragraph{Why targeted moment-matching.} A natural alternative would be to calibrate the parameters by brute force. Examples of this include, e.g., Approximate Bayesian Computation, or a grid search that tries many parameter combinations and keeps those whose simulated moments match the data. Such procedures are infeasible in our setting. Avoiding these brute force calibration methods is one of the methodological contributions of our ABM approach. The difficulty of the brute force approach to calibration is that the model must reproduce $48$ baseline population shares and the aggregate move rate, but the free parameters that do so (the $48$ destination effects $\alpha^{ABM}_j$ and the scale $\sigma^{ABM}$) live in a high-dimensional space, and \emph{every} candidate parameter vector requires a full stochastic simulation (averaged over $N_{\mathrm{sim}}$ shocks) to evaluate; a search dense enough to pin $48$ effects would need an astronomical number of such simulations. We instead exploit the structure of the problem to avoid joint estimation and simulation. Instead, each parameter is matched to a moment it governs: the gravity PPML recovers the bilateral and amenity parameters in a single estimation; the Berry inversion is a fast, guaranteed fixed-point map that inverts the $48$ destination effects \emph{exactly} given the estimated PPML parameters, without using any model simulation; and the logit scale is found by searching for the root of one-dimensional monotone function, which we do with  bisection method in around eight one-year model simulations. Figure~\ref{fig:ABM:diag}b shows the outcome: the calibrated baseline shares sit on the $45^\circ$ line, whereas the uncalibrated gravity destination effects do not. The whole calibration runs in seconds per implementation, rather than the simulation-days a comparable parameter search would demand. 

Our approach to calibration is facilitated by our choice of the taste shock vector. The actual distribution of idiosyncratic taste shocks, without substantially more individual level data, is unobserved and must be assumed. i.i.d. Gumbel draws allows for aggregation, and conditioning on the realized network allows us to estimate individual-level parameters from aggregate moments. Thus, in our approach to ABM, the model can be calibrated in aggregate even though it must be simulated at the agent level.

\subsection{Projection}

For each model, two scenarios are simulated: a no-warming baseline (all $T_{jt}$ held at their baseline values) and the SSP3-7.0 warming counterfactual at scaling factors WS$\times 1$ and WS$\times 2$. The ABM's output is a tensor of state-level population counts $L_{jt}^{(s)}$ indexed by year $t\in\{0,\dots,25\}$ (years since the baseline) and shock realisation $s\in\{1,\dots,10\}$. We average across the $10$ shock realisations (population is a linear functional of the per-period $\arg\max$ counts, so this is the unbiased estimate of $E[L]$) before computing the per-implementation migration share (Equation~\ref{eq : migration share}). Agent counts are converted to population units by scaling by the ratio of total population to the number of simulated agents (a constant factor that cancels in the migration-share ratio), giving the per-state population trajectories that enter the headline cross-model comparison.

\subsection{Uncertainty quantification}

We report three uncertainty types for the ABM, in parallel with the other three approaches:
\begin{description}
    \item[\textsc{None}.] The preferred model point estimate at the amenity-coefficient mean.
    \item[\textsc{Statistical}.] The $\{q_{2.5},q_{25},q_{75},q_{97.5}\}$ quantiles of the migration-share values from the preferred model, one per amenity-coefficient draw. The \textsc{Statistical} band uses $51$ draws: the mean coefficient plus $50$ random draws sampled from the \emph{origin-clustered} coefficient covariance of the population-weighted amenity regression, over the two temperature coefficients $(\beta^{ABM}_1,\beta^{ABM}_2)$. The other structural parameters --- $\gamma^{ABM}$, the distance cost, the destination effects $\alpha^{ABM}_j$, and $\sigma^{ABM}$ --- are held at their calibrated values. Fewer draws are used than the $K=500$ of the other approaches because each draw requires a full set of $N_{\mathrm{sim}}$ stochastic simulations (10 per draw); $51$ are sufficient to stabilise the reported quantiles. The band is computed on the \emph{per-state run-averaged} population vector (averaging across the $N_{\mathrm{sim}}=10$ shock realisations within each amenity-coefficient draw before the migration-share aggregation); the rationale is that the migration-share metric involves a sum of absolute differences, which is convex, so per-$(\text{draw},\text{run})$ sampling would bias the band upward by Jensen's inequality. Run-averaging recovers the $(L_0,L_1)$ pair for each amenity-coefficient draw. Aggregate-level shock variance is small (state-level shocks cancel in expectation; per-state shock noise is larger but does not materially affect the aggregate band).
    \item[\textsc{Choice}.] The same four quantiles across the $120$ implementations at the amenity-coefficient mean, capturing choice (researcher-degree-of-freedom) variance.
\end{description}
\subsection{Limitations and robustness}\label{ABM design limitations}

Several features of the ABM warrant explicit caveat. 

\emph{First,} the ABM is not designed to capture income or productivity-side responses to climate; it captures the amenity channel only. Cross-channel responses are the subject of the GE implementation (Appendix~\ref{ap:GE}), in which $\bar A$ and $\bar Z$ are both functions of $T$.

\emph{Second}, in small-population states (NV, WY, VT, ND, SD, DE) the simulation collapses to fewer than $\approx 100$ agents by the $25$-year horizon; a swing of a few agents produces $\pm 10\%$ per-state $\Delta L$, which is small-$N$ simulation noise rather than meaningful climate response.

\emph{Third}, and most importantly, our ABM sits at the simple end of the migration agent-based-modelling literature. Our model has a single agent ``type,'' one behavioural channel (a temperature amenity), and a parsimonious friendship network. We omit features that richer migration ABMs may incorporate: for example, bounded rationality, heuristic or satisficing decision rules in place of exact utility maximisation; rich agent heterogeneity by age, income, education, or housing tenure; liquidity, credit, and housing-market frictions; learning and adaptive expectations, and imperfect information beyond our social network; and endogenous local feedbacks such as congestion, wages, and prices that our general equilibrium model can capture. Our minimalism isolates the social-network channel and keeps the ABM comparable to our other three deliberately stylised approaches on all margins \emph{except} for the one that only the ABM can incorporate: the social network. This means that our ABM approach should be read as a controlled experiment in the role of one key mechanism that operates at the agent level. Adding these features is the natural direction for future work, and the choice grid here is built so that further channels could be layered on.

\clearpage
\section{Gravity}\label{ap:Gravity}
\label{ap:Gravity:full}

This appendix gives the full specification of our gravity implementation. Our preferred gravity model is a two-stage estimator: in Stage-1, we regress rescaled bilateral migration flows onto a destination fixed effect, a data-driven self-flow-by-destination anchor, and per-origin linear time trends with a Poisson pseudo-maximum-likelihood (PPML) estimator. In the second stage, we augment the Stage-1 results with a cross-validated lasso interaction layer fit on the Stage-1 residuals with a large suite of bilateral covariates including temperature. We accompany the preferred model with a $144$-choice grid, and we propagate two sources of uncertainty: \emph{statistical}, from a $K=500$ origin-clustered Dirichlet bootstrap of the preferred two-stage model; and \emph{choice}, from re-projection across the $144$-choice grid.

\subsection{Approach overview}

Our gravity implementation is built around the migration-rate generating function $f$ under multinomial choice probabilities so $m_{ijt}/m_{iit} \propto \exp\{V_{jt}-V_{it}-D(d_{ij};\delta)\}$, where $V_{jt}$ collects destination-side covariates including temperature, $V_{it}$ collects origin-side covariates, and $D(\cdot)$ proxies for bilateral moving costs (main text, Materials and Methods). That is, we again assume that agents' idiosyncratic taste shocks $\epsilon_{ajt}$ in the model \eqref{eq:eps_model} are i.i.d.\ Type-I extreme value (Gumbel), generating multinomial logit choice probabilities. Dividing the move probability $m_{ijt}$ by the stay probability $m_{iit}$ cancels the origin-specific logit denominator (the multilateral-resistance term), leaving exactly the exponentiated term. We therefore work throughout with the \emph{ratio transform} $m_{ijt}/m_{iit}$ (the bilateral migration flow relative to the origin's own stayers). 

We estimate the model in two stages. We split the choice probabilities' argument into a parametric main-effects part and a residual interaction part:
\begin{equation}\label{eq:Gravity:twostage}
\log\frac{m_{ijt}}{m_{iit}}
 = \underbrace{V_{jt}-V_{it}-D(d_{ij})}_{\text{Stage 1: PPML main-effects index}}
 \;+\; \underbrace{B\!\left(T_{it},T_{jt},\mathbf{X}_{ijt};\boldsymbol\theta^{Gr}\right)}_{\text{Stage 2: regularised interaction residual}},
\end{equation}
where Stage~1 is the standard bilateral PPML linear index in temperature, controls, and fixed effects, and $B$ is a cross-validated learner fit on the temperature$\times$covariate interactions that the additive Stage~1 omits ($\mathbf{X}_{ijt}$ collects the non-temperature covariates). The Stage 2 layer uses machine learning to predict the residual as a function of temperature and non-temperature covariates. Our approach differs from the `standard' gravity literature by using this two-step learner embedded in the multinomial choice model (which obeys adding-up constraints, thus preserving population, and capturing multilateral resistance).

\subsection{Preferred model}

Our preferred specification has the following Stage-1 regression:
\begin{equation}\label{eq:Gravity:S1}
\begin{aligned}
\log E\!\left(\frac{M_{ijt}}{M_{iit}}\right) ={}& \sum_{p=1}^{2}\sum_{l=0}^{2}\!\left[\beta^{Gr, o}_{p,l}\,T_{i,t-l}^{p} + \beta^{Gr, d}_{p,l}\,T_{j,t-l}^{p}\right]
   + \delta^{Gr}_0\,d_{ij} +
   \gamma^{Gr, o}\,\mathrm{GSP}_{i,t-1} +
   \gamma^{Gr, d}\,\mathrm{GSP}_{j,t-1} \\
   &+ \alpha^{Gr}_j + \alpha_{j}^{Gr, \,\mathrm{self}}\!\cdot\!\mathbf{1}\!(i=j) + \delta^{Gr}_i\cdot t.
\end{aligned}
\end{equation}
The regressand is the ratio transform $m_{ij}/m_{ii}$ defined in the Approach overview, which Stage 1 takes directly as its dependent variable. We define the right-hand-side components in turn.

\paragraph{Temperature and continuous controls.} Temperature, the object of interest, enters as a quadratic in both origin and destination temperature at $0$-, $1$-, and $2$-year lags, alongside continuous controls for lagged origin and destination gross state product (GSP, per filer, lag $1$) and bilateral distance (in thousands of miles). In projection the non-temperature controls are held at their baseline values, so only the temperature terms move. Thus Stage 1 resembles the specifications used in both the ABM and GE approaches.

\paragraph{Fixed effects and identification.} The Stage 1 specification controls for a destination fixed effect $\alpha^{Gr}_j$ and a per-origin linear trend $\delta^{Gr}_i\cdot t$. We do not include an origin fixed effect as it is not implied by the model (dividing by $m_{iit}$ eliminates the multilateral resistance part of the lefthandside). The per-origin linear trend instead absorbs persistent state-specific demographic drift while preserving the cross-state variation in long-run temperature that identifies the climate response.

\paragraph{Self-flow anchor.} On the self-flow rows ($i=j$) the flow equals the stayer count, so the within-origin ratio is identically one; the self-flow-by-destination dummy block $\alpha_{j}^{Gr,\,\mathrm{self}}$ absorbs this anchor, so we do not try to fit it. Moreover, it supplies the per-state home-bias coefficient, and renders the resulting $\widehat m_{ij}$ diagonal \emph{data-driven} rather than imposed. We fit Stage 1 on the full bilateral panel.

\paragraph{Stage-2 lasso residual layer.} Stage 2 models the residual term $B()$ of Equation~\ref{eq:Gravity:twostage} using a cross-validated lasso. It regresses the bilateral count on the Stage-1 prediction (as an offset) plus a penalised interaction basis,
\begin{equation}\label{eq:Gravity:S2}
\log E\!\left(\mathrm{flow}_{ijt}\right)
 = \underbrace{\log \mathrm{stayers}_{it} + \hat f^{\mathrm{S1}}_{ijt}}_{\text{offset}}
 \;+\; \sum_{k=1}^{36}\theta_k\,Z^{(k)}_{ijt},
 \qquad
 \hat{\boldsymbol\theta}=\arg\min_{\boldsymbol\theta}\Big\{\mathrm{dev}_{\mathrm{Pois}}(\boldsymbol\theta)+\lambda\,\lVert\boldsymbol\theta\rVert_{1}\Big\},
\end{equation}
where $\hat f^{\mathrm{S1}}_{ijt}$ is the fitted Stage-1 linear predictor (Equation~\ref{eq:Gravity:S1}) and the $\{Z^{(k)}\}$ are the $36$ temperature $\times$ non-temperature interactions: $12$ temperature features ($\{T,T^2\}$ for origin and destination at lags $0,1,2$) times the $3$ non-temperature features ($d_{ij},\mathrm{GSP}_{i,t-1},\mathrm{GSP}_{j,t-1}$). Using $\hat f^{\mathrm{S1}}_{ijt}$ as an offset in Stage 2 means that our learners fit only the residuals of the Stage 1 model. For the lasso, the penalty term $\lambda$ is selected by cross-validation. For the lasso, the chosen penalty, the number of interactions retained, and the fit improvement are reported in the Estimation subsection below (Section \ref{ap_sec:lasso_estimation}).

We fit all Stage-2 learners to the same training panel, with the same outcome and the same Stage-1 offset, and all share a single year-blocked partition of the sample into five folds: the lasso and the gradient-boosted trees select their tuning parameters by five-fold cross-validation over these folds, while the neural networks train on the first four blocks and use the final block for early stopping. We include gradient boosting as the frontier tree-based benchmark, as it can capture non-parametric interactions beyond those in the lasso's pre-specified set of interacted covariates. %We record hold-out performance for every cell of the grid: cross-validated deviance reduction for the lasso, cross-validated Poisson deviance for the boosted trees, and validation loss for the networks.

\begin{figure}[t]
\centering
\includegraphics[width=0.9\linewidth]{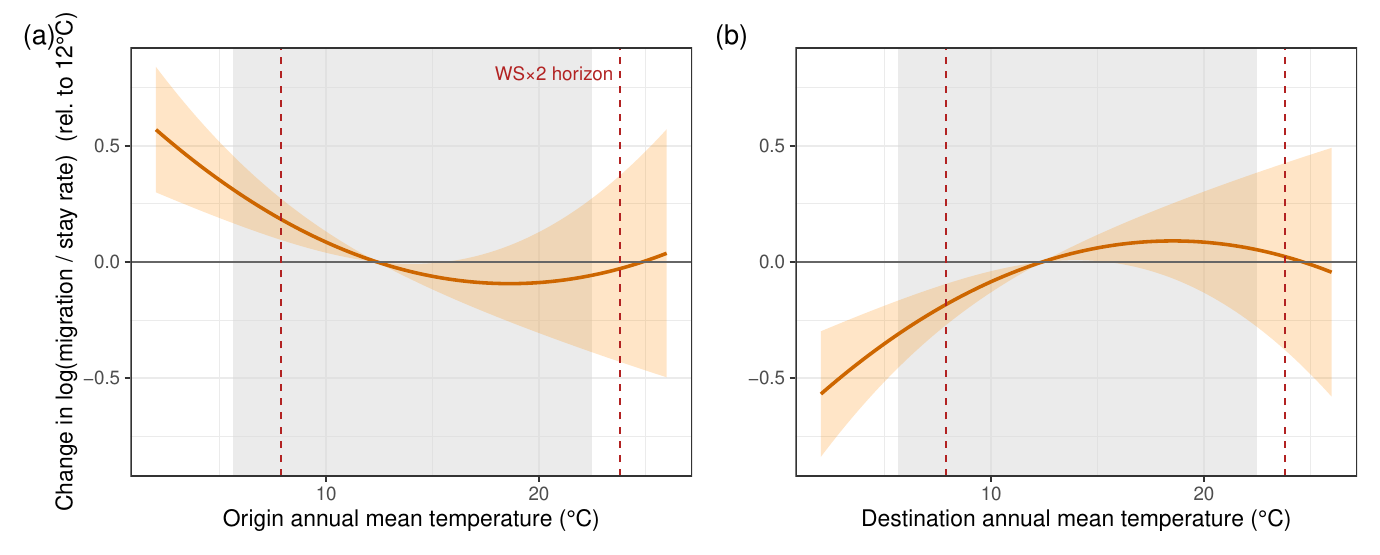}
\caption{Preferred-model temperature responses of the gravity model: the change in the log bilateral migration rate relative to staying, $\log(m_{ij}/m_{ii})$, as \textbf{(a)} the origin's and \textbf{(b)} the destination's temperature shifts permanently (summing the contemporaneous and lag-$1$/lag-$2$ terms), with delta-method $95\%$ bands and a shared vertical axis. The grey band marks the in-sample temperature support; the dashed lines bound the projected WS$\times2$ horizon temperatures across the $48$ states.}\label{fig:Gravity:response}
\end{figure}

\paragraph{Temperature responses.} Figure~\ref{fig:Gravity:response} plots our preferred model's Stage 1 temperature responses, summing the contemporaneous and lagged temperature responses. On the ``push'' side (panel a), out-migration rates, relative to staying, are elevated for cold origins, and flatten through the middle of the observed baseline temperature support. Its confidence band widens sharply where the WS$\times2$ projection extrapolates beyond the in-sample support. On the ``pull'' side (panel b), state in-migration rates are depressed at cold destinations and peak for destinations near $18^{\circ}$C. The two responses are close to mirror images (the summed linear terms are $-0.089$ and $+0.089$). In our gravity framework, bilateral rates respond to the destination-minus-origin temperature gap. %An exactly antisymmetric linear response would mute a uniform temperature shift; the projected signal therefore comes from the curvature of the response and the uneven warming across states.

\subsection{Choice grid}

We enumerate $144$ choices in Table~\ref{tab:Gravity:grid}.

\begin{table}[t]
\centering\footnotesize
\caption{Gravity: The $144$-choice grid.}\label{tab:Gravity:grid}
\begin{tabular}{@{}l p{4.2cm} p{5.0cm} r@{}}
\hline
Choice & Values & Justification & $\lvert\,\cdot\,\rvert$ \\
\hline
Stage-1 fixed effects & \{full, drop origin, drop origin $+$ trends\} & origin-FE treatment of long-run drift & 3 \\
Stage-1 controls & \{baseline, $+$ inequality/precip., $+$ SCI/log-pop.\} & controls beyond temperature & 3 \\
Temperature polynomial & \{quadratic, cubic\} & polynomial degree on $T$ & 2 \\
Temperature lags & \{lag $0$ only, lags $0$--$2$\} & lag structure & 2 \\
Stage-2 learner & \{none, lasso, neural net, gradient boosting\} & residual learner & 4 \\
\hline
\multicolumn{3}{l}{Cartesian product} & 144 \\
\hline
\end{tabular}
\end{table}

The three fixed-effect choices are central choices. The \emph{full} specification is a nearly-saturated bilateral PPML with origin, destination, and self-flow-by-destination effects. The \emph{drop-origin} specification removes the origin fixed effect entirely, allowing the secular trend in origin temperature to identify the climate response, as the macro climate-migration literature \cite{cai_climate_2016} implicitly does when it estimates panels with year fixed effects only. The \emph{drop-origin-plus-trends} specification (our preferred specification) adds an origin-specific linear trend on top, absorbing changes in population due to ``demographic drift'' while preserving the long-run temperature variation that identifies the response. All three retain the self-flow-by-destination fixed effects (i.e., state-specific ``home bias'' controls) and all three preserve the textbook negative correlation $\mathrm{corr}(T_{0},\Delta L_{25})<0$ at WS$\times 2$.

The three control sets are: \emph{baseline}, the continuous controls $\{d_{ij},\mathrm{GSP}_{i,t-1},\mathrm{GSP}_{j,t-1}\}$ only; \emph{$+$ inequality/precipitation}, which adds origin and destination income inequality (the relative mean deviation) and lagged precipitation (origin and destination); and \emph{$+$ SCI/log-population}, which adds the bilateral log Social Connectedness Index and origin/destination log-population. 

The two polynomial choices span the degrees commonly used in the literature: the quadratic retains degrees $\{1,2\}$ in temperature, the cubic degrees $\{1,2,3\}$. The two lag choices control dynamic effects: one builds temperature terms at lag $0$ only, the other at lags $\{0,1,2\}$. Our preferred model uses the latter.

The four Stage-2 learners are: \emph{none} (Stage-1 only); \emph{lasso} (the preferred Stage 2, a cross-validated lasso on temperature$\times$non-temperature interactions); a \emph{neural network} ensemble (five $64$--$32$--$1$ multilayer perceptrons); and \emph{gradient-boosted} Poisson trees. The neural network implementations are deliberately a sensitivity row rather than a candidate for the headline: Stage 1 extrapolates beyond the in-sample temperature support for every state, and at the extrapolated WS$\times 2$ temperature, neural network ensembles that fit indistinguishably in-sample produce divergent extrapolations (the well-known interpolation--extrapolation gap). The lasso is preferred because it lives within the same generalised-linear-model class as the Stage-1 PPML and so extrapolates predictably, and because its cross-validated fit is consistent across implementations without overfitting (the selection counts and deviance reduction are reported in the Estimation subsection).

\paragraph{Pinned choices.} We cluster standard errors at the origin level (using a Dirichlet bootstrap, see Estimation section below). The projection baseline is the historical reference cross-section ($t=0$, the first year of the projection horizon). All models are estimated on the same bilateral panel covering training years $1992$--$2010$: although the migration data begin in $1990$, the lag-$1$ GSP control is undefined in $1990$ and $1991$, so those rows drop out of every fit. Self-flows are retained in training in every model.

\subsection{Estimation} \label{ap_sec:lasso_estimation}

\begin{figure}[t]
\centering
\footnotesize
\includegraphics[width=\textwidth]{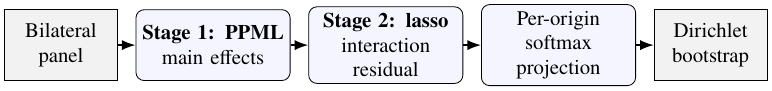}
\caption{The two-stage gravity pipeline: a Stage-1 PPML for the main effects; a Stage-2 cross-validated lasso for the temperature interactions (a Frisch--Waugh--Lovell residual layer); a per-origin softmax projection under warming; and an origin-clustered Dirichlet bootstrap for the statistical band.}\label{fig:Gravity:pipeline}
\end{figure}

Each Stage-1 specification is fit by Poisson pseudo-MLE with origin-clustered standard errors. The $36$ unique Stage-1 specifications (the product of the three fixed-effect, three control-set, two polynomial, and two lag choices, $3\times 3\times 2\times 2 = 36$ --- distinct from the $36$ candidate interactions of the Stage-2 lasso in Equation~\ref{eq:Gravity:S2}) are fit once and reused; the four Stage-2 learners are then attached to each, giving $144$ choices in total.

We implement the following Stage 2 learners. The \emph{lasso} (the preferred Stage 2) uses a (negative) Poisson log-likelihood as the loss function with an $\ell_1$ penalty scaled by $\lambda$ (standardised inputs, no intercept). The penalty $\lambda$ is chosen by $5$-fold year-blocked cross-validation (each fold splits by calendar year, which preserves within-state serial dependence in errors) to minimise the mean Poisson deviance. For the preferred model, the selected penalty is $\lambda=1.018$ and the lasso selects $24$ of the $36$ candidate interactions. The two non-preferred learners --- gradient-boosted Poisson trees (depth $5$, with early stopping) and a five-member ensemble of $64$--$32$--$1$ multilayer neural networks (i.e., perceptrons with ReLU activations and dropout, trained on the $15$ continuous features with early stopping) --- both treat the Stage 1 prediction as an offset when minimising the Poisson deviance.

In $15$ of the $144$ models --- mostly cubic-temperature models with extra controls --- the selected lasso penalty sits at the floor of the candidate grid, suggesting that a wider penalty would shrink them further. We retain these choices nonetheless, with that caveat. The preferred model is unaffected.

\subsection{Projection}

For each model across our set of choices, we form the projected migration matrix by evaluating Stage 1 (and Stage 2, if present) at the SSP3-7.0 projected origin temperature in each year, holding all non-temperature features (distance, GSP, SCI, log-population, lagged precipitation) at their baseline values. The Poisson first-order conditions guarantee the Stage 1 fit exactly replicates the baseline population distribution, but our Stage 2 modification means that this match is not exact. Under counterfactual warming, only the temperature features change. The per-state population trajectory is then forward-rolled through the migration matrices in the warming and no warming scenarios:
\[
L_{i,t+1}^{(c)} = \sum_j m_{jit}^{(c)}\!\cdot L_{j,t}^{(c)},\qquad t\in\{0,\dots,24\},\quad c\in\{0,1\},
\]
where $c=0$ is the no-warming trajectory and $c=1$ the warming trajectory (computed at both WS$\times 1$ and WS$\times 2$; the headline uses WS$\times 2$). The migration-share metric at WS$\times 2$ is $100/2\cdot\sum_i\lvert L_{1,i,25}-L_{0,i,25}\rvert/\sum_i L_{i,0}$, identical to the metric used by all four approaches. Total population is conserved over the horizon. The same per-state $L_0,L_1$ pair is the input to the \textsc{Statistical} and \textsc{Choice} bands.

\subsection{Uncertainty quantification}

We report three uncertainty types in parallel with the other three approaches:
\begin{description}
    \item[\textsc{None}.] The preferred model point estimate. The other $143$ choices contribute their own point estimates, which enter only the \textsc{Choice} band.
    \item[\textsc{Statistical}.] An origin-clustered Dirichlet bootstrap of the preferred two-stage model. We draw $K=500$ origin-level weight vectors $w^{(k)}\sim\mathrm{Dirichlet}(\boldsymbol{1})$, and on each draw re-fit \emph{both} stages: Stage-1 PPML with weights $w^{(k)}$, and Stage-2 lasso with the same weights, holding the penalty fixed at the preferred model's selected value. Each draw therefore moves the Stage-1 coefficients, the Stage-2 lasso coefficients, and the selected-feature set (the weights change which interactions are zeroed), but not the penalty level itself. The reported band is the $\{q_{2.5},q_{25},q_{75},q_{97.5}\}$ quantiles of the resulting $K=500$ migration-share values.
    \item[\textsc{Choice}.] The same four quantiles across the $144$-choice grid at each model's point estimate, capturing choice (researcher-degree-of-freedom) variance.
\end{description}

The Dirichlet primitive is origin-clustered: the same weight is applied to every $(i,j,t)$ observation sharing origin $i$, so the bootstrap mimics resampling \emph{origins} with replacement, which is the natural cluster level given that origin-level serial dependence is the main standard-error concern. The Dirichlet (rather than nonparametric) bootstrap is used since it puts continuous weights on each observation, meaning we can estimate all fixed effects in each bootstrap iteration.  The per-draw weight vector is rescaled to sum to the number of training observations, which keeps the penalty's scale relative to the likelihood constant across draws.

\subsection{Limitations and robustness}

We highlight three caveats. 

\emph{First}, the projection assumes the Stage-1 PPML semi-elasticity at the in-sample mean applies at the out-of-sample WS$\times 2$ temperature; every one of the $48$ states has its horizon WS$\times 2$ temperature outside its $1992$--$2010$ training range --- on average $+0.8\,^{\circ}$C beyond the hottest year observed in sample, and $+1.3\,^{\circ}$C beyond it at most (distinct from the full WS$\times 2$ anomaly relative to the average year, $\approx+2\,^{\circ}$C, reported in Table~\ref{tab:data:summary}) --- so every projection is mechanically an extrapolation. The temperature-polynomial choices (quadratic vs.\ cubic) expose the sensitivity; cubic specifications produce wider \textsc{Statistical} bands because cubic polynomials extrapolate more aggressively. 

\emph{Second}, the Stage-2 lasso is fit on the same panel as Stage 1, so its degrees of freedom enter the cross-validation deviance reduction but not a separately quantified standard error. The bootstrap implicitly handles this: at each Dirichlet draw, both stages are re-fit, so the resulting band absorbs the second-stage selection variance (across the $500$ draws all $36$ candidate interactions are selected on at least one draw, and none is retained on all $500$). 

\emph{Third}, the gravity approach is \emph{partial-equilibrium}: equilibrium feedback through prices, wages, and externalities is not modelled, which is the role of the GE approach (Appendix~\ref{ap:GE}). The gravity model's response is a behavioural reduced-form that conflates utility-side and equilibrium-side responses; under our preferred specification the implied migration share is the largest of the four point estimates --- roughly threefold the causal-inference, agent-based, and general equilibrium cluster --- consistent with a reduced form that translates the temperature signal into movement without the equilibrium feedback that tempers the GE response.

\clearpage
\section{General equilibrium}\label{ap:GE}

This appendix gives the full specification of our general equilibrium (GE) implementation. The preferred model is a dynamic spatial general equilibrium model with Fr\'echet migration and constant-elasticity-of-substitution-based (CES) goods trade across the $48$ contiguous states, evaluated at central migration and trade elasticities ($\varepsilon^{GE}=3$, $\sigma^{GE}=5$), and a levels-with-lag quadratic damage function. We accompany the preferred model with a $128$-choice grid --- $32$ structural choices, including two different cost calibration regimes, each fit under $4$ damage-function specifications, and we propagate two distinct sources of uncertainty: \emph{statistical}, from $K=500$ multivariate-normal draws of the preferred model's damage-function coefficients; and \emph{choice}, from re-projection across the full $128$-choice grid. 

Notation: each structural parameter carries its $^{GE}$ superscript where it is first defined; because every parameter in this appendix is specific to the general equilibrium model, the superscript is omitted thereafter for brevity ($\sigma$, $\varepsilon$, $\alpha$, $\zeta$, $\gamma$ denote $\sigma^{GE}$, $\varepsilon^{GE}$, $\alpha^{GE}$, $\zeta^{GE}$, $\gamma^{GE}$ in this appendix section).

\subsection{Approach overview}

Our GE implementation specifies the migration-rate generating function $f$ structurally: the bilateral migration rates $m_{ijt}$ are the Fr\'echet choice probabilities of a dynamic spatial general equilibrium model of the $48$ contiguous US states. Unlike the other three approaches, climate enters through temperature-driven damages to \emph{both} fundamental productivity $\bar Z_{it}$ and fundamental amenities $\bar A_{it}$, and the projected migration response is an equilibrium outcome: agents re-sort across locations while wages, goods prices, and the population distribution adjust simultaneously. The defining feature relative to the gravity and CI approaches is this equilibrium feedback --- a state with climate-damaged productivity can adapt via trade (residents consume more of their neighbours' goods) and by congestion relief (out-migration raises the real wage of those who remain) --- so the projected redistribution accounts for these general-equilibrium adjustments, rather than the ``partial equilibrium'' elasticities measured in the data.

{\bf Model environment} The economy is composed of $N$ locations indexed by $i$. Time is discrete and indexed by $t$. At the start of each period $t$, there is a distribution of population across space $L_{i,t-1}$ where $\sum_i L_{i,t-1} = \bar L$. Agents choose where to live, subject to migration costs, and how much to consume. Agents inelastically supply labour to a representative goods firm in destination earning a wage $w_i$. Each location produces a unique traded variety consumed by agents.

{\bf Agents' preferences} In period $t$, an agent $a$ residing in $i$ in period $t-1$ faces the following utility maximisation problem for location choice,
\begin{equation}
j^*_{ait} = \operatorname{argmax}_j ~ \left(V_{jt}/\mu_{ij}\right)\,\epsilon_{aijt} ,\label{eq:hh1}
\end{equation}
where $\epsilon_{aijt}$ is Fr\'echet distributed with location parameter 1 and shape parameter $\varepsilon^{GE}$. Note that the log of a Fr\'echet random variable is Type-1 Extreme Value distributed. Agents' rewards come from the solution to the following utility maximisation problem,
\begin{equation}
    V_{jt} =\max_{\{ c_k \}}~U_{aijt} =
    \underbrace{ A_{jt}}_{\substack{\text{destination} \\ \text{amenities} }} \times \underbrace{ 
    \left( 
        \sum_{k=1}^N c_k^{\frac{\sigma^{GE}-1}{\sigma^{GE}}} 
    \right)^{\frac{\sigma^{GE}} {\sigma^{GE} -1} }}_\text{consumption utility} \quad 
    \text{subject to} \quad \sum_k p_{kjt} c_k \leq w_{jt}. \label{eq:ge:utility}
\end{equation}
The maximised value $V_{jt}$ is the indirect utility of residing in $j$; it depends on the destination and period only (through local prices and the wage), not on the agent or origin, and is the object that enters the location choice~(\ref{eq:hh1}).

\noindent {\bf Goods production} Each location has a representative firm that produces a location-unique variety with technology, $y_j = Z_j L_j$. Goods are shipped with iceberg trade costs $\tau_{ij}$, so that $\tau_{ij}$ units of an $i$ good must be shipped to $j$ for one unit to arrive.

\noindent {\bf Agglomeration and congestion forces} Following a long tradition in urban and spatial economics, we allow for local externalities in the form of local increasing returns,
\begin{equation}
A_{it} = \bar A_{it} \big( L_{it} \big)^{-\alpha^{GE}}, \quad Z_{it} = \bar Z_{it} \big( L_{it} \big)^{\zeta^{GE}}. \label{eq:externality}
\end{equation}
Here, $\alpha^{GE}$ captures local congestion externalities, which are negative externalities from co-location -- increased traffic, pollution, and so on, that deteriorate local fundamental amenities $\bar A_{it}$. They may also capture the effect of rising prices of local services, like housing. $\zeta^{GE}$ captures the extent of local positive externalities from large regions, like knowledge spillovers, increased product variety, and more fluid local labour markets, all of which amplify local fundamental productivities $\bar Z_{it}$.

{\bf Definition (a period-$t$ equilibrium)} Given trade and migration cost matrices, $\{ \mu_{ij} \}$, $\{ \tau_{ij} \}$, amenities, $A_{it}$, productivities $Z_{it}$, parameters $\{ \sigma, \varepsilon, \alpha, \zeta \}$, and an initial vector of population $L_{i,t-1}$, a period-$t$ equilibrium consists of,
\begin{enumerate}
    \item all agents, taking goods prices, wages, and amenities as given, maximise (\ref{eq:ge:utility}) by optimally picking $j$ and $\{ c_k \}$;
    \item producers, taking goods prices, wages, and productivities as given, maximise profits, by optimally choosing labour demand $L_{it}$,
    \item the value of amenities and productivities endogenously update according to (\ref{eq:externality});
    \item and goods markets clear, $y_{it} = \sum_j \tau_{ij} c_{jt} L_{jt}$.
\end{enumerate}
These conditions ensure that all agents behave optimally, every agent lives somewhere, and all goods produced are consumed or `melt' in transport, and that workers earn their marginal product, $w_j=p_j Z_j$.

A dynamic equilibrium of the model is a sequence of period-$t$ equilibria interlocked through the dependence of a period-$t$ equilibrium on $L_{i,t-1}$.

A period-$t$ equilibrium of the model can then be described as a system of $2N$ nonlinear equations in the $2N$ unknowns $\{ w_{it}, L_{it} \}$,
\begin{align}
\begin{split}
    L_{jt} &= \sum_i m_{ijt} L_{i,t-1} \\
    w_{it} L_{it} &= \sum_j p_{ijt} c_{ijt} L_{jt},
\end{split} \label{eq:ge:system}
\end{align}
where the second equation writes goods market clearing in terms of \emph{values}, not quantities. The variables $c_{ij}$ and $m_{ijt}$ are endogenous and come from the functional form assumptions. In particular,
$$
m_{ijt} =
\frac{ \mu_{ij}^{-\varepsilon} \left( V_{jt} \right)^\varepsilon}
    { \sum_k \mu_{ik}^{-\varepsilon} \left( 
    V_{kt} \right)^{\varepsilon}
    },
    \quad V_{jt}
    =  \frac{A_{jt} w_{jt}} {{ P_{jt}}}
$$
where the term $P_{jt} = \left( \sum_i p_{ijt}^{1-\sigma} \right)^{\frac{1 }{ 1 - \sigma}} $, and is referred to as the \emph{price index}. Consequently $V_{jt}$ is the amenity-adjusted real wage. Prices reflect marginal costs gross of transportation costs, $p_{ij} = \tau_{ij} {w_i \over Z_i}$. Additionally, goods demand is, $c_{ijt} = \left( \frac{p_{ijt} }{ P_{jt}} \right)^{-\sigma} \frac{w_{jt}}{P_{jt}}$. The solution to the system of equations is homogeneous of degree $0$ in prices, which reflects the fact that only \emph{relative} prices matter in determining agents' utility. This fact demands that we enumerate prices in units of a good, rather than dollars, by picking a numeraire and setting one price equal to 1. The choice of numeraire has no impact on migration rates.

We assume that both fundamental amenities $\bar A_{it}$ and fundamental productivities $\bar Z_{it}$ are functions of location temperature, $T_{it}$. Thus, given $L_{i,t-1}$ and $T_{it}$, updating $L_{it}$ requires solving the nonlinear system (\ref{eq:ge:system}). This is a very rich nonlinear structure and allows for many different types of dependencies. We now discuss several examples.

First, suppose a state $i$ is negatively affected by climate, but nearby states are not. Residents of $i$ can adapt to climate change not only by migrating, but also through trade, by consuming more of their neighbours' goods instead. However, if damages from climate change are spatially correlated, a negative shock to one region may be amplified by the fact that its neighbours are also worse off. Second, this model introduces some local congestion. Suppose one location is relatively attractive following a change in temperature. In equilibrium, not all agents would want to move there. The reason is that the more people move to a location, the more output that location produces. By making that location's good relatively less scarce, its price falls -- workers in other states might consequently reap a higher wage.

\paragraph{Algorithm for computation.}

Given $L_{i,t-1}$, and current-period temperature $T_{it}$, the following algorithm computes $\{ w_{it} , L_{it} \}$. The algorithm is iterative, and begins with a guess of $w_{it}^{(0)}$ and $L_{i,t}^{(0)}$, where the superscript denotes the iteration step. A good guess for wages and population are, $L_{i,t}^{(0)}=L_{i,t-1}$ and $w_{it}^{(0)} = w_{i,t-1}$, as population movements are generally slow.

\begin{enumerate}
    \item Using $L_{i,t}^{(n)}$ and $w_{it}^{(n)}$ construct $A_{it}$, $Z_{it}$, and $P_{it}$,
    \[
    A_{it} = \bar A_{it}(T_{it}) \left( L_{it}^{(n)} \right)^{-\alpha}, \quad Z_{it} = \bar Z_{it}(T_{it}) \left( L_{it}^{(n)} \right)^{\zeta}, \quad\text{and}\quad  P_{jt} = \left( \sum_i \left( \tau_{ij} {w_{it}^{(n)} \over Z_{it}} \right)^{1-\sigma} \right)^{1 \over 1 - \sigma}
    \]
    \item Construct,
    \[
    V_{jt} = {A_{jt} w_{jt}^{(n)} \over P_{jt} }, \quad\text{and}\quad m_{ijt} = {\mu_{ij}^{-\varepsilon} ( V_{jt})^\varepsilon \over \sum_k \mu_{ik}^{-\varepsilon} ( V_{kt})^\varepsilon}
    \]
    \item Update population,
    \[
    L_{jt}^{(n+1)} = \sum_i m_{ijt} L_{i,t-1}
    \]
    \item Form a guess for the wage,
    \[
    \tilde w_{jt}^{(n+1)}  = \left(L_{jt}^{(n)} \right)^{-1/\sigma} Z_{jt}^{1-1/\sigma} \left( \sum_i (\tau_{ji})^{1-\sigma} P_{it}^{\sigma-1} w_{it}^{(n)} L_{it}^{(n)} \right)^{1/\sigma}
    \]
    \item Compute the error,
    \[
    \text{error} = \max_j \mid \tilde w_{jt}^{(n+1)} - w_{jt}^{(n)} \mid
    \]
    If the error falls below a pre-specified tolerance (in the implementation, $10^{-15}$), convergence is achieved and stop. Otherwise, update the wage,
    \[
    w_{it}^{(n+1)} = w_{it}^{(n)} + \theta \left(  \tilde w_{it}^{(n+1)} - w_{it}^{(n)} \right),
    \]
    where $\theta \in (0,1)$ is a relaxation parameter, and repeat steps 1--5 until convergence. We fix $\theta=0.8$; after each wage update the numeraire is re-imposed by normalising $w$ by its first entry.
\end{enumerate}

\paragraph{Roundabout (intermediate-input) production.} We also use a \emph{roundabout} variant of the production block as a choice, in which a share $\gamma^{GE}$ of gross output is itself used as an intermediate input. In these models, the production function for each location combines labour and an intermediate bundle $x_i$ (the same CES aggregate of state goods that consumers buy, which is priced at the same local price index $P_i$) via a Cobb--Douglas technology $Q_i = Z_i \ell_i^{\,1-\gamma} x_i^{\,\gamma}$. Under cost minimisation, the factory-gate price is
\[
p_i = c_\gamma\, w_i^{\,1-\gamma}\, P_i^{\,\gamma} / Z_i, \qquad c_\gamma = (1-\gamma)^{-(1-\gamma)}\cdot\gamma^{-\gamma}.
\]
Now, the local price index enters the cost of production: a state's goods are an input to every other state's output; a local productivity shock propagates across states through the input--output network. Because labour remains the only primary factor, GDP per capita still equals the wage, and goods market clearing --- $w_i L_i = p_i^{\,1-\sigma}\sum_j \tau_{ij}^{\,1-\sigma}\, w_j L_j / P_j^{\,1-\sigma}$ --- is nearly identical to the $\gamma=0$ case (the factor $1/(1-\gamma)$ cancels from both sides). The roundabout share therefore lives entirely inside the definition of $p$, the key equilibrium price in the model (i.e., the solution to a high dimensional system of nonlinear equations). Two consequences follow. (i) In the ``forward solve'' of the model, $p$ and $P$ must be solved jointly at fixed $(w,L)$ as a nested inner $p\!\rightleftarrows\! P$ fixed point, after which the wage update uses the modified market-clearing exponent $\xi = \sigma - \gamma(\sigma-1)$,
\[
w_i = \Big[\,c_\gamma^{\,1-\sigma}\, L_i^{-1}\, P_i^{\,\gamma(1-\sigma)}\, \tilde Z_i^{\,\sigma-1}\, \Phi_i\,\Big]^{1/\xi}, \qquad \tilde Z_i = Z_i L_i^{\,\zeta},
\]
with $\Phi_i = \sum_j \tau_{ij}^{\,1-\sigma} w_j L_j / P_j^{\,1-\sigma}$. The migration block remains unchanged. (ii) In the inversion under $\gamma\neq0$, the $(p,P)$ market-clearing fixed point is $\gamma$-invariant; $\gamma$ enters only the closed-form $Z_i = c_\gamma\, w_i^{\,1-\gamma}\, P_i^{\,\gamma} / p_i$, so the recovered $Z_i$ change with $\gamma$ even though the iteration does not (as $Z_i$ change, the damage function must be re-estimated). At $\gamma=0$, $\xi\to\sigma$, and both the forward solve and the inversion collapse exactly to the economy of the baseline model (Equation~\ref{eq:ge:system}); $p_i = w_i/Z_i$, recovering the algorithm above.

\subsection{Preferred model}

Our preferred model is $\varepsilon=3,\ \sigma=5,\ \alpha=0,\ \zeta=0,\ \gamma=0$, a gravity-based estimate of the migration and trade costs (projecting $\mu$ and $\tau$ onto distance), with the levels-with-lag quadratic damage form (damage specification $m_2$); in other words, the literature-standard migration and trade elasticities, both the congestion/agglomeration externalities and the roundabout share switched off, smoothed trade and migration costs from a gravity regression, and the modal damage specification. This implementation is the headline specification; the other $127$ models contribute their own point estimates, which enter the \textsc{Choice} band.

\subsection{Choice grid}

The grid is a $32$-choice grid --- the product of two migration-elasticity values, two trade-elasticity values, two externality regimes, two roundabout shares, and two sets of $\mu$ and $\tau$ from different calibration procedures ($2^5=32$) --- each of which is then fit under each of $4$ damage-function specifications, giving $128$ implementation choices (Table~\ref{tab:GE:grid}). The four structural parameters cannot be identified from the within-model gravity step and must be assumed; the trade and migration cost calibration approach navigates a bias-variance tradeoff \cite{dingel2026spatial}; the damage-function form is a modelling choice in the temperature-response estimation. The role of the grid is to render the resulting choice variance explicit.

\begin{table}[t]
\centering\footnotesize
\caption{GE: The $128$-choice grid ($32$ structural choices $\times$ $4$ damage functions).}\label{tab:GE:grid}
\begin{tabular}{@{}l p{2.7cm} p{6.2cm} r@{}}
\hline
Choice & Values & Justification & $\lvert\,\cdot\,\rvert$ \\
\hline
$\varepsilon$ & \{1, 3\} & migration elasticity (Fr\'echet shape) & 2 \\
$\sigma-1$ & \{4, 8\} & trade elasticity & 2 \\
$(\alpha,\zeta)$ & \{(0,0),\,(0.3,0.05)\} & congestion $+$ agglomeration externalities, off/on (varied jointly) & 2 \\
$\gamma$ & \{0,\,0.5\} & roundabout intermediate-input share & 2 \\
$\{\mu\},\{\tau\}$ & \{ Distance projected, Exact (Head-Ries) \} & Two different calibration procedures & 2 \\ 
\hline
\multicolumn{3}{l}{Structural choices (Cartesian product of the above)} & 32 \\
\hline
damage spec. & $\{m_1,m_2,m_3,m_4\}$ & quadratic-FD / levels$+$lag quadratic (pref.) / levels$+$lag cubic / pop.-weighted & 4 \\
\hline
\multicolumn{3}{l}{Total ($32\times 4$)} & 128 \\
\hline
\end{tabular}
\end{table}

The migration elasticity $\varepsilon$ governs the strength of agents' response to differences in destination utility. We bracket the consensus range with $\varepsilon\in\{1,3\}$: $\varepsilon=1$ matches roughly \citet{suarez2016benefits} (they find an estimate of $\varepsilon=1.25$) and the lower end of \citet{caliendo2019trade}; $\varepsilon=3$ is a central estimate consistent with \citet{monte2018commuting,burzynski_climate_2022}.

The trade elasticity (here $\sigma-1$) governs the substitutability of state-level goods ($\sigma$ is the elasticity of substitution across state varieties). Published estimates again span a wide range. We bracket the range $\sigma\in\{5,9\}$, anchored against \citet{broda2006globalization,simonovska2014elasticity} ($\sigma-1\approx 4$--$6$, near our central value) and the higher end of \citet{eaton2002technology} (for countries, they find a trade elasticity $\sigma-1$, of around $8$).

The externality parameters $\alpha$ and $\zeta$ govern congestion (negative amenity externality from co-location, capturing effects like local price pressure on housing) and agglomeration (positive productivity externality from co-location, capturing effects like knowledge spillovers). $\alpha$ acts only on utility, while $\zeta$ affects productivity and therefore other locations through trade. Estimates of $\alpha$ can be large (generally, it is required that $\alpha>\zeta$), while estimates of $\zeta$ tend to be near zero. We vary the pair \emph{jointly} (i.e., in lockstep) between an \emph{off} regime $(\alpha,\zeta)=(0,0)$ and an \emph{on} regime $(\alpha,\zeta)=(0.3,0.05)$, so the externality implementation choices contribute a single binary (off/on) choice rather than an independent $2\times2$ grid. The case $\alpha=\zeta=0$ shuts down both externalities and reduces the model to a pure `Armington' gravity model in goods plus frictional Fr\'echet migration; the case $(0.3,0.05)$ activates both at the upper credible bound.

The roundabout share $\gamma\in\{0,0.5\}$ governs the fraction of gross output used as an intermediate input in production. $\gamma=0$ recovers the baseline economy with linear-in-labor production, while $\gamma=0.5$ introduces production linkages that amplify how a local climate shock propagates through prices and wages locally and across space, calibrated to a value close to the U.S. intermediate input share. As with the elasticities and externalities, $\gamma$ is not identified within the model and is varied to expose its contribution to our implementation choices.

The choice of the migration and trade cost ($\mu$ and $\tau$) calibration method navigates two extremes of a bias-variance tradeoff as explained in \citet{dingel2026spatial}. We model the costs as either a two parameter function of distance (slope and intercept), estimated within a ``structural'' gravity regression, or as $N(N-1)/2$ parameters that \emph{exactly} fit the observed flows (implicitly assuming no measurement error, the so-called Head-Ries index).

The damage-function specification choices enumerate four (non-nested) strategies for estimating the temperature response of the inverted $(A_{it},Z_{it})$ series. All four share the same tight fixed-effect structure (state-by-outcome and year-by-outcome effects) and state-clustered standard errors, and differ only in functional form, left-hand-side transform, and weighting (detailed under Estimation). They are: $m_1$ a quadratic in first differences (the exact dimensional match to the projection, used as a conservative anchor); $m_2$ a quadratic in levels with a one-period lag of the outcome as a control (\emph{preferred}); $m_3$ a cubic in levels with the same lag control; and $m_4$ a population-weighted variant of $m_2$. These four trace a roughly continuous spectrum of implied redistribution and bracket the modelling choices that produce qualitatively different damage estimates in this small panel.

\paragraph{Pinned choices.} We do not enumerate over (i) the initialisation (we always initialise from the inverted baseline data, not from a forced steady state, because the model does not converge on the projection horizon if forced; we verified that the alternative initialisation produces qualitatively identical $\Delta L$ time series but a different initial-period level), or (ii) the GE numeraire (the model is homogeneous of degree zero in prices; the numeraire choice does not affect migration rates).

\subsection{Estimation}

\paragraph{Estimating the GE model}

We estimate the GE model in three steps. First, we use the model structure and data on trade and migration flows across states to recover $\tau_{ij}$ and $\mu_{ij}$. Second, we use data on population, GDP, and our estimated trade and migration costs to recover $Z_{it}$ and $A_{it}$ by solving the nonlinear system \ref{eq:ge:system}, treating these parameters as unknowns. Third, we estimate the relationship between temperature $T_{it}$, amenities $A_{it}$, and productivities $Z_{it}$.

\begin{figure}[t]
\centering
\footnotesize
\includegraphics[width=.8\textwidth]{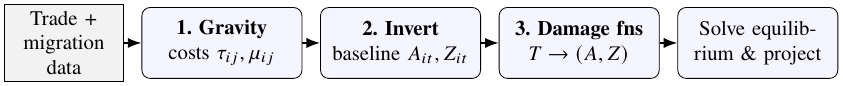}
\caption{The GE estimation pipeline: recover bilateral trade and migration costs from gravity regressions; invert the baseline equilibrium for fundamental amenities $A_{it}$ and productivities $Z_{it}$; estimate their temperature damage functions; then solve the equilibrium forward under warming.}\label{fig:GE:pipeline}
\end{figure}

Once we have conducted the three steps above, we can use the model to simulate counterfactual migration rates under a different climate. Figure~\ref{fig:GE:pipeline} summarises the pipeline.

\paragraph{Estimate $\{\tau_{ij} \}$ and $\{ \mu_{ij} \}$}

The model gives log-linear relationships between migration and trade flows, and variables governing the costs of moving goods and agents across space.

First, we note that the model delivers a log-linear relationship between migration rates and their determinants,
\[
\log {L_{ijt} \over L_{i,t-1}} = - \varepsilon \log \mu_{ij} + \varepsilon \left( V_{jt} \right) - \log \sum_k \mu_{ik}^{-\varepsilon} (V_{kt})^\varepsilon. 
\]
This equation gives us two approaches to measuring the costs $\mu_{ij}$ and $\tau_{ij}$. First, we can assume the costs are a function of distance plus a mean-one error term, and estimate with a regression model. That is,
\[
\log m_{ijt} = - \varepsilon \delta \log d_{ij} + \xi_{it} + \xi_{jt} + e_{ijt}^\mu
\]
where $\mu_{ijt}=d_{ij}^{-\delta} e_{ij}^\mu$, and $E( e_{ij}^\mu \mid d_{ij}, \xi_{it}, \xi_{jt}) = 1$, then we can estimate this relationship with a Poisson PMLE by fitting,
\[
\log E(m_{ijt}) = - \varepsilon\delta \log d_{ij} + \xi_{it} + \xi_{jt}.
\]
Subsequently we estimate $-\varepsilon \log \mu_{ij}$ with $-\widehat{\varepsilon\delta} \log d_{ij}$. In practice, we also include a dummy equal to one when $i=j$ and normalize costs by this measure so on average $\mu_{ii}$ is equal to one. Note that while $\varepsilon$ is unidentified in this regression, $\mu_{ij}$ only enters the model raised to this power. The migration-cost regression is fit on the multi-year bilateral migration panel by Poisson pseudo-MLE, with origin-by-year and destination-by-year fixed effects ($\xi_{it}=$ origin$\times$year, $\xi_{jt}=$ destination$\times$year) and a self-flow dummy; the fitted $\widehat\mu_{ij}$ is then collapsed to a single bilateral matrix and normalised by the mean of its self-flow ($i=j$) diagonal.

Likewise, using the demand equation for traded goods in values,
\[
\log p_{ij} y_{ij} = - (\sigma -1 )\kappa \log d_{ij} + \varsigma_{it} + \varsigma_{jt} + e_{ij}^\tau
\]
where again we assume the error is such that $E(e_{ij}^\tau \mid d_{ij}, \varsigma_{it}, \varsigma_{jt})=1$. Consequently, $-(\sigma-1)\log \tau_{ij}$ can be estimated with $-\widehat{ (\sigma-1)\kappa} \log d_{ij}$, again using a Poisson PMLE estimator. The regression which calibrates trade costs is estimated on a distinct dataset that no other approach uses, the $2012$ Commodity Flow Survey (CFS) (a single cross-section which we aggregate to state-to-state shipment values), which uses origin-state and destination-state fixed effects with no year dimension (in contrast to the multi-year migration regression's origin$\times$year and destination$\times$year effects). As with $\mu$, the recovered $\widehat\tau_{ij}^{\,1-\sigma}$ matrix is normalised by the mean of its self-flow diagonal so that $\tau_{ii}^{1-\sigma}$ is on the order of unity. Both regressions are fit by Poisson pseudo-MLE; the cost point estimates, not their uncertainty, are what feed the GE model.

Our alternative approach assumes no idiosyncratic error and directly recovers the migration costs by rearranging the structural gravity equations. For example, assuming $\mu_{ij}=\mu_{ji}$,
\[
\sqrt{ L_{ij} L_{ji} \over L_{ii} L_{jj}} = \mu_{ij}^{-\varepsilon}, \qquad \sqrt{ X_{ij} X_{ji} \over X_{ii} X_{jj}} = \tau_{ij}^{1-\sigma}
\]
where $X_{ij}=p_{ij}y_{ij}$; these are the so-called Head-Ries indices \cite{head2001increasing}. They exactly fit the data, but can mistake idiosyncratic noise or censoring in the data for implausibly large or small migration barriers. The advantage of using them is they can recover migration or trade corridors that do not follow a distance-based gravity law.

The cost estimates implied by the estimated gravity equations are reported in Table~\ref{table : GE : gravity} (origin- and destination-by-year fixed effects for migration, origin and destination fixed effects for trade; origin-clustered standard errors). The distance coefficient is precisely determined in both equations and the model fit is good --- in contrast to the damage-function estimates, which are statistically imprecise (see below).

\begin{table}[t]
\begingroup
\centering
\caption{Gravity (cost) estimates: our preferred calibration. The migration column carries origin$\times$year and destination$\times$year fixed effects; the trade column, estimated on a single cross-section, carries origin and destination fixed effects. Both use origin-clustered standard errors. The migration column is the multi-year bilateral migration panel; the trade column is the $2012$ Commodity Flow Survey state-to-state cross-section. In the structural inversion the trade costs are recovered from this single cross-section, so the trade regression has no year dimension.
\label{table : GE : gravity}}
\footnotesize
\begin{tabular}{lcc}
   \tabularnewline \hline \hline
   Dependent Variable: & Migration Flow& Trade Flow\\
   Model:              & (1)             & (2)\\
   \hline
   \emph{Variables}\\
   log distance        & -0.8190$^{***}$ & -0.9893$^{***}$\\
                       & (0.0860)        & (0.0535)\\
   self-flow           & 2.668$^{***}$   & 0.5180$^{***}$\\
                       & (0.4296)        & (0.1696)\\
   \hline
   \emph{Fixed-effects}\\
   origin$\times$year      & Yes         & ---\\
   destination$\times$year & Yes         & ---\\
   origin      & ---         & Yes\\
   destination & ---         & Yes\\
   \hline
   \emph{Fit statistics}\\
   Observations        & 46,080          & 2,304\\
   Pseudo R$^2$        & 0.99788         & 0.91213\\
   \hline \hline
   \multicolumn{3}{l}{\emph{Origin-clustered standard errors in parentheses}}\\
   \multicolumn{3}{l}{\emph{Signif. Codes: ***: 0.01, **: 0.05, *: 0.1}}\\
\end{tabular}
\par\endgroup
\end{table}

It is important to note that the migration elasticity $\varepsilon$ and the trade elasticity $\sigma$ are not identified in this model: the gravity regressions recover $\widehat{\varepsilon\delta}$ and $\widehat{(\sigma-1)\kappa}$ as composites, and the cost matrices $\mu_{ij}^{-\varepsilon}$ and $\tau_{ij}^{1-\sigma}$ enter the model only through these composites. We therefore take $\varepsilon$ and $\sigma$ as assumptions, calibrated from the external literature, and varying $\varepsilon$ and $\sigma$ across models shows the sensitivity of our results to alternative assumptions across the consensus range $\varepsilon\in\{1,3\}$, $\sigma\in\{5,9\}$.

\paragraph{Recover $\{A_{it}\}$ and $\{Z_{it}\}$ in sample}

For a given set of estimates for $\tau_{ij}$ and $\mu_{ij}$, we can invert the system described by \eqref{eq:ge:system} to solve for the state-level amenities and productivity. Specifically, we observe for each year $t$ the population $L_{it}$ and the population in the previous period $L_{i,t-1}$. We calculate the wage by dividing the state's GDP by its population (so $w_{it}$ is GDP per capita, which equals value added per worker because labour is the only primary factor). Given these inputs, we invert the system in two passes. \emph{First}, holding the wage $w_{it}$ and population fixed, the goods-market-clearing $(p,P)$ system is iterated to a fixed point in $p$, so that $p_{it}=c_\gamma\,w_{it}^{1-\gamma}P_{it}^{\gamma}/Z_{it}$, i.e.\ $Z_{it}=c_\gamma\,w_{it}^{1-\gamma}P_{it}^{\gamma}/p_{it}$ (which collapses to $Z_{it}=w_{it}/p_{it}$ at $\gamma=0$). \emph{Second}, with $(w,P)$ now fixed, we write $v_{jt}=w_{jt}/P_{jt}$ so that $V_{jt}=A_{jt}\,v_{jt}$; the amenity is recovered from inverting the migration flow equations, $L_{jt}=\sum_i m_{ijt}L_{i,t-1}$. These ``Fr\'echet'' shares give the fixed-point relation $A_{jt}=L_{jt}^{1/\varepsilon}\bigl(\sum_i m^{0}_{ijt}\,L_{i,t-1}\bigr)^{-1/\varepsilon}$, where $m^{0}$ is evaluated at the current amenity guess and iterated to convergence. Amenities are inverted \emph{after} productivity, because it enters only through $V_{jt}=A_{jt}w_{jt}/P_{jt}$ and therefore requires that we first construct the price index $P_{jt}$; the externality-free fundamentals $\bar A_{it},\bar Z_{it}$ are obtained simply by dividing out the congestion and agglomeration terms of Equation~\ref{eq:externality}. Because the $(p,P)$ system is homogeneous of degree zero, any constant level shift in $\log Z$ or $\log A$ is later absorbed by the fixed effects of the damage regression. The choice of numeraire has no bearing on the results. This inversion is performed conditional on a particular choice of $\varepsilon$, $\sigma$, the externality regime, and the roundabout share $\gamma$ (which, as noted, shifts the recovered $Z_{it}$ even though the $(p,P)$ iteration itself is $\gamma$-invariant).

\paragraph{Specifying a damage function}

We match the recovered amenities and productivity above to annual average temperatures and estimate the temperature response by OLS. The two outcomes are stacked into a single regression: each observation is a state-year-by-outcome triple indexed by an outcome label $v\in\{A,Z\}$, and every right-hand-side term is interacted with $v$, with state-by-outcome and year-by-outcome fixed effects and standard errors clustered by state. The outcome interaction makes every coefficient outcome-specific: that is, the temperature responses and the lagged-outcome control are estimated separately for $A$ and $Z$ rather than sharing a common slope. Doing so allows us to easily compute the coefficient covariances we need when performing our bootstrap. For the preferred (levels-with-lag quadratic) specification this is
\begin{align}
    \log A_{it} &= \beta^A_1 T_{it} + \beta^A_2 T_{it}^2 +  \rho^A \log A_{i,t-1}+\gamma^A_i + \gamma^A_t + \epsilon^A_{it}, \nonumber\\
    \log Z_{it} &= \beta^Z_1 T_{it} +\beta^Z_2 T_{it}^2 +  \rho^Z \log Z_{i,t-1}+\gamma^Z_i + \gamma^Z_t +\epsilon^Z_{it},
    \label{eq: damage func estimation ge}
\end{align}
where the lagged-outcome term enters as a control whose coefficient $\rho^m$ is \emph{not} restricted to be common across $A$ and $Z$, and the fixed effects $\gamma^m_i,\gamma^m_t$ are the outcome-interacted state and year effects (state-by-outcome and year-by-outcome). The four damage specifications differ as follows: $m_1$ replaces both sides with first differences and drops the lagged-outcome control ($d\log Y \sim d T + d T^2$); $m_2$ is the levels-with-lag quadratic above (preferred); $m_3$ adds a cubic term $\beta^m_3 T_{it}^3$; and $m_4$ is $m_2$ estimated with population weights. All four use the identical state-by-outcome and year-by-outcome fixed effects and state-clustered standard errors. The four specifications are non-nested. These modelling choices produce qualitatively different damage estimates in this small panel.

For interpretation and as a sense-check, the estimated quadratic temperature response can be re-expressed in a Gaussian ``optimal temperature'' form. Imposing that there is some optimal temperature for amenities and productivities, $\mu_m$, and that deviations from it affect the outcome according to
\begin{equation}
    D_m(T)=\exp\left\{-\left(T-\mu_m\right)^2\frac{1}{2s_m}\right\}, \quad m \in \{A, Z\},
    \label{eq: GE : struct damage func}
\end{equation}
the quadratic coefficients map to the location and shape parameters via $\beta^m_1=\mu_m / s_m$ and $\beta^m_2=-\frac{1}{2s_m}$.\footnote{Since $\hat{D}(T)=\exp \left(-\left(T-\mu_m\right)^2 / 2 s_m\right)$ implies $\log D=-\frac{1}{2 s_m} T^2+ T \mu_m / s_m-\mu_m^2 / 2 s_m$, matching coefficients against the quadratic in Equation~\eqref{eq: damage func estimation ge} gives $\beta^m_1=\mu_m/s_m$ and $\beta^m_2=-1/(2s_m)$.} We stress that this Gaussian form is \emph{not} the object that drives the projection (see Projection, below): it is used only to reparameterise the estimates for interpretation, and as a sense-check that the first-differences projection reproduces the structural $D_m(T)$ implied by $m_1$. The projection itself applies the regression temperature coefficients directly in first differences.

\begin{figure}[t]
\centering
\includegraphics[width=0.5\linewidth]{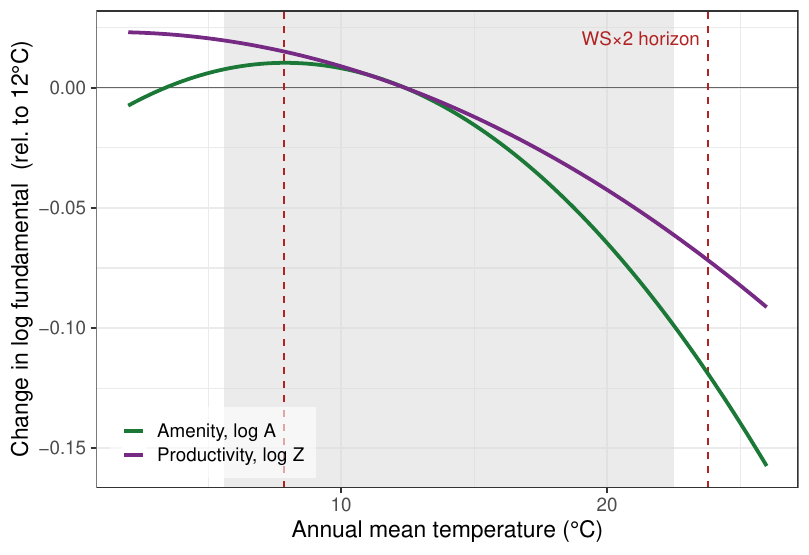}
\caption{Preferred-model ($m_2$) temperature damage functions: the change in log fundamental amenity $A$ and log fundamental productivity $Z$ as temperature shifts, relative to a $12\,^\circ$C reference, over the in-sample support (grey band) with the WS$\times2$ horizon range marked. Both fundamentals decline with warming across most of the sampled range, however the estimates are statistically imprecise.}\label{fig:GE:damage}
\end{figure}

The recovered damage functions, and their dependence on the assumed elasticities $\varepsilon$ and $\sigma$, exhibit several features (Figure~\ref{fig:GE:damage}). First, the estimates are very statistically imprecise: at low elasticities the $95\%$ confidence interval for the amenity-damage location parameter $\mu_A$ can span roughly $-7$ to $19^{\circ}$C, so the point estimates should be interpreted with caution and the sensitivity checks of the choice grid are essential.\footnote{Alternative specifications of Equation~\eqref{eq: damage func estimation ge} --- for example, estimating in first differences --- can lead to qualitatively different damage-function estimates, further highlighting that the damage function estimated in this sample is noisy and imprecise. This is precisely why the damage-estimation strategy is one of the choices.} Second, some estimates do not correspond to priors on their magnitude: influential studies such as \citet{burke_global_2015} find larger and more convex impacts. Third, there are systematic patterns across the assumed elasticities: higher migration elasticities $\varepsilon$ are associated with higher optimal temperatures and less steeply declining amenity damages but leave the productivity-damage parameters essentially unchanged, whereas the assumed trade elasticity $\sigma$ mainly affects the productivity-damage function (higher $\sigma$ implies a higher optimal productivity temperature with a shallower slope).

\subsection{Projection}

For each implementation and damage-coefficient draw $k$, the projection produces a $25$-year trajectory ($t=0,\dots,25$) of $(L_{it}^{(k)},w_{it}^{(k)})$ under three scenarios: no warming, WS$\times 1$, and WS$\times 2$. The mechanism is a \emph{first-differences} update of the damaged fundamentals: for each outcome the log fundamental is rolled forward year-on-year by
\[
\Delta \log Y_{it} = \sum_{j} \beta^{Y}_{j}\,\Delta\!\left(T_{it}^{\,j}\right), \qquad \Delta\!\left(T_{it}^{\,j}\right) = \left(T_{i,t-1}+ \tilde T_{it}\right)^{j} - T_{i,t-1}^{\,j},
\]
where $\{\beta^Y_j\}$ are the regression temperature coefficients for outcome $Y\in\{A,Z\}$ and $\tilde T_{it}$ is the (warming-scaled) projected temperature increment; the sum runs to the polynomial order of the chosen specification (so the cubic spec $m_3$ uses $j\in\{1,2,3\}$). The first-differences form is the exact dimensional match to the quadratic-FD spec $m_1$; for the levels-with-lag specs ($m_2$--$m_4$) the lagged-outcome term is treated purely as an estimation control and the projection extracts only the temperature coefficients. The Gaussian form of Equation~\eqref{eq: GE : struct damage func} does \emph{not} enter this update; it appears only as the sense-check that compares this projection against the structural $D_m(T)$ for $m_1$. The damaged $(A_{it}^{(k)},Z_{it}^{(k)})$ trajectory is then the input to the equilibrium solve.

The damage coefficients are themselves resampled: we draw $K=500$ vectors of the damage-function temperature coefficients ($\beta^A_j,\beta^Z_j$) from their joint multivariate-normal posterior implied by the regression covariance. To keep the computation tractable the full $K=500$ propagation is carried out for the preferred structural choices only; the other $31$ structural choices are propagated at their coefficient mean, which suffices for the \textsc{Choice} band. For each implementation, the equilibrium (Equation~\ref{eq:ge:system}) is solved at every year $t\in\{0,\dots,25\}$ under the no-warming baseline and under SSP3-7.0 warming at WS$\times 1$ and WS$\times 2$, using the algorithm above ($\gamma=0$ choices through the single-loop system, $\gamma>0$ choices through the nested price system). If an iteration produces non-finite values, we halve the relaxation parameter $\theta$ and re-try the solve a bounded number of times. For roundabout implementations ($\gamma>0$) that fail to converge from an uninformative initial guess, the equilibrium is traced by homotopy: we start from $\gamma=0$ and increase $\gamma$ to the desired value (0.5) in small steps, initialising each step at the previous solution.

The migration share at WS$\times 2$ is computed by the same migration-share metric used throughout the paper (Equation~\ref{eq : migration share}).

A non-trivial implementation choice is whether to initialise the GE state at the inverted baseline distribution (which is not in steady state) or at a steady state forced under baseline climate. We adopt the former: empirically, populations were shifting at the baseline, which is indeed not a steady state. Forcing a steady state at $t=0$ is therefore, in some sense, counterfactual. The population vector $L_{0}$ is initialised at the IRS baseline share. The cost of the non-steady-state initialisation is that in the no-warming trajectory, the population drifts over the projection horizon as the GE state slowly converges to its (counterfactually unchanging) steady-state; this drift cancels in the WS$\times 2$ minus no-warming differential that the migration-share metric isolates. This makes the GE approach to computing the target output identical to the ABM and gravity approaches.

\subsection{Uncertainty quantification}

We report three uncertainty types in parallel with the other three approaches:
\begin{description}
    \item[\textsc{None}.] The preferred model point estimate at the coefficient mean. The other $127$ model$\times$structural choices contribute their own point estimates, which feed the \textsc{Choice} band.
    \item[\textsc{Statistical}.] The $\{q_{2.5},q_{25},q_{75},q_{97.5}\}$ quantiles of the $K=500$ migration-share values from the preferred model, one per damage-coefficient draw. This captures sampling uncertainty in the damage-function regression, conditional on the elasticity assumptions, the externality regime, the roundabout share, and the preferred damage-function form.
    \item[\textsc{Choice}.] The same four quantiles across the $128$ model$\times$structural choices at the coefficient mean, capturing the elasticity, externality, roundabout, and damage-form uncertainty that the structural model cannot resolve internally.
\end{description}
\subsection{Limitations and robustness}

We have three caveats for our general equilibrium approach. 

\emph{First}, the damage-function estimation is noisy in our small panel: the $95\%$ confidence interval for the amenity-damage location parameter can span roughly $[-7,19]^{\circ}$C at low elasticities, and qualitatively different specifications (notably the first-difference form) yield different damage functions. The $K=500$ MVN draws from the damage-function regression reflect this, and the resulting \textsc{Statistical} uncertainty is correspondingly wide. However, this statistical uncertainty only reflects coefficient sampling within the preferred damage function estimation strategy. The damage estimation strategy is itself one of our implementation choices and therefore part of \textsc{Choice} uncertainty.

\emph{Second}, the elasticities $\varepsilon$ and $\sigma$ are not identified internally; the choice grid therefore recognizes that any GE projection is conditional on assumed elasticities, and our \textsc{Choice} uncertainty quantifies this. 

\emph{Third}, the externality choices $(\alpha,\zeta)$ and the roundabout share $\gamma$ are similarly assumed: the externalities are varied jointly between an \emph{off} regime ($\alpha=\zeta=0$) and an \emph{on} regime ($\alpha=0.3$, $\zeta=0.05$), and $\gamma$ between $0$ (no roundabout) and $0.5$; none of these choices are data-driven in our setting. 

%\emph{Fourth}, the GE solver occasionally produces non-finite iterates in the high-$\sigma$/high-$\zeta$ corner and for $\gamma>0$ implementations where the inner price block contracts slowly; the bounded $\theta$-halving and the $\gamma$-homotopy fallback recover the equilibrium, so all $128$ models contribute valid points to the \textsc{Choice} bands.

The GE implementation produces qualitatively similar results to the gravity implementation --- migration-share medians both fall in the $0.2$--$0.9\%$ range under SSP3-7.0 at the $25$-year horizon --- but with different cross-state response patterns driven by different model mechanisms: for example, the GE approach allows hot states to partially adapt via trade, while the gravity model treats each state's response in near-isolation (the only ``interaction'' in the Gravity approach is through multilateral resistance).

\subsection{Extensions}

Several extensions are possible, and our implementation here is necessarily narrow. Extensions fall into two categories: first, modifying our baseline model to include additional economic interactions; and second, modifying the model to include richer dynamics and forward-looking behaviour. See \citet{desmet2024climate} for a full review of this literature.

To modify the baseline model, the resolution of the model could be reduced to a finer geographic scale to include interregional commuting behaviour, local labour markets, and housing markets, in the style of \citet{monte2018commuting}. One could introduce nonhomothetic preferences and sectoral heterogeneity, in the style of \citet{conte2022climate} or \citet{nath2024food}. Finally, one could include additional climate damages, not only to amenities and productivities, but also to land availability, which erodes as global warming floods nations' coastlines \cite{desmet_evaluating_2021}.

To add dynamics, one could add forward-looking worker dynamics, so agents account for future damages when making their migration decision, like in \citet{balboni2019harm} or \citet{cruz2024global}, who extend the model of \citet{caliendo2019trade} to account for climate damages. Additionally, one could add dynamics that account for the forward-looking behaviour of agents who accumulate capital, and include damages on the capital stock, as in \citet{bilal2023anticipating}.

\end{document}